\documentclass[a4paper,USenglish]{lipics-v2021}
\hideLIPIcs  % comment this out for the submitted version
\usepackage{tikz}
\nolinenumbers % Disables line numbering (for Arxiv)
\makeatletter
\AtBeginDocument{\ifx\@hideLIPIcs\@undefined\else
  \hypersetup{pdfsubject={}}\let\@oddfoot\@empty\fi}
\makeatother
\definecolor{fixorange}{RGB}{230,96,0}
\definecolor{resultcyan}{RGB}{0,155,184}

\usetikzlibrary{decorations.markings,arrows.meta,calc}
\usepackage{flafter}
\newcommand{\gdefinition}[1]{\par\smallskip\noindent\textbf{Definition (#1).}\enspace}
\tikzset{
  gdiagram/.style={font=\footnotesize,text=resultcyan!55!black,
    draw=resultcyan!70!black,>=Stealth,line cap=round,line join=round},
  gvertex/.style={circle,inner sep=0pt,minimum size=5.7mm,draw=resultcyan!72!black,
    fill=white,line width=.65pt,font=\small},
  gsource/.style={gvertex,fill=resultcyan!25,line width=1.05pt},
  garc/.style={->,draw=resultcyan!58!black,line width=.85pt,shorten >=.45pt},
  gbox/.style={draw=resultcyan!70!black,rounded corners=2pt,fill=resultcyan!6,
    inner xsep=5pt,inner ysep=4pt,align=center},
  gtitle/.style={font=\footnotesize\sffamily\bfseries,text=resultcyan!53!black}
}
\newcommand{\ideaFigureScale}{0.9}
\usepackage{xcolor}
\usepackage{cite}
\usepackage{booktabs}
\usepackage{array}
\newenvironment{addedblock}{\color{blue}}{}
\definecolor{optorange}{RGB}{255,110,0}
\definecolor{rangeorange}{RGB}{230,115,0}
\newenvironment{optionalblock}{\color{optorange}\renewenvironment{addedblock}{}{}}{}

\definecolor{remgray}{gray}{0.6}

\makeatletter
\renewenvironment{proof}[1][\proofname]{\par
  \colorlet{proofbodycolor}{.}%
  \pushQED{\qed}%
  \normalfont \topsep6\p@\@plus6\p@\relax
  \trivlist
  \item[\hskip\labelsep
        \color{lipicsGray}\sffamily\bfseries
    #1\@addpunct{.}]\color{proofbodycolor}\ignorespaces
}{%
  \popQED\endtrivlist
}
\makeatother

\newcommand{\tO}{\widetilde O}

\newcommand{\degen}{d}   % degeneracy
\newcommand{\arb}{\alpha}   
\renewcommand{\emph}[1]{\textbf{\textit{#1}}}
\newcommand{\bfparagraph}[1]{\subparagraph*{\textbf{#1}}}
\definecolor{kouroshcyan}{RGB}{0,110,140}

\definecolor{flatcyan}{RGB}{0,110,140}

\title{Listing Graphlets from Degeneracy Orders}
\titlerunning{Listing Graphlets from Degeneracy Orders}
\author{David Eppstein}{University of California, Irvine, USA}{eppstein@uci.edu}{}{}
\author{Michael T. Goodrich}{University of California, Irvine, USA}{goodrich@uci.edu}{https://orcid.org/0000-0002-8943-191X}{}
\author{Kourosh Mirsohi}{University of California, Irvine, USA}{mmirsohi@uci.edu}{https://orcid.org/0009-0004-6248-1687}{}
\authorrunning{Eppstein, Goodrich, and Mirsohi}
\Copyright{Eppstein, Goodrich, and Mirsohi}


\category{}
\relatedversion{}
\supplement{}
\acknowledgements{}

\EventEditors{John Q. Open and Joan R. Access}
\EventNoEds{2}
\EventLongTitle{20th International Symposium on Algorithms and Data Structures (WADS 2027)}
\EventShortTitle{WADS 2027}
\EventAcronym{WADS}
\EventYear{2027}
\EventDate{}
\EventLocation{}
\EventLogo{}
\SeriesVolume{42}
\ArticleNo{23}

\newif\ifFull
\Fulltrue
\newcommand{\citeFull}[1]{\ifFull~\cite{#1}\fi}

\begin{document}
\maketitle

\begin{abstract}
We give algorithms for listing graphlets, the connected vertex-induced subgraphs of a host graph $G$ that are isomorphic to a fixed pattern graph $H$ with $k$ vertices.
Let $G$ have $n$ vertices, $m$ edges, and arboricity $\alpha$, and let $t$ be the number of induced copies of $H$.
For every connected pattern with three to six vertices except the six-cycle,
we show how to list all $t$ copies, each exactly once,
in $O(n+\alpha^{k-2}m+t)$ time.
Our algorithms orient the edges of the host graph by repeatedly making a minimum-degree vertex a source and then deleting it, and each copy inherits this orientation. This
gives each vertex out-degree at most the degeneracy, which is at most $2\alpha-1$ when $m>0$.
For complete graphlets, searching through subsets of out-neighbors of the unique source reproduces a known bound of Chiba and Nishizeki on listing cliques.
Other graphlets may include many vertices of high in-degree that are not out-neighbors of an initial source.
We handle them using
(1) an \emph{apex index} of the common earlier neighbors of small vertex sets, to list complete multipartite graphlets;
(2) a \emph{disjointness index} that groups cores by subsets they frequently share, to list graphlets in which every acyclic orientation has a source reaching all but at most one vertex (equivalently, the $(2K_2,3K_1)$-free graphlets), such as the four-vertex path, the paw, and the five-cycle;
(3) \emph{tuple splitting}, which joins two lists of partial copies by grouping the pairs that a frequent blocking vertex rules out, to list graphlets with independence number two;
and (4) \emph{exclusion trees}, to find the additional sources in certain graphlets with more than two sources, two of which reach all non-sources.
\end{abstract}

\section{Introduction}\label{sec:intro}
\begin{figure}[htb]
\centering
\resizebox{0.93\linewidth}{!}{\input{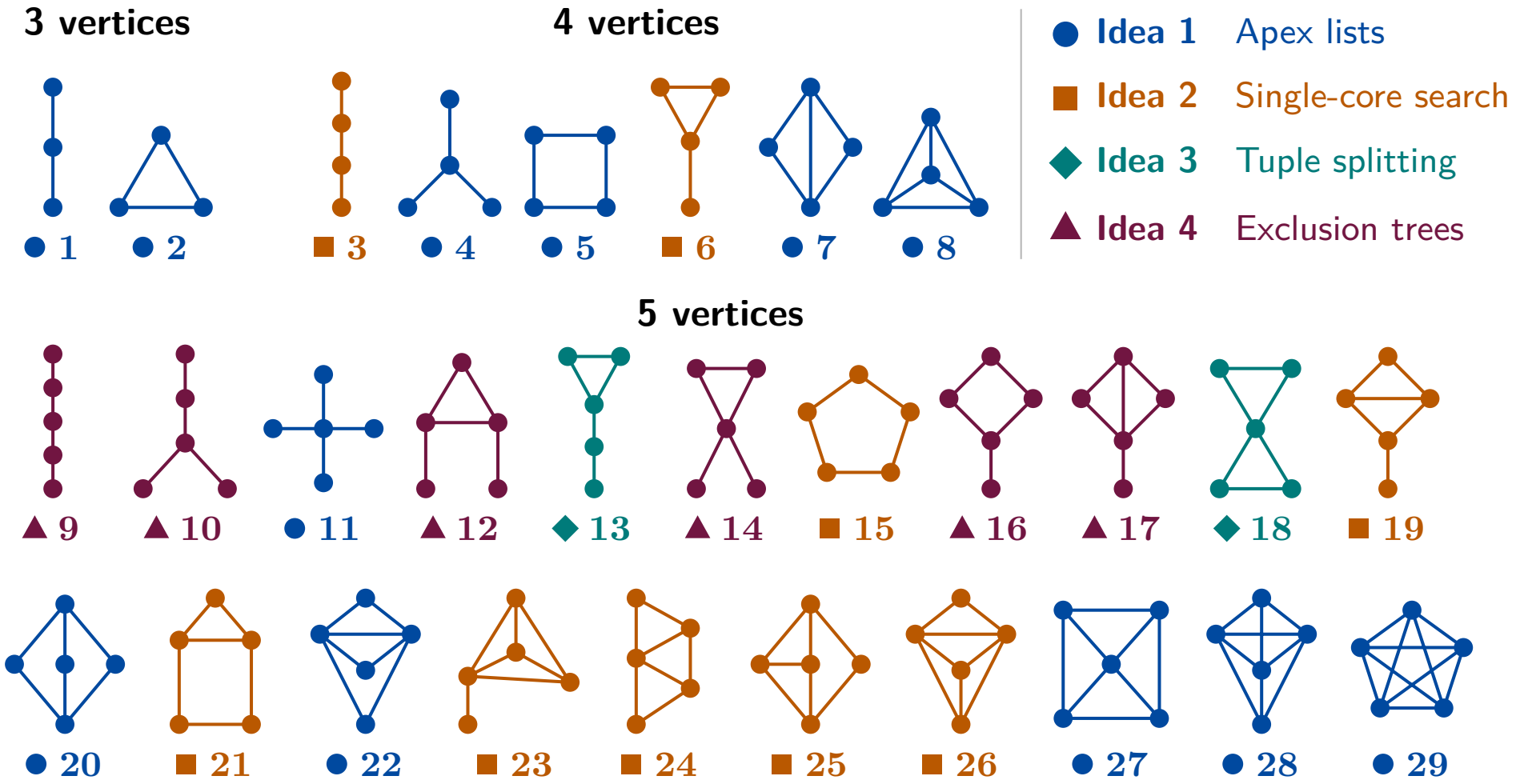}}
\vspace*{-4pt}
\caption{All connected graphlets on 3 to 5 vertices, as in
Pr{\v{z}}ulj, Corneil, and Jurisica~\cite{PrzuljCJ04}.
For each graphlet we list its \(t\) induced copies in \(O(n+\alpha^{k-2}m+t)\) time.
The color and the symbol beside each number identify the first applicable idea
used by one of our algorithms.
\textbf{Idea~1} (blue circles) covers the 12 complete multipartite graphlets.
\textbf{Idea~2} (orange squares) adds nine single-core graphlets.
A graphlet is single-core exactly when its complement contains neither
a triangle nor a four-cycle.
\textbf{Idea~3} (teal diamonds) adds graphlets 13 and 18, the two remaining
graphlets of independence number two.
\textbf{Idea~4} (plum triangles) uses reach covers and exclusion trees.
}
\label{fig:graphlets}
\end{figure}

Graphs arise in many applications, including social networks,
web graphs, and biological graphs, and
a common query operation on graphs is to 
list the occurrences of a
small fixed graph~$H$ inside a large host graph~$G$.
Formally, a \emph{graphlet} is a small, connected, vertex-induced subgraph
of~$G$\ifFull; see, e.g.,~\cite{PrzuljCJ04,Przulj07,Milo02,RibeiroEtAl21,AhmedEtAl15,PinarSV17,HocevarDemsar14}\fi.
Given such a graphlet~$H$, 
we seek to list the vertex-induced subgraphs of~$G$ isomorphic to~$H$, which we
call the \emph{copies} of~$H$. Following common usage, we also refer to the
pattern~$H$ itself as a ``graphlet.'' The induced requirement matters: the
vertices of a copy must span exactly the edges of~$H$; i.e., we must also consider non-edges in $H$. For example,
\(K_4\) contains three four-cycles as subgraphs but no copy of the
four-cycle graphlet, so finding graphlets requires reasoning about the
absence of edges as well as their presence. 
Also,
we want to report each copy only once. 
Figure~\ref{fig:graphlets} shows all graphlets with three, four, and five vertices,
as catalogued by Pr{\v{z}}ulj, Corneil, and Jurisica~\cite{PrzuljCJ04},
and Figure~\ref{fig:graphlets-six} in Appendix~\ref{app:graphlets-six}
shows all 112 six-vertex graphlets.
For each of these graphlets except the six-cycle, we provide an algorithm that lists its induced copies
within a time bound that Chiba and Nishizeki establish 
only for cliques~\cite{cn}: linear in the output size, and near-linear in the host graph size for sparse host graphs.
Listing small-pattern graphlets has many applications,
including the following.

% Applications: the full version gives citations, submitted version
% states the same facts without them.
\ifFull
\begin{itemize}
  \item \emph{Network statistics.} Triangles
  underlie the clustering coefficient~\cite{WattsStrogatz98} and
  truss decomposition~\cite{WangC12}. $k$-cliques 
  drive dense-subgraph discovery and higher-order
  clustering~\cite{DanischBalalauSozio18,LiEtAl20},
  and compact set-intersection data structures for
  triangle listing have also been studied~\cite{eppstein}.
  \item \emph{Biological data.} Network motifs defined by patterns
  that occur unexpectedly are building blocks of
  gene-regulatory and protein--protein interaction networks; 
see, e.g.,~\cite{Milo02,Przulj07,HocevarDemsar14,MaharajTH19}. 
  \item \emph{Specific patterns.} Several graphlet patterns
  from applications belong to specific classes. 
  For instance, 
  \emph{bipartite cores} signal emerging web communities~\cite{KumarRRT99}
  or coordinated fraudulent groups~\cite{BeutelXGPF13}. 
  The
  square \(K_{2,2}\) is the \emph{butterfly} of bipartite network
  analysis~\cite{SaneiMehriST18}, and closing paths of length three into
  squares predicts protein interactions better than counting common
  neighbors~\cite{KovacsEtAl19}. 
  In protein--protein interaction networks, proteins with complementary 
  binding domains form nearly complete bipartite subgraphs~\cite{MorrisonBHG06}. 
  A clique missing one or two edges
  is a pattern used in community detection 
  because dense groups are often only close to being
  cliques~\cite{JainS20}, and similar ``defective-clique'' patterns also arise 
  in protein--protein interaction networks~\cite{YuPTG06}.
  A star \(K_{1,r}\) is a
  vertex whose \(r\) contacts are pairwise unconnected, which 
  sociologists associate with brokerage~\cite{Burt92}.
\end{itemize}
\else
\begin{itemize}
  \item \emph{Network statistics.} Triangles
  underlie the clustering coefficient and
  truss decomposition. $k$-cliques
  drive dense-subgraph discovery and higher-order
  clustering,
  and compact set-intersection data structures for
  triangle listing have also been studied.
  \item \emph{Biological data.} Network motifs defined by patterns
  that occur unexpectedly are building blocks of
  gene-regulatory and protein--protein interaction networks.
  \item \emph{Specific patterns.} Several graphlet patterns
  from applications belong to specific classes.
  For instance,
  \emph{bipartite cores} signal emerging web communities
  or coordinated fraudulent groups.
  The
  square \(K_{2,2}\) is the \emph{butterfly} of bipartite network
  analysis, and closing paths of length three into
  squares predicts protein interactions better than counting common
  neighbors.
  In protein--protein interaction networks, proteins with complementary
  binding domains form nearly complete bipartite subgraphs.
  A clique missing one or two edges
  is a pattern used in community detection
  because dense groups are often only close to being
  cliques, and similar ``defective-clique'' patterns also arise
  in protein--protein interaction networks.
\end{itemize}
\fi

Real-world graphs tend to be sparse~\cite{ShinER18,EppsteinLofflerStrash13},
with two well-known measures of sparsity being their degeneracy and arboricity.
The \emph{degeneracy}~$\degen$ of a graph is the least integer such that every
nonempty subgraph has a vertex of degree at most~$\degen$,
and the \emph{arboricity}~$\arb$ is the minimum number of forests
that cover the edges~\cite{nash}. 
For any graph with at least one edge, $\arb\le\degen\le 2\arb-1$~\cite{ayz,ChenDL23}; 
see Appendix~\ref{app:sparsity}.
Eppstein and Strash~\cite{EppsteinStrash11} measured
degeneracies of many real-world graphs, showing they
have small degeneracy; e.g., 
$64$ for the patent citation graph, which
has over $3.7$ million vertices. 
\ifFull
Similarly,
a study by Zhang et al.~\cite{ZhangEtAl24Pseudo} found that
$167$ of the $195$ real-world graphs
they studied have pseudoarboricity less than $200$. The arboricity is at most one larger than the pseudoarboricity
(Theorem~\ref{prop:sparsity-relations}), so at least these $167$ graphs have arboricity at most $200$.
A uniformly random graph \(G(n,m)\) with polylogarithmic average degree has
polylogarithmic degeneracy with high probability (whp) (Appendix~\ref{app:sparsity}).
\fi
For completeness, Appendix~\ref{app:sparsity} reviews well-known graph parameters that bound the degeneracy from above and known reasons why sparse random graphs have small degeneracy \ifFull whp\else with high probability (whp)\fi.

We are interested in exploiting graph degeneracy to design
efficient output-sensitive algorithms for listing 
copies of a given graphlet in a graph.
The most relevant prior work is by
Chiba and Nishizeki~\cite{cn}, who show how to list all triangles in
a graph in
$O(\arb m)$ time and all $k$-cliques in $O(k\arb^{k-2}m)$ time.
We desire similar running times for other graphlets.

Algorithms that exploit degeneracy usually begin with a simple greedy
computation: repeatedly remove a vertex of smallest degree in the graph that
remains. The order in which the vertices are removed is a \emph{degeneracy
order}. Every subgraph of \(G\) has a vertex of degree at most $\degen$, so each
vertex has at most $\degen$ neighbors left when it is removed. Thus, if we
orient each edge from its earlier to its later endpoint, every vertex has at most
$\degen$ out-neighbors. This greedy algorithm can be implemented to run in linear
time~\cite{matula}. Ideally, we can then find each copy of a pattern from its
first vertex in the order, by searching only small
out-neighborhoods~\cite{OrtmannB14,DanischBalalauSozio18,ChrEpp-TCS-91,KanNaoRud-SIDMA-92}.
This approach is straightforward for finding cliques,
of course,
since all the edges incident to a first vertex in a clique graphlet 
are out-edges.
The challenge, however, is that 
other graphlets can have other orientations, multiple source vertices,
and can include vertices with high in-degrees.

\bfparagraph{The problem and our results.}
Our algorithms take as input
a fixed graphlet \(H\) with \(k\) vertices, along with a simple undirected host
graph \(G\) with \(n\) vertices, \(m\) edges, and arboricity~\(\alpha\). 
Since \(H\) is fixed, \(k\) is a constant, and the
constants hidden in our \(O\)-notation may depend on it. Also, the 
procedures our algorithms perform depend on the structure of $H$. Our
goal is to list all \(t\) copies of \(H\) in \(G\), each exactly once.
A copy is determined by its set of vertices, so \(t\) is the number of these vertex sets, and not the number of ways to map \(H\) to them. 
All time bounds in this
paper are in the standard RAM model with \(O(\log n)\)-bit words.

For cliques, the \(O(n+\alpha^{k-2}m)\) 
bound of Chiba and Nishizeki~\cite{cn} has
almost matching conditional lower bounds in specific arboricity regimes~\cite{KirkpatrickM24}. 
For a graphlet other than a clique,
no upper bound of this form can hold, however, since bounded arboricity does not prevent these graphlets from having a quadratic number of copies~\cite{ZechnerL14}. Our running time must
therefore also depend on the output size.
An algorithm is
\emph{output-sensitive} if its running time depends on \(t\),
and, of course,
writing the output takes \(\Omega(t)\) time.

In this paper, our focus is to determine
which graphlets can be listed
from a degeneracy order with running times matching
the output size plus the Chiba--Nishizeki bound for cliques of the
same size, that is, in
\(O(n+\alpha^{k-2}m+t)\) time.
Our main result answers this question for all graphlets with at most six
vertices:
\begin{quote}
\textit{For every connected graph \(H\) with three to six vertices other than
the six-cycle, the \(t\) induced copies of \(H\) in a graph with \(n\)
vertices, \(m\) edges, and arboricity \(\alpha\) can be listed, each exactly
once, in deterministic \(O(n+\alpha^{k-2}m+t)\) time}
(Theorem~\ref{thm:six}).
\end{quote}
For example, in any class of host
graphs with polylogarithmic degeneracy, we can list all $t$ copies of any
graphlet with at most six vertices, except for the six-cycle, 
in $\tilde{O}(n+m+t)$ time, 
where $\tilde{O}(\cdot)$ ignores polylogarithmic factors.
That is, our results
cover all 29 graphlets of Figure~\ref{fig:graphlets} and all
but one
of the 112 connected graphs with six vertices (Figure~\ref{fig:graphlets-six} in Appendix~\ref{app:graphlets-six}).
Under the triangle detection conjecture, the six-cycle, which
is the one exception, admits no such
algorithm. 
For cliques, our bound matches 
that of Chiba and Nishizeki~\cite{cn}, and for the
three-vertex path \(P_3=K_{1,2}\) it follows from Ho\`ang et
al.~\cite[Theorem~2]{HoangKSS13}, using \(t_{K_3}=O(\alpha m)\). For the other
graphlets, however,
we found no earlier bound of this form.

%\begin{addedblock}
In concurrent work, Agrawal and Komarath~\cite{AgrawalKomarath26} give
deterministic algorithms for listing induced paths. In particular, they
improve the bound for \(P_3\) to \(O(m+t)\) on connected host graphs. For
comparison, the following table gives the time bounds on connected host graphs,
omitting the additive term \(t\) and the \(O(\cdot)\) notation.
\begin{center}
\begin{tabular}{@{}lcc@{}}
\toprule
Path & Agrawal and Komarath~\cite[Table~1]{AgrawalKomarath26}
     & Theorem~\ref{thm:six} \\
\midrule
\(P_3\) & \(m\) & \(m\alpha\) \\
\(P_4\) & \(\min\{nm,m^{5/3}\}\) & \(m\alpha^2\) \\
\(P_5\) & \(m^2\) & \(m\alpha^3\) \\
\(P_6\) & \(\min\{nm^2,m^{13/5}\}\) & \(m\alpha^4\) \\
\bottomrule
\end{tabular}
\end{center}
Agrawal and Komarath ask whether one can list induced copies of \(P_4\)
in \(O(m+t)\) time and of \(P_5\) in \(O(m^{2-\epsilon}+t)\) time for
some constant \(\epsilon>0\)~\cite[Section~9.2]{AgrawalKomarath26}.
Theorem~\ref{thm:six} answers the first question affirmatively for
bounded arboricity and the second for \(\alpha=O(m^{1/3-\delta})\),
for any fixed \(0<\delta<1/3\), by taking \(\epsilon=3\delta\).
For \(P_4\) and \(P_6\), we can also combine their algorithm for paths
through a specified vertex with ours to improve on both bounds when
the dense part of the host is small (Theorem~\ref{thm:corepaths}).
%\end{addedblock}

\ifFull
\bfparagraph{Listing versus counting.}
On host graphs of bounded degeneracy, listing can be possible within our bound even where fast counting is not. Under the triangle detection conjecture, the induced copies of the six-vertex path \(P_6\) cannot be counted in near-linear time on such host graphs~\cite{BeraGLSS22},
but we can list them in \(O(n+\alpha^4m+t)\) time. This is no contradiction, since \(t\) can be superlinear. The six-cycle is the only other connected pattern with at most six vertices that is hard to count in this sense, and it is also hard to list.
If the host graphs come from a class of bounded expansion, which is a stronger condition than bounded degeneracy, then a theorem of
Kazana and Segoufin~\cite{KazanaS20} implies that the copies of every fixed pattern, even the six-cycle, can be listed in \(O(n+t)\) time, where the constant depends on the class. Our bounds hold for every host graph.

Like our algorithms, the counting algorithms of Bressan~\cite{bressancount} orient the host graph by a degeneracy order and use the sets of vertices that the sources of the resulting orientation of the pattern can reach.
However, Bressan's algorithms add and subtract numbers of homomorphisms from several patterns, which gives the number of induced copies but not the copies themselves. 
Our algorithms combine partial copies directly, so they find the copies. 
The difficulty is that many combinations can fail, because two images
coincide or are adjacent when they should not be, 
and our main ideas are ways to bound the time for these failures. 
% For \(P_6\), our bound for listing is even smaller than Bressan's bound for counting, which is \(O(\alpha^4n^2\log n)\), as long as \(t=o(\alpha^4n^2\log n)\).
\fi

\section{The main ideas for our algorithms}\label{sec:ideas}
In this section, we outline the main ideas behind our algorithms, and 
in subsequent sections (and appendices) we give details and formal
analysis.

\bfparagraph{Sources and reach sets.}
All our algorithms start by orienting every edge of a
potential graphlet 
copy from its earlier to its later endpoint in a degeneracy order. The copy
therefore becomes an acyclic graph, and each of its vertices is reachable from at least one
\emph{source}, a vertex without incoming edges. 
The vertices that a potential source, $v$, reaches form its \emph{reach set}. 
Copies of a graphlet that have $v$ as their only source may be found in the same
way as a clique, by
following forward edges from $v$. There can be only
\(O(\alpha^{k-2}m)\) of them, found in time \(O(\alpha^{k-2}m)\) once we have the forward lists.
The difficulty lies in finding copies of a graphlet that have more than one source under this orientation. We may search for these additional sources by following oriented edges backwards from a reach set, but there may be many backwards edges to test, and many of these may lead to false positives, vertices that are already used in an incompatible way or that have unwanted adjacencies with the reach set. Alternatively, we can try to combine multiple reach sets, but this may again waste time on false positives, pairs of partial matches to different subsets of a graphlet that use the same host vertex in incompatible ways or that do not have the correct adjacencies to extend to a single larger match.
To overcome this challenge, we exploit four ideas,
each of which pays for these false positives in a different way.
Each of Ideas~1--3 lists a family of graphlets 
and these families overlap. Idea~4 builds on Ideas~1 and~3 and lists every
graphlet with at most six vertices except the six-cycle, including those that
Ideas~1--3 already cover.
(See, again, Figure~\ref{fig:graphlets}, which shows all graphlets with 
3--5 vertices and the ideas that lead to their listing algorithms,
and Figure~\ref{fig:graphlets-six} in Appendix~\ref{app:graphlets-six},
which shows six-vertex graphlets and the ideas that lead to their
listing algorithms.)

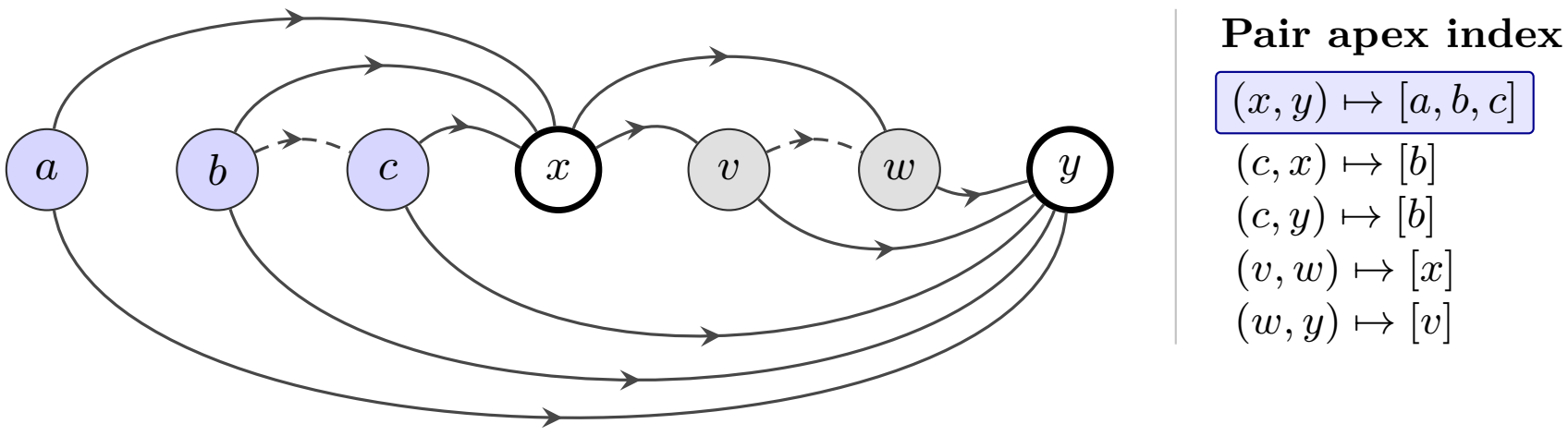
\begin{figure}[!hbt]
\centering
\begin{tikzpicture}[x=1.22cm,y=1cm,font=\small,
 v/.style={circle,draw=black!82,fill=white,minimum size=5.8mm,inner sep=.5pt},
 key/.style={v,line width=1.3pt,draw=black},
 apex/.style={v,fill=blue!16},
 later/.style={v,fill=black!12},
 arc/.style={line width=.6pt,draw=black!72,postaction={decorate},
  decoration={markings,mark=at position .5 with {\pgfsetdash{}{0pt}\arrow[scale=1.15]{stealth}}}},
 lab/.style={font=\footnotesize,inner sep=1pt}]
 \node[apex] (a) at (0,0) {\(a\)}; \node[apex] (b) at (1,0) {\(b\)};
 \node[apex] (c) at (2,0) {\(c\)}; \node[key] (x) at (3,0) {\(x\)};
 \node[later] (v) at (4,0) {\(v\)}; \node[later] (w) at (5,0) {\(w\)};
 \node[key] (y) at (6,0) {\(y\)};
 \begin{scope}[overlay]
 % edges at x, above the line
 \draw[arc] (a.80) to[out=80,in=95,looseness=.75] (x.95);
 \draw[arc] (b.65) to[out=65,in=120,looseness=.85] (x.120);
 \draw[arc] (c.40) to[out=40,in=150,looseness=1.1] (x.150);
 \draw[arc] (x.30) to[out=30,in=140,looseness=1.1] (v.140);
 \draw[arc] (x.70) to[out=70,in=110,looseness=.85] (w.110);
 \draw[arc,densely dashed] (b.25) to[out=25,in=155,looseness=1.1] (c.155);
 \draw[arc,densely dashed] (v.25) to[out=25,in=155,looseness=1.1] (w.155);
 % edges at y, below the line
 \draw[arc] (a.-80) to[out=-80,in=-95,looseness=.7] (y.-95);
 \draw[arc] (b.-72) to[out=-72,in=-111,looseness=.75] (y.-111);
 \draw[arc] (c.-64) to[out=-64,in=-127,looseness=.82] (y.-127);
 \draw[arc] (v.-45) to[out=-45,in=-145,looseness=1.0] (y.-145);
 \draw[arc] (w.-25) to[out=-25,in=-165,looseness=1.1] (y.-165);
 \end{scope}
 \path (0,1.2) (0,-1.85);
 % the pair apex index
 \draw[black!24] (6.62,1.15) -- (6.62,-1.25);
 \node[lab,anchor=west,font=\footnotesize\bfseries] at (6.85,.95) {Pair apex index};
 \node[lab,anchor=west,draw=blue!55!black,fill=blue!10,rounded corners=1pt,inner xsep=3pt,inner ysep=2pt] at (6.85,.48) {\((x,y)\mapsto[a,b,c]\)};
 \node[lab,anchor=west] at (6.93,.04) {\((c,x)\mapsto[b]\)};
 \node[lab,anchor=west] at (6.93,-.34) {\((c,y)\mapsto[b]\)};
 \node[lab,anchor=west] at (6.93,-.72) {\((v,w)\mapsto[x]\)};
 \node[lab,anchor=west] at (6.93,-1.10) {\((w,y)\mapsto[v]\)};
\end{tikzpicture}
\vspace*{-4pt}
\caption{An apex list. Deleting a vertex of minimum remaining degree, breaking ties alphabetically, gives the order \(a\prec b\prec c\prec x\prec v\prec w\prec y\), drawn from left to right, and here \(d=3\). Each edge is an arrow from its earlier to its later endpoint, and the edges at \(y\) are drawn below the line. The nonadjacent vertices \(x\) and \(y\) (bold) have five common neighbors. The earlier ones, \(a\), \(b\), and \(c\) (blue), form the apex list \(C^-(x,y)=[a,b,c]\), which the index stores together with the other nonempty apex lists of pairs, shown at the right. The later ones, \(v\) and \(w\) (gray), form the forward list \(N^+(x)\). Each of the eight nonadjacent pairs of common neighbors forms an induced square with \(x\) and \(y\), and each of the two adjacent pairs, \(\{b,c\}\) and \(\{v,w\}\) (dashed), forms an induced diamond with them.}
\label{fig:apex-example}
\end{figure}

\bfparagraph{Idea 1. Apex lists for complete multipartite graphlets.}
Let \(H\) be a connected complete multipartite graph on \(k\ge3\)
vertices.\footnote{A complete multipartite 
   graph is partitioned into independent sets, called 
   \emph{parts}, with two vertices adjacent if and only if they belong to different parts.}
In a copy of \(H\), the earliest vertex \(v\) determines
the part \(P\). The other members of \(P\) are exactly its nonneighbors
in the copy. Every vertex outside \(P\) belongs to 
$v$'s \emph{out-neighborhood}, \(N^+(v)\).
Once we have chosen the set \(X\) of those vertices, we need to find
the remaining members of \(P\). Each is adjacent to all of \(X\).
Writing \(x=\min_\prec X\), such a vertex either follows \(x\) and
belongs to \(N^+(x)\), or precedes \(x\) and belongs to the
\emph{apex list}
\[
 C^-(X)=\{z:X\subseteq N^+(z)\}.
\]
That is, the apex list of \(X\) consists of the vertices that are adjacent to
every vertex of \(X\) and precede all of them in the degeneracy order. An
\emph{apex index} is a table that stores the apex lists of all small sets
\(X\), so that we can look up the list of any such set directly.
Thus we look for the remaining members of \(P\) in two
lists, the forward list \(N^+(x)\) and the apex list \(C^-(X)\). These two lists are
disjoint, since every vertex of \(N^+(x)\) follows \(x\) and every
vertex of \(C^-(X)\) precedes it, so we never meet the same candidate
twice. Figure~\ref{fig:apex-example} illustrates
both possibilities for a square. 

We test all subsets of \(C^-(X)\cup N^+(x)\) of size equal to the number of missing vertices to find all copies of the graphlet that include \(X\cup\{v\}\). The trials that fail are paid for by a counting fact: in a graph of small degeneracy, a long list of common neighbors contains many independent sets and hence many copies (Lemma~\ref{lem:indepsets}). Section~\ref{sec:classical} gives the algorithm and its analysis.

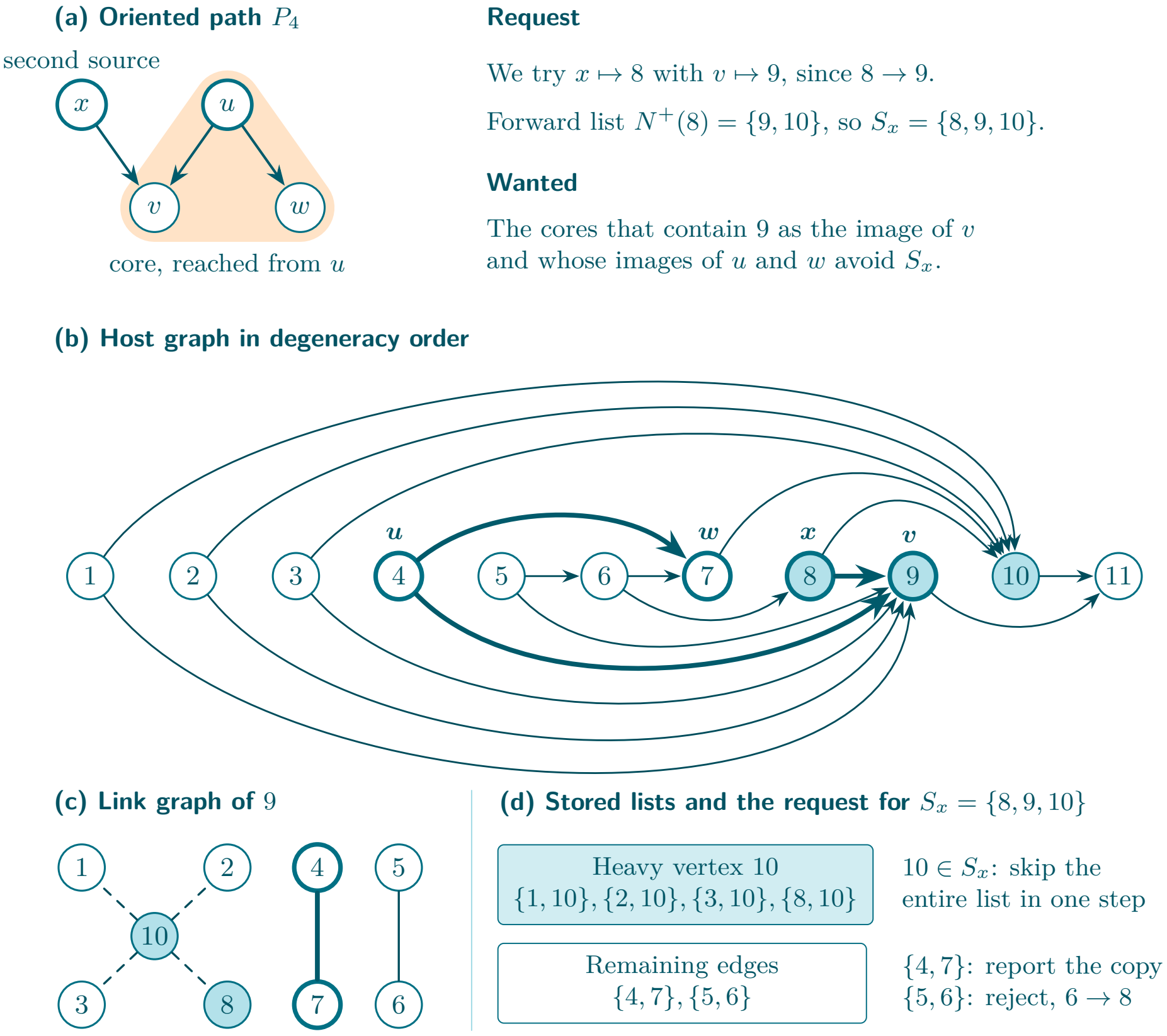
\begin{figure}[!htb]
\centering
\scalebox{\ideaFigureScale}{%
\begin{tikzpicture}[gdiagram,
  hv/.style={gvertex,minimum size=5.4mm},
  hl/.style={->,draw=resultcyan!50!black,line width=.6pt,shorten >=.3pt},
  im/.style={line width=1.5pt},
  sx/.style={fill=resultcyan!30}]
  % (a) the oriented path
  \node[gtitle,anchor=west] at (-.45,2.75) {(a) Oriented path \(P_4\)};
  \coordinate (cx) at (0,1.75); \coordinate (cv) at (.85,.55); \coordinate (cu) at (1.7,1.75); \coordinate (cw) at (2.55,.55);
  \path[fill=orange!22,draw=orange!22,line width=8mm,line join=round] (cv)--(cu)--(cw)--cycle;
  \foreach \t in {x,u}{\node[gvertex,line width=1.2pt] (\t) at (c\t) {\(\t\)};}
  \foreach \t in {v,w}{\node[gvertex] (\t) at (c\t) {\(\t\)};}
  \foreach \s/\t in {x/v,u/v,u/w}{\draw[garc] (\s)--(\t);}
  \node[align=center] at (0,2.28) {second source};
  \node at (1.7,-.12) {core, reached from \(u\)};
  % the request
  \node[gtitle,anchor=west] at (4.6,2.75) {Request};
  \node[anchor=west] at (4.6,2.1) {We try \(x\mapsto8\) with \(v\mapsto9\), since \(8\to9\).};
  \node[anchor=west] at (4.6,1.55) {Forward list \(N^+(8)=\{9,10\}\), so \(S_x=\{8,9,10\}\).};
  \node[gtitle,anchor=west] at (4.6,.85) {Wanted};
  \node[anchor=west,align=left] at (4.6,.1) {The cores that contain \(9\) as the image of \(v\)\\[1pt] and whose images of \(u\) and \(w\) avoid \(S_x\).};
  % (b) the host graph
  \begin{scope}[shift={(0,-3.75)}]
  \node[gtitle,anchor=west] at (-.45,2.75) {(b) Host graph in degeneracy order};
  \foreach \i in {1,2,3,5,6,11}{\node[hv] (h\i) at (-1.1+1.2*\i,0) {\(\i\)};}
  \foreach \i in {4,7}{\node[hv,im] (h\i) at (-1.1+1.2*\i,0) {\(\i\)};}
  \foreach \i in {8,9}{\node[hv,im,sx] (h\i) at (-1.1+1.2*\i,0) {\(\i\)};}
  \node[hv,sx] (h10) at (-1.1+1.2*10,0) {\(10\)};
  \draw[hl] (h1) to[out=55,in=92,looseness=.7] (h10);
  \draw[hl] (h2) to[out=53,in=105,looseness=.7] (h10);
  \draw[hl] (h3) to[out=50,in=118,looseness=.72] (h10);
  \draw[garc,line width=1.6pt] (h4) to[out=40,in=140,looseness=.85] (h7);
  \draw[hl] (h5)--(h6); \draw[hl] (h6)--(h7); \draw[hl] (h10)--(h11);
  \draw[hl] (h6) to[out=-36,in=-144] (h8);
  \draw[hl] (h7) to[out=60,in=124,looseness=1.15] (h10);
  \draw[hl] (h8) to[out=60,in=135,looseness=1.35] (h10);
  \draw[garc,line width=1.6pt] (h8)--(h9);
  \draw[hl] (h9) to[out=-42,in=-138] (h11);
  \draw[hl] (h5) to[out=-48,in=-155,looseness=.85] (h9);
  \draw[garc,line width=1.6pt] (h4) to[out=-46,in=-143,looseness=.8] (h9);
  \draw[hl] (h3) to[out=-49,in=-127,looseness=.8] (h9);
  \draw[hl] (h2) to[out=-52,in=-111,looseness=.8] (h9);
  \draw[hl] (h1) to[out=-55,in=-95,looseness=.8] (h9);
  \foreach \i/\r/\dx/\dy in {4/u/-.05/.5,7/w/.02/.5,8/x/-.02/.5,9/v/-.04/.46}{%
    \node[inner sep=1pt] at (-1.1+1.2*\i+\dx,\dy) {\(\boldsymbol\r\)};}
  \end{scope}
  % (c) the link graph
  \begin{scope}[shift={(0,-8.95)}]
  \node[gtitle,anchor=west] at (-.45,2.55) {(c) Link graph of \(9\)};
  \node[hv,sx] (lten) at (.85,1.0) {\(10\)};
  \node[hv] (lone) at (0,1.8) {\(1\)}; \node[hv] (ltwo) at (1.7,1.8) {\(2\)};
  \node[hv] (lthree) at (0,.2) {\(3\)}; \node[hv,sx] (leight) at (1.7,.2) {\(8\)};
  \foreach \t in {lone,ltwo,lthree,leight}{\draw[draw=resultcyan!50!black,dashed,line width=.7pt] (lten)--(\t);}
  \node[hv,im] (lfour) at (2.75,1.8) {\(4\)}; \node[hv,im] (lseven) at (2.75,.2) {\(7\)};
  \draw[draw=resultcyan!58!black,line width=1.6pt] (lfour)--(lseven);
  \node[hv] (lfive) at (3.7,1.8) {\(5\)}; \node[hv] (lsix) at (3.7,.2) {\(6\)};
  \draw[draw=resultcyan!50!black,line width=.7pt] (lfive)--(lsix);
  % (d) the stored lists
  \draw[resultcyan!38] (4.55,-.1)--(4.55,2.7);
  \node[gtitle,anchor=west] at (4.75,2.55) {(d) Stored lists and the request for \(S_x=\{8,9,10\}\)};
  \node[gbox,anchor=west,fill=resultcyan!18,minimum width=4.3cm,align=center] (hvy) at (4.85,1.6)
     {Heavy vertex \(10\)\\[1pt]\(\{1,10\},\{2,10\},\{3,10\},\{8,10\}\)};
  \node[gbox,anchor=west,fill=white,minimum width=4.3cm,align=center] (rst) at (4.85,.45)
     {Remaining edges\\[1pt]\(\{4,7\},\{5,6\}\)};
  \node[anchor=west,align=left] at (9.45,1.6) {\(10\in S_x\): skip the\\[1pt]entire list in one step};
  \node[anchor=west,align=left] at (9.45,.45) {\(\{4,7\}\): report the copy\\[1pt]\(\{5,6\}\): reject, \(6\to8\)};
  \end{scope}
\end{tikzpicture}}
\caption{Single-core search for the path \(P_4\). (a)~The source \(u\) reaches the shaded core, and only
the second source \(x\) lies outside it. (b)~A host graph
whose vertices are numbered in a degeneracy order, with ties broken by the smaller number, and here \(d=2\). Each edge is an arrow from its earlier to its later endpoint.
The shaded vertices form the set \(S_x\) for \(x\mapsto8\). The bold circles and arrows show the copy
that the request finds, with the roles of its vertices written next to them. (c)~The link graph of~\(9\) has one edge
\(\{u,w\}\) for each of the six cores in which \(9\) is the image of~\(v\). The dashed edges have an endpoint in \(S_x\). (d)~The edges at the heavy vertex
\(10\), which has the highest degree in the link graph, have a list of their own. In this small example, we treat only one vertex as heavy.}\label{fig:singlecore}
\end{figure}

\bfparagraph{Idea 2.  Single-core search.}
As mentioned above, we
orient every edge from its earlier to its later endpoint in the degeneracy order. In a graphlet copy with one source,
every vertex is reachable from the source, and the copy is found by following forward lists, as for cliques. The next case we consider is a copy
with two sources in which one of them reaches every vertex except the other source. Consider, as a running example, the induced path
\(P_4\), oriented as
\[
 x\to v\leftarrow u\to w,
\]
as shown in Figure~\ref{fig:singlecore}(a). Its sources are \(x\) and~\(u\). We call the vertices \(u\), \(v\), and \(w\), which the source \(u\)
reaches, the \emph{core}, and we call \(x\) the \emph{second source}.

\emph{Finding the cores.} We find each copy of the core in the host graph by trying all sources and following forward lists. This is cheap because the forward lists are small. Up to symmetry, \(P_4\) has two orientations with two sources, and in both of them the core is an induced three-vertex path whose center
is not its last vertex. Only \(O(\alpha m)\) three-vertex paths in the host graph have this property, although the paths
whose center is last can number \(\Theta(m^2)\) at bounded arboricity, as in \(K_{2,r}\).

\emph{Adding the second source.} It remains to combine each copy of a core with the host vertices that could take the place of~\(x\). We call the host vertex
that takes the place of a pattern vertex its \emph{image}. To keep the notation simple, we write \(x\), \(v\), \(u\), and \(w\) also
for the images of these vertices. Vertex \(x\) must point to \(v\), and it must be
different from \(u\) and \(w\) and not adjacent to them. If we started from a core, we would have to search among the earlier neighbors of \(v\), and there could be many
of them. So we start from \(x\) instead. For each choice of \(x\), we choose \(v\) from the short forward list \(N^+(x)\) and look up
the cores that contain this vertex as their~\(v\). The other two vertices of such a core, \(u\) and \(w\), must avoid
the set
\[
 S_x=N^+(x)\cup\{x\},
\]
which has at most \(d+1\) members. How can we list the cores that avoid \(S_x\) without looking at all the others?

The \emph{link graph} of a host vertex \(v\) is the graph that has one edge \(\{u,w\}\) for each core \(\{u,v,w\}\) in which this vertex is the image of the pattern
vertex~\(v\). Its vertices are the endpoints of these edges. In other words, its edges are the pairs of vertices that complete \(v\) to a core. A request then asks for the
edges of the link graph that have no endpoint in~\(S_x\). A member of \(S_x\) can rule out many edges only if it has a high degree in the link graph.
We call a vertex of the link graph \emph{heavy} if it is one of the \(2d+4\) vertices of highest degree, with ties broken arbitrarily. If the link graph has fewer than \(2d+4\) vertices, then all of them are heavy.
We choose the number \(2d+4\) because \(S_x\) has at most \(d+1\) members, so it contains fewer than half of \(2d+4\) heavy vertices.
We store the edges at each heavy vertex in a separate list, and we store all remaining edges in one more list. For a request, we first check which heavy vertices lie in \(S_x\), and we skip the
lists of these vertices entirely, each in a single step. In the lists that we do scan, the members of \(S_x\) rule out only
few edges. In this way, a request takes \(O(d^2+r)\) time if it lists \(r\) cores, no matter how many cores \(S_x\) rules out (Lemma~\ref{lem:avoidset}).

A listed core can still fail. The set \(S_x\) contains only the later neighbors of \(x\), but \(u\) or \(w\) can also be an earlier
neighbor of~\(x\). In this case \(x\) lies in the forward list of \(u\) or~\(w\), so we charge the failed trial to the
core and to the position of \(x\) in this forward list. There are only \(O(d)\) such positions for each core.

Figure~\ref{fig:singlecore}(b)--(d) shows an example, in which the host vertices are numbered in a degeneracy order. Six cores have the vertex
\(9\) as their image of~\(v\). In four of them, \(10\) is the image of \(w\), so \(10\) has the highest degree in the link graph. To keep the example small, we treat only \(10\) as heavy, instead of
\(2d+4=8\) vertices. For the request
with \(x\mapsto8\), we have \(S_x=\{8,9,10\}\). Since \(10\) lies in \(S_x\), we skip these four cores in one step, and
we scan only the edges \(\{4,7\}\) and \(\{5,6\}\). The first one gives the induced path with the vertices \(8,9,4,7\), in this order. The second one is a failed trial, because
\(6\) points to~\(8\), and we charge it to this core and the position of \(8\) in \(N^+(6)\). The same two lists also
answer the requests for all other earlier neighbors of~\(9\).

\emph{Other graphlets.} The same scheme lists the five-cycle (Figure~\ref{fig:c5} in Appendix~\ref{app:omit-core}). There the second source has two neighbors in the core,
and again two vertices of the core must avoid~\(S_x\). When more than two vertices of a core must avoid \(S_x\), we store the cores in a \emph{disjointness index}, which generalizes
the lists of the heavy vertices. It groups the cores by subsets that many of them share, so that the \(r\) cores disjoint from a forbidden set of size \(s\) are reported in \(O((s+1)^p+r)\) time, where \(p\) is the number of core vertices that must avoid the set (Lemma~\ref{lem:avoidall}).
We call a graphlet \emph{single-core} if every acyclic orientation of it has at most two sources, one of which reaches all vertices except possibly the other source.
These are exactly the graphlets whose complement has no triangle and no four-cycle (Lemma~\ref{lem:twosource}), and our method lists all of them (Theorem~\ref{thm:twosource}).

\bfparagraph{Idea 3. Tuple splitting.}
In some copies there are two sources, and each of them reaches only a part of the
copy. 
Our running example is the \emph{bowtie}, which consists of two triangles
that share a vertex~\(z\). 
Suppose that a degeneracy order directs both triangles
toward~\(z\), as in Figure~\ref{fig:tuplesplit}(a). Then \(x\) and \(x'\) are the
sources. The source \(x\) reaches only its own triangle \(xyz\), and \(x'\)
reaches only \(x'y'z\). Each triangle alone is easy to find from its source by
following forward lists. The difficulty is to combine them. Two triangles with the
same last vertex \(z\) form an induced bowtie only if they have no
other vertex in common and no edge joins a vertex of one to a vertex of the other,
apart from the edges at~\(z\).

\begin{figure}[!htb]
\centering
\scalebox{\ideaFigureScale}{%
\begin{tikzpicture}[gdiagram,
  hv/.style={gvertex,minimum size=5.2mm},
  hl/.style={->,draw=resultcyan!50!black,line width=.6pt,shorten >=.3pt}]
  % (a) the oriented bowtie
  \node[gtitle,anchor=west] at (-.45,3.05) {(a) Oriented bowtie};
  \coordinate (cx) at (0,2.2); \coordinate (cy) at (0,.75); \coordinate (cz) at (1.35,1.475);
  \coordinate (cxp) at (2.7,2.2); \coordinate (cyp) at (2.7,.75);
  \begin{scope}[transparency group,opacity=.55]
    \path[fill=resultcyan!38,draw=resultcyan!38,line width=8.6mm,line join=round] (cx)--(cy)--(cz)--cycle;
  \end{scope}
  \begin{scope}[transparency group,opacity=.55]
    \path[fill=orange!38,draw=orange!38,line width=8.6mm,line join=round] (cxp)--(cyp)--(cz)--cycle;
  \end{scope}
  \node[gvertex,line width=1.2pt] (x) at (cx) {\(x\)}; \node[gvertex] (y) at (cy) {\(y\)};
  \node[gvertex] (z) at (cz) {\(z\)};
  \node[gvertex,line width=1.2pt] (xp) at (cxp) {\(x'\)}; \node[gvertex] (yp) at (cyp) {\(y'\)};
  \foreach \s/\t in {x/y,x/z,y/z,xp/yp,xp/z,yp/z}{\draw[garc] (\s)--(\t);}
  \node[align=center] at (.1,-.08) {reach set\\[-1pt]of \(x\)};
  \node[align=center] at (2.6,-.08) {reach set\\[-1pt]of \(x'\)};
  % (b) the host graph in degeneracy order
  \node[gtitle,anchor=west] at (4.15,3.05) {(b) Host graph in degeneracy order};
  \foreach \i in {1,2,4,5,6,7}{\node[hv] (h\i) at (3.45+1.08*\i,1.65) {\(\i\)};}
  \node[hv,fill=resultcyan!30,line width=1.4pt] (h3) at (3.45+1.08*3,1.65) {\(3\)};
  \node[hv,fill=black!12] (h8) at (3.45+1.08*8,1.65) {\(8\)};
  \draw[garc,line width=1.6pt] (h1) to[out=48,in=132] (h3);
  \foreach \s/\t in {h2/h3,h3/h4,h4/h5,h6/h7}{\draw[garc,line width=1.6pt] (\s)--(\t);}
  \draw[hl] (h7)--(h8);
  \draw[hl] (h6) to[out=-50,in=-158] (h8);
  \draw[hl] (h5) to[out=-54,in=-144] (h8);
  \draw[hl] (h4) to[out=-56,in=-130] (h8);
  \draw[hl] (h3) to[out=-58,in=-116] (h8);
  \draw[hl] (h2) to[out=-60,in=-102] (h8);
  \draw[hl] (h1) to[out=-62,in=-88] (h8);
  % (c) the table of pairs
  \begin{scope}[shift={(0,-4.75)}]
  \node[gtitle,anchor=west] at (-.45,3.75) {(c) All pairs of tuples in the group of \(z\mapsto8\)};
  \node[gtitle] at (.35,2.72) {Left};
  \node[gtitle] at (3.75,3.18) {Right};
  \fill[resultcyan!12] (-.35,2.42) rectangle (6.3,.98);
  \fill[resultcyan!32] (5.25,2.42) rectangle (6.3,.98);
  \foreach \t [count=\i from 0] in {{1,3},{2,3},{3,4},{4,5},{6,7}}{\node at (1.65+1.03*\i,2.72) {\((\t)\)};}
  \node at (.35,2.18) {\((1,\boldsymbol3)\)};
  \node at (.35,1.70) {\((2,\boldsymbol3)\)};
  \node at (.35,1.22) {\((\boldsymbol3,4)\)};
  \node at (.35,.74) {\((4,5)\)};
  \node at (.35,.26) {\((6,7)\)};
  \draw[resultcyan!65!black,line width=.6pt] (-.35,2.42)--(6.3,2.42) (-.35,.98)--(6.3,.98);
  \draw[resultcyan!60!black] (1.05,2.92)--(1.05,.02);
  \foreach \i in {0,1,2,3}{\foreach \y in {2.18,1.70,1.22,.74}{\node at (1.65+1.03*\i,\y) {\(\times\)};}
    \fill[resultcyan!60!black] (1.65+1.03*\i,.26) circle (2.3pt);}
  \foreach \y in {2.18,1.70,1.22,.74}{\fill[resultcyan!60!black] (5.77,\y) circle (2.3pt);}
  \node at (5.77,.26) {\(\times\)};
  % (d) the two smaller problems
  \node[gtitle,anchor=west] at (7.55,3.05) {(d) Splitting on \(v=3\)};
  \node[gbox,minimum width=4.6cm,inner ysep=3.5pt] (child) at (10.0,1.98)
    {Left \([(1),(2),(4)]\)\\[1pt]Right \([(6,7)]\)\\[1pt]Erase \(3\), filter the right list.};
  \node[gbox,fill=white,minimum width=4.6cm,inner ysep=3.5pt] (rest) at (10.0,.42)
    {Left \([(4,5),(6,7)]\)\\[1pt]Right: all five tuples\\[1pt]Keep the entire right list.};
  \draw[garc] (6.42,1.70) -- (child.west|-0,1.70);
  \draw[garc] (6.42,.50) -- (rest.west|-0,.50);
  \end{scope}
\end{tikzpicture}}
\caption{Tuple splitting for the bowtie. (a)~Both triangles point to the shared
vertex \(z\), and neither source (bold circles) reaches the other triangle. (b)~A host graph
whose vertices are numbered in a degeneracy order, with
ties broken by the smaller number, and here \(d=2\). Each edge is drawn as an arrow from its earlier to its later endpoint. All
other vertices point to \(8\), which is the image of \(z\), so every edge that is not incident to \(8\) (thick arrows) forms a triangle
with \(8\) and gives one tuple. (c)~The left and
right lists contain the same five tuples. Dots mark compatible pairs and crosses mark
incompatible ones. The vertex \(v=3\) alone causes all twelve crosses in the shaded rows.
(d)~Splitting on \(3\) replaces the table by two smaller ones, and the crosses in the
shaded rows are never tested. The eight dots are the four induced bowties with center \(8\), each found twice, since its two triangles can
be exchanged. We report it once.}\label{fig:tuplesplit}
\end{figure}
Here is how we combine them, for the bowtie and for other patterns with two sources. The images of the
pattern vertices that one source reaches form a \emph{partial copy}. For the bowtie, every partial copy is a triangle.
We list the partial copies for one source on the \emph{left side} and those for the other source on the \emph{right side}.
Two partial copies can belong to the same copy only if they agree on the images of the \emph{shared} vertices, which
are the pattern vertices that both sources reach. In the bowtie, the only shared vertex is~\(z\).
So we group the partial copies by the images of the shared vertices. Within a group, these images are fixed, and we describe each partial copy
by the \emph{tuple} of its other images. For the bowtie, these are the images of \((x,y)\) on the left side and of \((x',y')\) on the right side.
A left tuple and a right tuple are \emph{compatible} if they are disjoint and no
edge joins them, and every compatible pair gives a copy. A group can contain many
more incompatible pairs than compatible ones, so we cannot afford to test all
pairs.

Fortunately, incompatible pairs have common causes. Whenever more than half
of the pairs are incompatible, there is a vertex \(v\) in a tuple of one side that by itself
rules out a constant fraction of the tuples of the other side, because
they contain \(v\) or a neighbor of~\(v\). If \(v\) occurs in many
left tuples, then testing all pairs would rule out the same right
tuples again and again, once for each of these left tuples. \emph{Tuple splitting} rules them
out only once, by handling all left tuples that contain \(v\) together:
\begin{itemize}
\item For the left tuples that contain \(v\), we scan the right list once and keep only the right
tuples that \(v\) does not rule out. Now all constraints that involve \(v\) have been checked, so we erase
\(v\) from these left tuples and recurse on the shorter tuples and the filtered right list.
\item The left tuples that do not contain \(v\) still use the entire right list, and we
continue with them in the same way.
\end{itemize}
In the same way, we can split on a vertex of the right tuples. We stop when no vertex rules out
a constant fraction of the other side. Then at least half of the remaining pairs are compatible, so we can test
all of them, and the copies that we find pay for the pairs that fail.

Figure~\ref{fig:tuplesplit}(b)--(d) shows an example, in which the host vertices are numbered in a
degeneracy order. Five triangles have vertex~\(8\) as their last vertex, and they give the
tuples \((1,3)\), \((2,3)\), \((3,4)\), \((4,5)\), and~\((6,7)\). Both sides of
the bowtie look the same, so these five tuples form the left list as well as the right list. We
choose \(v=3\), which occurs in three of the left tuples. It rules out four of the five right tuples, namely the
three that contain~\(3\) and also \((4,5)\), because \(3\) and \(4\) are adjacent. One scan of
the right list finds this out for all three left tuples together and leaves only \((6,7)\). After we erase \(3\),
the left tuples \((1)\), \((2)\), and \((4)\) are all compatible with \((6,7)\), which gives three bowties.

A pattern with no three pairwise nonadjacent vertices has at most two sources,
since sources are pairwise nonadjacent. The reach sets of the sources together cover
the pattern, so tuple splitting lists its copies
(Theorem~\ref{thm:indtwo}). Section~\ref{sec:tuplegroups} gives the details, including the choice of~\(v\). The single-core graphlets are special cases,
for which Idea~2 gives a more direct search.

\begin{figure}[!htb]
\centering
\scalebox{\ideaFigureScale}{%
\begin{tikzpicture}[gdiagram,
  hv/.style={gvertex,minimum size=5.4mm},
  hl/.style={->,draw=resultcyan!50!black,line width=.6pt,shorten >=.3pt},
  im/.style={line width=1.5pt},
  ap/.style={fill=resultcyan!25}]
  % (a) the oriented path
  \node[gtitle,anchor=west] at (-.45,2.75) {(a) Oriented path \(P_6\)};
  \coordinate (cc) at (0,1.75); \coordinate (cu) at (.72,.55); \coordinate (ca) at (1.44,1.75);
  \coordinate (cv) at (2.16,.55); \coordinate (cb) at (2.88,1.75); \coordinate (cw) at (3.6,.55);
  \begin{scope}[transparency group,opacity=.55]
    \path[fill=resultcyan!38,draw=resultcyan!38,line width=8mm,line join=round] (cu)--(ca)--(cv)--cycle;
  \end{scope}
  \begin{scope}[transparency group,opacity=.55]
    \path[fill=orange!38,draw=orange!38,line width=8mm,line join=round] (cv)--(cb)--(cw)--cycle;
  \end{scope}
  \foreach \t in {c,a,b}{\node[gvertex,line width=1.2pt] (\t) at (c\t) {\(\t\)};}
  \foreach \t in {u,v,w}{\node[gvertex] (\t) at (c\t) {\(\t\)};}
  \foreach \s/\t in {c/u,a/u,a/v,b/v,b/w}{\draw[garc] (\s)--(\t);}
  \node[align=center] at (1.05,-.3) {reach set\\[-1pt]of \(a\)};
  \node[align=center] at (3.27,-.3) {reach set\\[-1pt]of \(b\)};
  % (b) the host graph
  % what is known before the query
  \node[gtitle,anchor=west] at (5.3,2.75) {Known images};
  \node[anchor=west] at (5.3,2.1) {From the reach set of \(a\):};
  \node[anchor=west] at (9.0,2.1) {\(a\mapsto3,\quad u\mapsto11,\quad v\mapsto7\)};
  \node[anchor=west] at (5.3,1.5) {From the reach set of \(b\):};
  \node[anchor=west] at (9.0,1.5) {\(v\mapsto7,\quad b\mapsto6,\quad w\mapsto8\)};
  \node[gtitle,anchor=west] at (5.3,.8) {Wanted};
  \node[anchor=west,align=left] at (5.3,.02) {An image of \(c\) that points to \(U=\{11\}\)\\[1pt] and avoids \(T=\{3,7,6,8\}\).};
  % (b) the host graph
  \begin{scope}[shift={(0,-3.3)}]
  \node[gtitle,anchor=west] at (-.45,2.0) {(b) Host graph in degeneracy order};
  \foreach \i in {1,2,4,5,9}{\node[hv,ap] (h\i) at (-1.1+1.2*\i,0) {\(\i\)};}
  \foreach \i in {3,10}{\node[hv,ap,im] (h\i) at (-1.1+1.2*\i,0) {\(\i\)};}
  \foreach \i in {6,7,8,11}{\node[hv,im] (h\i) at (-1.1+1.2*\i,0) {\(\i\)};}
  \draw[hl] (h1) to[out=52,in=126,looseness=.8] (h6);
  \draw[hl] (h2) to[out=46,in=146,looseness=.8] (h6);
  \draw[hl] (h4) to[out=42,in=142,looseness=.85] (h7);
  \draw[hl] (h5) to[out=36,in=160,looseness=.85] (h7);
  \draw[garc,line width=1.6pt] (h3) to[out=50,in=122,looseness=.8] (h7);
  \draw[garc,line width=1.6pt] (h6)--(h7);
  \draw[garc,line width=1.6pt] (h6) to[out=-38,in=-142] (h8);
  \draw[hl] (h7) to[out=38,in=142] (h9);
  \draw[hl] (h8)--(h9); \draw[hl] (h9)--(h10);
  \draw[garc,line width=1.6pt] (h10)--(h11);
  \draw[hl] (h9) to[out=-38,in=-164] (h11);
  \draw[hl] (h5) to[out=-46,in=-150,looseness=.72] (h11);
  \draw[hl] (h4) to[out=-48,in=-138,looseness=.72] (h11);
  \draw[garc,line width=1.6pt] (h3) to[out=-50,in=-124,looseness=.72] (h11);
  \draw[hl] (h2) to[out=-52,in=-109,looseness=.72] (h11);
  \draw[hl] (h1) to[out=-54,in=-92,looseness=.72] (h11);
  \foreach \i/\r/\dx/\dy in {3/a/0/.5,6/b/-.04/-.5,7/v/.12/.5,8/w/.06/-.5,10/c/0/.5,11/u/0/.5}{%
    \node[inner sep=1pt] at (-1.1+1.2*\i+\dx,\dy) {\(\boldsymbol\r\)};}
  \end{scope}
  % (c) the exclusion tree
  \begin{scope}[shift={(0,-8.85)}]
  \node[gtitle,anchor=west] at (-.45,2.45) {(c) Exclusion tree for the apex list \(C^-(\{11\})\)};
  \node[gbox,fill=resultcyan!18,minimum width=2.95cm] (root) at (1.05,1.0) {\([1,2,3,4,5,9,10]\)};
  \node[gbox,fill=resultcyan!18,minimum width=2.25cm] (l7) at (4.95,1.6) {\([1,2,9,10]\)};
  \node[gbox,fill=white,minimum width=2.25cm] (l6) at (4.95,.4) {\([3,4,5,9,10]\)};
  \node[gbox,fill=resultcyan!18,minimum width=1.35cm] (l76) at (7.95,1.6) {\([9,10]\)};
  \node[gbox,fill=white,minimum width=1.35cm] (l67) at (7.95,.4) {\([9,10]\)};
  \draw[garc,line width=1.6pt] (root.east)--node[above=1pt,pos=.42]{\(7\)}(l7.west);
  \draw[garc,dashed] (root.east)--node[below=1pt,pos=.42]{\(6\)}(l6.west);
  \draw[garc,line width=1.6pt] (l7)--node[above=1pt]{\(6\)}(l76);
  \draw[garc,dashed] (l6)--node[above=1pt]{\(7\)}(l67);
  \draw[resultcyan!38] (9.0,-.05)--(9.0,2.6);
  \node[gtitle,anchor=west] at (9.2,2.45) {Query: \(T=\{3,7,6,8\}\)};
  \node[anchor=west] at (9.2,1.85) {\(7\) blocks \(3,4,5\).};
  \node[anchor=west] at (9.2,1.35) {\(6\) blocks \(1,2\).};
  \node[anchor=west] at (9.2,.85) {Scan \([9,10]\): \(7\to9\).};
  \node[anchor=west,gtitle] at (9.2,.3) {Result: \(c\mapsto10\)};
  \end{scope}
\end{tikzpicture}}
\caption{Finding a remaining source with an exclusion tree. (a)~The reach sets of the sources
\(a\) and \(b\) contain all non-sources. The third source \(c\) lies in neither of them, but its neighbor
\(u\) is reached from \(a\). (b)~A host graph whose vertices are numbered in a degeneracy order, with ties broken by
the smaller number, and here \(d=2\). The shaded vertices are the earlier neighbors of \(11\), the image of \(u\), and they form
its apex list. The bold circles and arrows show the copy of \(P_6\) that the query finds, with
the roles of its vertices written next to them. (c)~The part of the exclusion tree whose edges are labeled \(6\)
and~\(7\). Other edges are not shown. The child on the edge labeled \(7\) stores the
list without \(3\), \(4\), and \(5\), which point to \(7\), and so on. The query follows the solid path. The final scan
rejects \(9\), because \(7\) points to it. To keep the example simple, the images of both reach sets are already known here. The algorithm in Section~\ref{sec:sixindex} asks its
first query earlier, when it knows only the images of \(a\), \(u\), and~\(v\).}\label{fig:exclusion}
\end{figure}
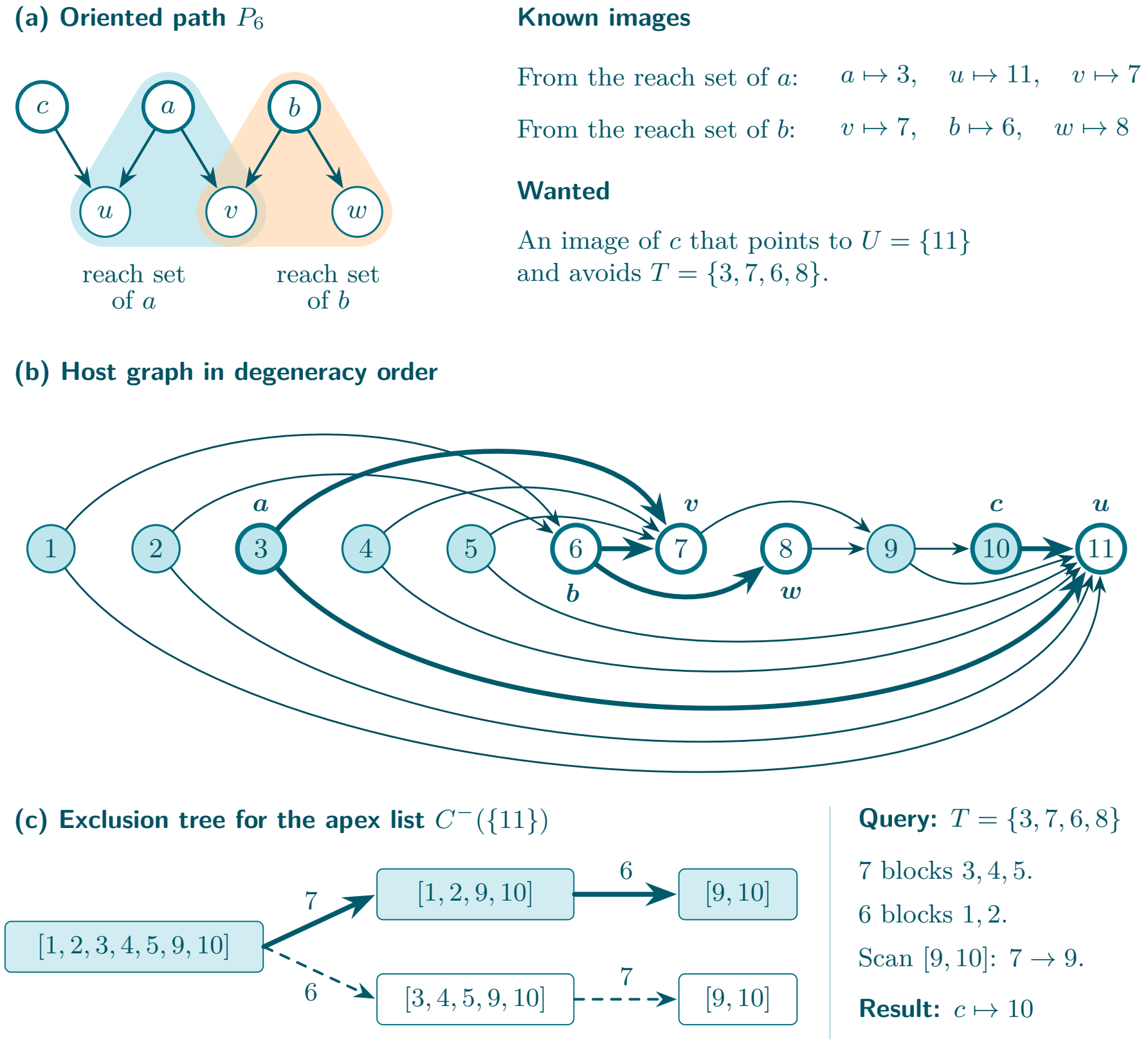

\bfparagraph{Idea 4. Reach covers and exclusion trees.}
Our last idea gives one algorithm that lists every connected pattern with at
most six vertices except the six-cycle, including those already covered by
Ideas~1--3. It combines apex lists and tuple splitting with two new
ingredients, reach covers and exclusion trees. Our running example is the
induced six-vertex path \(P_6\), oriented as
\[
 c\to u\leftarrow a\to v\leftarrow b\to w,
\]
as shown in Figure~\ref{fig:exclusion}(a). This orientation has three sources, \(c\), \(a\), and~\(b\).

\emph{Reach covers.} The source \(a\) reaches \(u\) and \(v\), and the source \(b\) reaches \(v\) and \(w\).
So the reach sets of these two sources already contain every vertex that is not a source. The third source,
\(c\), lies in neither reach set, but its only neighbor \(u\) lies in the reach set of~\(a\). Something
similar happens in general. In every acyclic orientation of a connected graph with at most six vertices,
except the alternating orientation of the six-cycle, there are two sources, possibly
equal, whose reach sets contain every non-source, and every other source
has all its neighbors in the first of these reach sets
(Lemma~\ref{lem:sixcover}). We list the
images of the two reach sets by following forward lists and join them by
tuple splitting, as in Idea~3. What remains is to find the images of the other sources, such as~\(c\).

\emph{Exclusion trees.} Suppose that we know the images of \(a\), \(u\), \(v\), \(b\), and \(w\).
The image of \(c\) must satisfy two conditions. It must point to the image of \(u\), and it must
avoid the images of \(a\), \(v\), \(b\), and \(w\), which means that it differs from all of them
and is not adjacent to any of them. In general, let \(U\) be the set of images of all neighbors of the source that we are looking for, and
let \(T\) be the set of the other known images. By the first condition, the source lies in the apex list \(C^-(U)\) of
Idea~1. But this list can be long, and most of its entries may
violate the second condition, so we cannot afford to scan it for every choice of~\(T\).

Again, many failures have a common cause. We say that a vertex \(y\) \emph{blocks} the entries of a list
that are equal to \(y\) or point to~\(y\). An \emph{exclusion tree} for \(C^-(U)\) prepares for
the vertices that block many entries. Its root stores the list
\(C^-(U)\). For every vertex \(y\) that blocks more than a small constant fraction of
the list, the root has a child, connected by an edge labeled~\(y\), which stores the
list without the entries that \(y\) blocks. Each child has
children of its own, defined in the same way for its shorter list. For a query with a set \(T\), we start at the root. As long as some
member of \(T\) that we have not used yet labels an edge to a child, we follow this
edge, which removes all entries that this member blocks in a single step. When we stop,
every remaining member of \(T\) blocks only a small fraction of the current list. We then scan this list.
Either it is short, or most of its entries are valid, and then the copies pay for the scan.

Figure~\ref{fig:exclusion}(b)--(c) shows an example. The images of \(a\), \(u\), and \(v\) are \(3\),
\(11\), and \(7\), and the images of \(b\) and \(w\) are \(6\) and~\(8\). So
\(U=\{11\}\) and \(T=\{3,7,6,8\}\), and the
root stores the apex list \([1,2,3,4,5,9,10]\) of~\(U\). The vertex \(7\) blocks \(3\) (the image of \(a\) itself), \(4\), and~\(5\), and the vertex \(6\) blocks \(1\) and~\(2\).
Following the edges labeled \(7\) and \(6\) removes these five entries in two steps and leads to the list \([9,10]\).
The scan of this list is still necessary, because the tree takes into account only edges that leave the entries. An edge
can also enter an entry from a member of~\(T\), but such edges are few, since each member
of \(T\) has at most \(d\) later neighbors. Here \(7\) points to \(9\), so we reject~\(9\). The only possible image of \(c\) is \(10\), and
we have found the induced path with the vertices \(10,11,3,7,6,8\), in this order. Section~\ref{sec:sixindex} gives the
details. The algorithm there starts the query as soon as it knows the images of the first reach set,
before it joins the two reach sets, because two partial copies that fit together may still leave no
possible image for~\(c\).

\emph{The exception.} If we add the edge \(c\to w\) to the path in Figure~\ref{fig:exclusion}(a), we get the
six-cycle in its alternating orientation. Now the neighbors \(u\) and \(w\) of \(c\) lie in different reach
sets, and neither reach set contains both of them. By symmetry, the same happens for every
choice of two sources, so our method does not apply. This is not just a weakness of our method.
Subdividing every edge of a graph turns its triangles into induced
six-cycles in a graph of degeneracy two, and this reduction shows that, under the
triangle detection conjecture, no algorithm can list the induced six-cycles within our time bound
(Theorem~\ref{prop:c6}).

\section{\texorpdfstring{Complete multipartite graphlets}{Complete multipartite graphlets}}\label{sec:classical}
This section gives the algorithm for complete multipartite graphlets and its analysis. Omitted proofs and further details are in Appendix~\ref{app:omit-multi}.

\ifFull
\subsection{\texorpdfstring{Degeneracy orders and apex indexes}{Degeneracy orders and apex indexes}}\label{sec:apex}
\else
\label{sec:apex}% the subsection heading is left out of the WADS version
\fi
\bfparagraph{Degeneracy orders and forward lists.}
All our searches start from a degeneracy order, which is produced by repeatedly
deleting a vertex of minimum remaining degree, and the degeneracy \(d\) is the
largest degree that a vertex has at the moment of its deletion. Storing the vertices in buckets indexed by their current degree allows the smallest-degree vertex to be found in time proportional to its degree, giving total time \(O(n+m)\)~\cite{matula}.
\ifFull
A star has a center of degree \(n-1\) but degeneracy one,
planar graphs have degeneracy at most five, and \(d\) is small for many real-world networks \cite{ShinER18,EppsteinLofflerStrash13}.
\fi
Moreover \(d\le2\alpha-1\) when
\(m\ge1\), because every subgraph with \(j\ge2\) vertices has at most
\(\alpha(j-1)\) edges and hence a vertex of degree at most \(2\alpha-1\).

We write~\(\prec\) for the
degeneracy order and \(N^+(v)\) for the \emph{forward list} of the neighbors that follow
\(v\) in this order, sorted by~\(\prec\). Define \(d^+(v)=|N^+(v)|\). We direct every edge from its earlier to its later endpoint. When the direction
matters, we call the directed edge an \emph{arc} and write it as \(u\to v\). The earlier endpoint \(u\) is the \emph{tail} of the arc, and the later endpoint \(v\) is its \emph{head}. We use the same words
for the directed edges in an orientation of a graphlet. Every edge
lies in exactly one forward list, for its earlier endpoint, and
\[
 d^+(v)\le\min\{\deg v,\ d\}\qquad\text{for every vertex }v.
\]
For \(j\ge1\), let \(\Pi_j=\sum_v\binom{d^+(v)}j\) be the number of pairs
\((v,R)\) with \(R\subseteq N^+(v)\) and \(|R|=j\). Thus \(\Pi_1=m\), and
since \(\binom xj\le x\,d^{j-1}/j!\) for \(0\le x\le d\),
\begin{equation}\label{eq:pij}
 \Pi_j\ \le\ \frac{d^{\,j-1}m}{j!}\qquad\text{for every }j\ge1.
\end{equation}

\ifFull
Our size bounds are stated in terms of \(d\) and the numbers \(\Pi_j\), which are often
much smaller than their worst-case values. When a bound in terms of \(m\)
alone is wanted, we use the following square-root bounds.

\begin{lemma}\label{lem:sqrtL}
Every graph with \(m\ge1\) edges satisfies \(d(d+1)/2\le m\). Consequently
\(\alpha\le d<\sqrt{2m}\). 
\end{lemma}

Chiba and Nishizeki give the related bound
\(\alpha\le\lceil\sqrt{2m+n}/2\rceil\) \cite[Lemma~1]{cn}.
%Lemma~\ref{lem:sqrtL} avoids the dependence on \(n\)
%and is proved in Appendix~\ref{app:omit-multi}.
\fi

A clique can be found within the forward list of its earliest vertex, since
its other vertices follow that vertex and are adjacent to it~\cite{cn}. In the
other complete multipartite graphlets, the vertices in the same part as the
earliest vertex are not adjacent to it, so they are not in its forward list.
We therefore add one table to the degeneracy order, the apex index, which
lists for every small set of vertices its common neighbors that precede it in
the order. We define the index for pairs of vertices and then for larger sets.

\ifFull
\bfparagraph{Second sources.}
For graphlets other than cliques, the stored order matters for a different
reason. Fix a copy \(Q\) of \(H\). Call a vertex of \(Q\) a \emph{source} of
\(Q\) if all its neighbors in \(Q\) follow it in~\(\prec\). The earliest
vertex of \(Q\) is always a source. Two sources are never adjacent, since
the later of two adjacent vertices has an earlier neighbor. A clique
therefore has exactly one source. A square can have two. In the square
\(u,x,z,y\) with \(u\prec z\prec x\prec y\), the opposite vertices \(u\) and
\(z\) are both sources. Every vertex \(v\) of \(Q\) that is not a source has
an earlier neighbor \(v'\) in \(Q\), and then \(v\in N^+(v')\). A search
that has already chosen \(v'\) can therefore choose \(v\) from a list of at
most \(d\) candidates. A later source \(z\) cannot be found in this way,
because \(z\) lies in none of the forward lists of its neighbors in \(Q\).
Instead, \(z\) is a common \emph{earlier} neighbor of those neighbors. Without an index, a direct enumeration may scan an entire neighborhood of a chosen vertex, at a cost
of up to its degree. We now store, for every pair of vertices, their
common earlier neighbors.
\fi

\bfparagraph{The apex index.}
A \emph{forward wedge} is a triple \((v;p,q)\) with \(p,q\in N^+(v)\) and
\(p\prec q\). We call \(v\) its center and \(p,q\) its ends. For \(p\prec q\)
let
\[
 C^-(p,q)=\{v:\ p,q\in N^+(v)\},\qquad c^-_{pq}=|C^-(p,q)| .
\]
Thus \(C^-(p,q)\) is the set of common neighbors of \(p\) and \(q\) that
precede both of them, and \(c^-_{pq}\) is the number of forward wedges with
ends \(p\) and \(q\). A vertex adjacent to every member of a set
of vertices is an \emph{apex} of the set. We call the members of
\(C^-(p,q)\) the \emph{earlier apexes} of the pair \(p,q\), and
\(C^-(p,q)\) its \emph{apex list}. The table of the apex lists of all pairs
is the \emph{pair apex index} \(\mathcal A_{\{2\}}\), with \(\mathcal A_{\{2\}}[\{p,q\}]=C^-(p,q)\).

\ifFull
For example, in the host of Figure~\ref{fig:apex-example},  the search for squares in Algorithm~1 starts from \(a\) and the pair \(x,y\) in \(N^+(a)\) and looks for the fourth vertex of a square among the common neighbors of \(x\) and \(y\). A common neighbor that precedes \(x\) and \(y\), such as \(b\) or \(c\), is a second source of the square and lies in no forward list of \(x\) or \(y\), but the apex list \(\mathcal A_{\{2\}}[\{x,y\}]=C^-(x,y)=[a,b,c]\) supplies it. A later common neighbor, such as \(v\) or \(w\), lies in the forward list \(N^+(x)\) instead.
\fi

Let \(\Pi_2=\sum_v\binom{d^+(v)}2\) be the number of
forward wedges, and let \(\Pi_3=\sum_v\binom{d^+(v)}3\) be the number of
\emph{forward triples}, the sets of three members of one forward list. Let
\(T\) be the number of triangles.

\begin{lemma}[Forward wedges and triples]\label{lem:forward}
Every graph satisfies \(\sum_vd^+(v)=m\), \(\sum_{p\prec q}c^-_{pq}=\Pi_2\),
and
\[
 T\ \le\ \Pi_2\ \le\ \frac{(d-1)m}2,\qquad
 \Pi_3\ \le\ \frac{(d-1)(d-2)m}6 .
\]
If \(m\ge1\), then \(\Pi_2\le(\alpha-1)m\) and \(\Pi_3\le2\alpha^2m/3\).
\end{lemma}

\bfparagraph{All complete multipartite graphlets.}
A graph is \emph{complete multipartite} if its vertices can be split into
parts so that two vertices are adjacent exactly when they lie in different
parts. We write \(K_{a_1,\ldots,a_p}\) for the complete multipartite graph
with parts of sizes \(a_1,\ldots,a_p\). It is connected exactly when
\(p\ge2\).  Examples are the square \(K_{2,2}\), the diamond \(K_{1,1,2}\), the book \(K_{1,1,3}\), and the clique \(K_k\), whose \(k\) parts have size one. In such a
graphlet, two nonadjacent vertices lie in the same part and therefore have
the same neighbors. A search can choose all members of a part from one list,
the common neighbors of the other parts. Once the chosen vertices are known to be distinct, in the right order, and common neighbors of the other parts, the only tests that can still fail among
them are nonadjacency tests between members of this list. A long list
contains many independent sets, so these failures are paid for by copies.
The following lemmas and theorem make this precise for every complete
multipartite graphlet.

\begin{lemma}[Large sets contain many independent sets]\label{lem:indepsets}
Let \(a\ge2\), and let \(S\) be a set of \(g\ge4a^2(d+1)\) vertices. Then at
least \(g^a/(4\cdot a!)\) of the \(a\)-element subsets of \(S\) are
independent. Consequently, if \(S\) has at most \(D\) independent
\(a\)-element subsets, then \(g^a\le4\cdot a!\cdot D\).
\end{lemma}

 We now extend the apex lists from pairs to larger sets. For a set \(R\) of
vertices let
\[
 C^-(R)=\{v:\ R\subseteq N^+(v)\},\qquad c^-(R)=|C^-(R)|,\qquad
 c(R)=\Bigl|\bigcap_{x\in R}N(x)\Bigr| ,
\]
and let \(\Pi_j=\sum_v\binom{d^+(v)}j\) be the number of pairs \((v,R)\) with
\(R\subseteq N^+(v)\) and \(|R|=j\). Thus \(\Pi_1=m\), and \(\Pi_2\) and
\(\Pi_3\) are as before. We call \(C^-(R)\) the \emph{apex list} of
\(R\), and the table of the apex lists of all sets \(R\) with \(|R|\in J\)
the \emph{apex index} for \(J\). The pair apex index is the case \(J=\{2\}\),
and we speak of the \emph{triple} and \emph{quadruple apex indexes} for
\(J=\{3\}\) and \(J=\{4\}\). For \(J=\{1\}\) the apex list of a single vertex
\(x\) is the list of its earlier neighbors. Figure~\ref{fig:triple-apex} in Appendix~\ref{app:omit-multi} shows a triple apex list and how the algorithm of Section~\ref{sec:alg} uses it to search for \(K_5-e\).

\bfparagraph{Building the apex index.}
The apex index for a set \(J\) of positive integers is built by one scan of the
forward lists, which writes a record for every pair \((v,R)\) with
\(R\subseteq N^+(v)\) and \(|R|\in J\), followed by radix sorting
(Appendix~\ref{app:omit-multi}). We write \(\mathcal A_J\) for this index and
\(\mathcal A_J[R]\) for the lookup that returns \(C^-(R)\).

\begin{lemma}[Apex index]\label{lem:setindex}
For every \(j\ge1\), \(\Pi_j\le d^{j-1}m/j!\). For every fixed finite set \(J\) of
positive integers, one can build in \(O(n+m+\sum_{j\in J}\Pi_j)\) time an
index of this many words that answers  requests for the position of a vertex in \(\prec\) and for the length \(d^+(v)\) and the \(i\)th entry of \(N^+(v)\) and, for every set \(R\) with \(|R|\in J\), the
number \(c^-(R)\) and the \(i\)th member of \(C^-(R)\), each in \(O(\log n)\)
time. A batch of \(q\) requests for sets \(R\) with \(|R|\in J\) can be answered in
\(O(n+q+\sum_{j\in J}\Pi_j)\) time, after which each requested list can be read in constant time per entry.
\end{lemma}

The \(O(\log n)\) time for a single request comes from a binary search. Our listing algorithms
never pay this factor. They either visit the lists \(C^-(R)\) one after another, or they
collect their requests and answer them in batches.

\begin{lemma}[Common neighbors of a set]\label{lem:gammaR}
Let \(R\) be a nonempty set of vertices with earliest member \(x_0\), and let
\(\Gamma(R)\) be the list consisting of \(N^+(x_0)\) followed by \(C^-(R)\).
Every common neighbor of the vertices of \(R\) occurs in \(\Gamma(R)\) exactly
once. Every entry of the second part is a common neighbor, and an entry \(z\)
of the first part is one exactly when \(z\notin R\) and \(z\) is adjacent to
every member of \(R\) other than \(x_0\). Moreover,
\(c^-(R)\le c(R)\le|\Gamma(R)|\le d+c(R)\).
\end{lemma}

\ifFull
\subsection{\texorpdfstring{The algorithm}{The algorithm}}\label{sec:alg}
\else
\label{sec:alg}% the subsection heading is left out of the WADS version
\fi
\bfparagraph{Algorithm 1 (multipartite search).}
Given \(G\) and the part sizes of \(H\), \(\mathsf{Multipartite}(G,H)\)
builds \(\mathcal A_J\) for \(J=\{k-a:a\ge2\text{ is a part size of }H\}\).
Each query uses the vertices \(X\) outside the part being completed
as its key. It reports each vertex set inducing \(H\) once.
Compute a degeneracy order and its forward lists. For each distinct
part size \(a\ge2\) of \(H\), generate the records \((X,z)\) for
all \((k-a)\)-subsets \(X\) of \(N^+(z)\), over all vertices \(z\).
Sort the records by \(X\) to form the apex lists (Lemma~\ref{lem:setindex}). We need subsets of
size at most \(k-2\), because a larger subset could only be generated from a singleton part, which needs no completion.
In the loops below, choose each subset once in increasing list positions.
There is one empty subset.
\begin{enumerate}
\item For each vertex \(v\) and each distinct part size \(a\) of \(H\),
put \(i=k-a\). Choose each \(i\)-subset \(X\) of \(N^+(v)\) that
induces \(H\) with one part of size \(a\) deleted.
\item If \(a=1\), report \(\{v\}\cup X\) and continue with the next
\(X\). Otherwise put \(x=\min_\prec X\).
\item For each \(j=0,\ldots,a-1\), choose each \(j\)-subset \(Y\) of
\(N^+(x)\) and each \((a-1-j)\)-subset \(Z\) of \(\mathcal A_J[X]=C^-(X)\).
Skip a split before generating either subset if either list is too short.
\item Put \(P=\{v\}\cup Y\cup Z\). Report \(P\cup X\) if all of the following hold.
\begin{itemize}
\item \(P\) has \(a\) distinct vertices, is disjoint from \(X\),
and has earliest vertex \(v\).
\item Every vertex of \(Y\) is adjacent to every vertex of \(X\).
\item \(P\) is independent.
\end{itemize}
\end{enumerate}
Membership in \(C^-(X)\) guarantees adjacency
to \(X\). The independence test checks, in particular, that no vertex
of \(Z\) is adjacent to \(v\) or to a vertex of \(Y\).

\bfparagraph{Choices as positions.}
By Lemma~\ref{lem:gammaR}, the lists \(N^+(x)\) and \(C^-(X)\) of step~3
together form the list \(\Gamma(X)\), in which every common neighbor of \(X\)
occurs exactly once. Choosing \(Y\) and \(Z\) over all splits \(j\) is therefore
the same as choosing \(a-1\) increasing positions of \(\Gamma(X)\), of which
exactly \(j\) lie in its first part. In the analysis we count a choice only if
enough positions remain to finish it, and we apply the tests of step~4 once
all \(a-1\) positions have been chosen.

\bfparagraph{Why the search is small.}
Fix \(a\ge2\) and a set \(X\) that passes the test of step~1, that is, \(X\) induces \(H\) with
one part of size \(a\) deleted. Write \(b=|C^-(X)|\)
and \(h=|N^+(x)|\le d\). The test does not depend on \(v\), so there are \(b\) choices of \(v\), namely the members of \(C^-(X)\).
Summed over these choices and all splits, the number of trials is
\[
 b\sum_{j=0}^{a-1}\binom hj\binom b{a-1-j}
   =b\binom{h+b}{a-1}.
\]
For \(b<4a^2(d+1)\) this is \(O(bd^{a-1})\), and the lengths \(b\)
sum to at most \(O(md^{k-a-1})\). For \(b\ge4a^2(d+1)\), a constant fraction of the \(a\)-subsets of
\(C^-(X)\) are independent. Each gives a copy whose earliest part
is precisely that subset. Thus a long list pays for all the trials
with its key, including failed ones. Theorem~\ref{thm:multipartite} makes this precise.

\begin{theorem}[Multipartite listing]\label{thm:multipartite}
Let \(H=K_{a_1,\ldots,a_p}\) be a graphlet with \(p\ge2\) parts and
\(k=a_1+\cdots+a_p\ge3\) vertices, and let \(t\) be the number of its induced
copies. Algorithm~1 uses the index of Lemma~\ref{lem:setindex} for
\(J=\{k-a_i:\ a_i\ge2\}\), which has \(O(n+\alpha^{k-3}m)\) words and is built
in this time. The algorithm makes \(O(n+d^{k-2}m+t)\subseteq
O(n+\alpha^{k-2}m+t)\) trials, of which \(N=O(md^{k-2}+t)\) choose all \(k\)
vertices. It reports every induced copy of \(H\) exactly once, and it runs in
\(O(n+\alpha^{k-2}m+t)\) deterministic time in total, including the
construction of the index.
\end{theorem}

\ifFull
For cliques every part has size one, so \(J\) is empty and no apex lists are
needed. Algorithm~1 then chooses \(k-1\) pairwise adjacent members of
\(N^+(v)\), and since \(t\le\Pi_{k-1}\), Theorem~\ref{thm:multipartite} gives
the bound \(O(n+\alpha^{k-2}m)\) of Chiba and Nishizeki~\cite{cn}. For
\(K_{2,3}\) and the book \(K_{1,1,3}\) it gives \(O(n+\alpha^3m+t)\), and for every book its index is
the pair apex index, since \(J=\{2\}\). Stars use the apex lists of single
vertices, which are their lists of earlier neighbors.
\fi

\ifFull
\begin{corollary}[Graphlets covered]\label{cor:multipartitelist}
Exactly twelve of the twenty-nine graphlets of Figure~\ref{fig:graphlets}
are complete multipartite, namely \(1=K_{1,2}\), \(2=K_3\), \(4=K_{1,3}\),
\(5=K_{2,2}\), \(7=K_{1,1,2}\), \(8=K_4\), \(11=K_{1,4}\), \(20=K_{2,3}\),
\(22=K_{1,1,3}\), \(27=K_{1,2,2}\), \(28=K_{1,1,1,2}\), and \(29=K_5\), and
Theorem~\ref{thm:multipartite} applies to each of them. Among the \(112\)
connected graphs with six vertices, exactly ten are complete multipartite,
namely \(K_{1,5}\), \(K_{2,4}\), \(K_{3,3}\), \(K_{1,1,4}\), \(K_{1,2,3}\),
\(K_{2,2,2}\), \(K_{1,1,1,3}\), \(K_{1,1,2,2}\), \(K_{1,1,1,1,2}\), and
\(K_6\). For each of them, the induced copies can be listed in
\(O(n+\alpha^4m+t)\) time with an index of \(O(n+\alpha^3m)\) words.
\end{corollary}

The wheel \(K_{1,2,2}\) and the graph \(K_{1,1,1,2}=K_5-e\) are the most
interesting new cases with five vertices. For both, Theorem~\ref{thm:multipartite} lists the induced copies in \(O(n+\alpha^3m+t)\) time.
\fi

\ifFull
\subsection{\texorpdfstring{Where this approach stops}{Where this approach stops}}\label{sec:hybrid}
\else
\label{sec:hybrid}% the subsection heading is left out of the WADS version
\fi
Theorem~\ref{thm:multipartite} uses the fact that nonadjacent vertices of a complete
multipartite graphlet have the same neighbors.
In a pattern graph that is not complete multipartite there will exist
three vertices \(x,y,z\) with \((x,y)\in E\) and \(z\) adjacent to neither: \(y\) and \(z\) are nonadjacent but do not have the same neighbors. Attempting to extend a partial match for \(y\) and \(z\) by searching for \(x\) among the neighbors of \(y\) may produce a false positive, a vertex that is adjacent to \(z\), unlike \(x\), which therefore fails to produce a copy of the graphlet. Unlike in the complete multipartite case, degeneracy does not bound the number of these rejections. For example, consider the case of searching for paw graphlets  (graphlet~6 of Figure~\ref{fig:graphlets})
in the host graph \(K_{1,1,r}\). This host graph has \(r\) triangles, each having almost \(r\) further neighbors, but has no induced
paw. As a second example, consider the case of searching for induced four-vertex paths (graphlet~3) in \(K_{2,r}\). Let \(a\) and \(b\) be the two vertices of the small part. A degeneracy order can remove \(r-1\) vertices of the
large part before \(a\) and~\(b\). Each of these vertices \(x\) gives an induced path \(a\leftarrow x\to b\) with the single source~\(x\). The endpoint \(a\) of this path has \(r-1\) other neighbors through which we can try to extend it, but all of them
are also adjacent to~\(b\). So the host graph has no induced four-vertex path. In both of these examples, searches that extend a triangle or a single-source
induced path have \(\Theta(m^2)\) failed trials, although they have bounded degeneracy (\(\alpha\le2\)) and empty output
(\(t=0\)). Section~\ref{sec:range} avoids these numerous false positives for the paw and for \(P_4\) by using an index that skips them.

\section{\texorpdfstring{Single-core graphlets}{Single-core graphlets}}\label{sec:range}
This section lists a second family of graphlets
within the bound of Theorem~\ref{thm:multipartite}. The new family consists of the
graphs whose complement has no triangle and no four-cycle. It contains the
path \(P_4\), the paw, every clique with one extra vertex, and the
five-cycle, and in Figure~\ref{fig:graphlets} it adds graphlets~3, 6, 15,
19, 21, 23, 24, 25, and~26, marked with orange squares. Omitted proofs,
examples, and a comparison with earlier work are in
Appendix~\ref{app:omit-core}.

\ifFull
\subsection{\texorpdfstring{Sources and cores}{Sources and cores}}\label{sec:sources}
\else
\label{sec:sources}% the subsection heading is left out of the WADS version
\fi
To recap our approach, fix a degeneracy order \(\prec\) with its forward lists. A copy of \(H\),
with every edge directed from its earlier to its later endpoint, is an
acyclic orientation of \(H\). A \emph{source} of an acyclic orientation is a
vertex without an incoming edge. Two sources are never adjacent, and every
vertex is reachable from some source along a directed path, since following
incoming edges backward ends at a source. If there is only one source, every
vertex is reachable from it, so the copy can be found from its source by
following forward lists, as for cliques. We also allow a second source,
provided that it is the only vertex that the first source does not reach.

\gdefinition{Reach sets and reach cover}
Let \(\Sigma\) be the sources of an acyclic orientation \(\vec H\).
For \(s\in\Sigma\) write \(R_s\) for the \emph{reach set} of \(s\), including
\(s\) itself. Put
\[
 T_s=R_s\setminus\{s\},\qquad
 \mathcal C(\vec H)=\operatorname{Max}_{\subseteq}\{T_s:s\in\Sigma\}.
\]
We call \(\mathcal C(\vec H)\) the \emph{reach cover}. Keep one copy
of each distinct inclusion-maximal set, with a representative source.
The sets cover all non-sources. We use inclusion because a discarded
source must have its entire \(T_s\) inside one retained set.

\gdefinition{Single-core graphlet}
A graphlet \(H\) is \emph{single-core} if every acyclic orientation
has at most two sources \(s\) and \(x\), such that \(s\) reaches all non-sources. Call \(R_s\) the \emph{core} and \(x\), when
present, the \emph{second source}.

\begin{lemma}[Single-core graphlets]\label{lem:twosource}
A connected graph \(H\) is a single-core graphlet if and only if its complement
\(\overline H\) contains no triangle and no four-cycle.
\end{lemma}

\ifFull
These graphs have also been called the \((2K_2,3K_1)\)-free graphs,
referring to their forbidden subgraphs, a 2-edge induced matching (the complement of a four-cycle) and a 3-vertex independent set (the complement of a triangle).\footnote{See \url{https://www.graphclasses.org/classes/AUTO_1452.html}}
The complete multipartite graphs whose parts all have at most two
vertices are single-core, and they
are the only graphs in both families. Other single-core graphlets include the path \(P_4\) and the five-cycle, any graph consisting of a clique with one additional vertex, the house (graphlet~21), the gem (24),
graphlet~25, and graphlet~19. Among the connected graphs with six
vertices, \(22\) are single-core graphlets, as we checked by computer, and
\(18\) of these are not complete multipartite. These include the triangular
prism and the wheel with five
spokes.
\fi

\ifFull
\subsection{\texorpdfstring{Avoiding a small set}{Avoiding a small set}}\label{sec:avoid}
\else
\label{sec:avoid}% the subsection heading is left out of the WADS version
\fi
In a copy of the given graphlet, oriented so that it has a second source \(x\), all neighbors of \(x\) in the copy come after \(x\),
in \(N^+(x)\). All non-neighbors of \(x\) in the copy must avoid the set
\[
 S_x=N^+(x)\cup\{x\},
\]
which has at most \(d+1\) members. We will store the cores so that the ones whose neighbors of \(x\) are subsets of \(N^+(x)\) and
whose non-neighbors avoid \(S_x\) may be listed efficiently, without listing the cores in \(N^+(x)\) whose non-neighbors intersect \(S_x\). This listing may still lead to false positives, in the case that a listed core includes an image \(y\) that, in the graphlet, is not adjacent to \(x\) but that, in the host graph, has an edge oriented \(y\to x\). We charge these false positives to the core, the vertex \(y\), and a position
of \(N^+(y)\).

How the cores are stored depends on the number \(p\) of core
vertices that must avoid \(S_x\).
For \(p=1\), no structure is needed. The candidates are single vertices, and
at most \(|S_x|\le d+1\) of them lie in \(S_x\), so a scan of all of them takes
\(O(d+r)\) time for \(r\) outputs.  For \(p=2\) we use the following lemma.

\begin{lemma}[Edges that avoid a small set]\label{lem:avoidset}
Let \(L\) be a simple graph with \(\ell\ge1\) edges and no isolated vertices, and let
\(s\ge0\) be an integer. After \(O(\ell)\) preprocessing, the following
request takes \(O((s+1)^2+r)\) time: given a set \(S\) of at most \(s\)
vertices, marked so that membership in \(S\) can be tested in \(O(1)\) time,
list the \(r\) edges of \(L\) that have no endpoint in \(S\).
\end{lemma}

The proof of Lemma~\ref{lem:avoidset} uses the \emph{heavy vertices} of \(L\), which are the \(2s+2\) vertices of highest degree, with ties broken arbitrarily, or all vertices if \(L\) has fewer.
For \(s=d+1\), these are the \(2d+4\) heavy vertices of Idea~2. We store the edges at each heavy vertex in a separate list and all remaining edges in one more list.
A request skips the lists of the heavy vertices in \(S\) and scans the other lists.

For \(p\ge3\), the following lemma involves a hierarchy of heavy-light partitions for tuples of successively fewer vertices, generalizing the heavy--light partition for $p=2$ of Lemma~\ref{lem:avoidset}.

\begin{lemma}[Sets that avoid a small set]\label{lem:avoidall}
Let \(p\) be a fixed constant, and let \(\mathcal F_1,\ldots,\mathcal F_g\) be nonempty families of \(p\)-element subsets of a universe of \(n\) elements, with \(L\) sets in total. Fix a bound \(s\) on the size of a forbidden set \(S\), with constant-time membership tests for \(S\). Then we can preprocess all of these families together in \(O(n+L)\) total construction time and space to handle queries that specify an index \(i\) and a set \(S\) and report the \(r\) sets of \(\mathcal F_i\) that are disjoint from \(S\), in \(O((s+1)^p+r)\) time per query.
\end{lemma}

We call the structure that this lemma builds for a family \(\mathcal F\) the \emph{disjointness index} of \(\mathcal F\), and we denote it by \(\mathcal D_s(\mathcal F)\).

\ifFull
\subsection{\texorpdfstring{Single-core search}{Single-core search}}\label{sec:twosourcealg}
\else
\label{sec:twosourcealg}% the subsection heading is left out of the WADS version
\fi
Our algorithm treats the at most \(k!\) acyclic orientations of \(H\)
separately, up to automorphisms of \(H\). Fix one of them, \(\vec H\), and
choose a source \(s\) of the oriented graphlet that can reach all non-source vertices, according to the definition of a single-core graphlet.
The procedure \(\mathsf{Core}(G,\vec H)\) follows forward lists from each possible image of the source \(s\) to find copies of the core \(R_s\). For a graphlet orientation having a second source \(x\), it indexes these copies of the core by the images of
the neighbors required by \(x\) and queries the index for each
possible image \(y\) of \(x\). If both sources reach all non-sources, then either of them can play the role of \(s\), and we fix one choice for each orientation. Order the vertices reachable from \(s\) as
\(r_1=s,r_2,r_3,\ldots\) so that every \(r_i\) with \(i\ge2\) has an
in-neighbor \(r_{\pi(i)}\) with \(\pi(i)<i\), for instance in breadth-first
order.

\gdefinition{Forward map}
A \emph{forward map} \(\phi\) of \(R_s\) assigns a host vertex, its \emph{image}, to every vertex of \(R_s\). The image of \(s\) can be any
vertex of \(G\), and the image of every \(r_i\) with \(i\ge2\) must be a member of \(N^+(\phi(r_{\pi(i)}))\), the forward list of the
image of its in-neighbor \(r_{\pi(i)}\). In other words, the forward maps are the possible outcomes of a search that starts at the image of \(s\) and
picks each further image from the forward list of an earlier one. This guarantees only the arcs \(r_{\pi(i)}\to r_i\).
A forward map is \emph{valid} if, in addition, its images are distinct and \(G\) has an arc from one image to another
exactly when \(\vec H\) has an arc between the corresponding vertices in the same direction.
For example, for the core \(v\leftarrow u\to w\) of the path in Figure~\ref{fig:singlecore}, a forward map consists of a host vertex \(u'\) and two
members \(v'\) and \(w'\) of \(N^+(u')\), and it is valid if \(v'\) and \(w'\) are distinct and not adjacent.

Every copy is
reported from only one of its maps, for instance the one whose sequence of
positions is lexicographically smallest among its images under the
automorphisms of \(\vec H\).

\gdefinition{Core table}
Suppose that \(\vec H\) has a second source \(x\). Let \(A=N_H(x)\) be the set of neighbors of \(x\), in a fixed order, with \(j=|A|\ge1\). All of them
lie in the core \(R_s\), because \(s\) reaches every vertex that is not a source. Let \(P=R_s\setminus A\) be the set of the other \(p\) vertices of the core, so that \(j+p=k-1\). In a copy, their images are different from the image of \(x\) and not adjacent to it.
We call the valid forward maps of \(R_s\) the \emph{cores} of \(\vec H\), since they give the copies of the core in \(G\).
The \emph{core table} \(\mathcal K_{\vec H}\) is a lookup table that groups the cores by the images of \(A\). Its keys are the ordered tuples \(A'\) of \(j\) host vertices,
and the entry \(\mathcal K_{\vec H}[A']\) is the group of all cores \(\phi\) with \(\phi(A)=A'\). For each core \(\phi\) in this group, the table stores the images
\(\phi(P)\) of the other core vertices, with a pointer to \(\phi\). A key that is not in the table has an empty group.

\gdefinition{Link graph}
Suppose that \(p=2\). The \emph{link graph} \(L_{A'}\) of a key \(A'\) is the simple graph whose edges are the pairs \(\phi(P)\) for all cores \(\phi\) in the
group \(\mathcal K_{\vec H}[A']\), and whose vertices are the endpoints of these edges. In other words, its edges are the pairs of host vertices
that complete \(A'\) to a core. If \(A\) consists of a single vertex, then the key is a single host vertex, and we get the link graph of this vertex as in
Idea~2. In general, a key can contain several vertices. For example, it contains two for the five-cycle.

The algorithm consists of the following steps.
\begin{enumerate}
\item \emph{One source.} If \(s\) is the only source, enumerate the forward
maps of all \(k\) vertices and report the valid ones.
\item \emph{Two sources: the cores.} Otherwise, let \(x\) be the second
source. Enumerate the forward maps of the core \(R_s\), keep the valid ones, and insert them into the core table \(\mathcal K_{\vec H}\).
Then prepare each group \(\mathcal K_{\vec H}[A']\) for step~3. If \(p=1\), store the images of \(P\) in an array.
If \(p=2\), build the link graph \(L_{A'}\) and preprocess it by Lemma~\ref{lem:avoidset} for sets \(S\) of at most \(d+1\) vertices.
If \(p\ge3\), build the disjointness index
\(\mathcal D_{d+1}(\mathcal F_{A'})\) of Lemma~\ref{lem:avoidall},
where \(\mathcal F_{A'}\) is the family of the distinct sets \(\phi(P)\) in the group. An edge
or a set keeps the at most \(p!\) cores that give it.
\item \emph{Two sources: the second source.} For each vertex \(y\) of \(G\) and
each tuple \(A'\) of \(j\) distinct members of \(N^+(y)\), mark the members of
\(S_y\), list the cores in \(\mathcal K_{\vec H}[A']\) whose images of \(P\) avoid
\(S_y\), and report a copy, with \(y\) as the image of \(x\), for each of them
whose images of \(P\) are all nonadjacent to \(y\). Then unmark \(S_y\).
\end{enumerate}
For the path \(x\to v\leftarrow u\to w\) from Idea~2 (Figure~\ref{fig:singlecore}),
\(R_u=\{u,v,w\}\), \(A=\{v\}\), and \(P=\{u,w\}\).
The key \(A'=(v')\) selects \(L_{A'}\). For a proposed \(x\mapsto y\)
with \(v'\in N^+(y)\), find its edges \(\{u',w'\}\) avoiding \(S_y\)
and reject any with \(u'\to y\) or \(w'\to y\).
The group of a tuple is found by radix sorting the tuples of step~3 and
merging them with the sorted keys of the groups, as in the proof of
Theorem~\ref{thm:multipartite}.

\begin{theorem}[Single-core listing]\label{thm:twosource}
Let \(H\) be a connected single-core graphlet with \(k\ge3\) vertices, and let \(t\) be the
number of induced copies of \(H\) in \(G\). 
Our algorithm lists every induced copy exactly once, in
deterministic \(O(n+\alpha^{k-2}m+t)\) time. Besides the output, it uses \(O(n+\alpha^{k-3}m)\) words of space.
\end{theorem}

% Sections 4-6 were Appendices D-F until Dec 2026.
% Sequential listing for patterns whose complements are triangle-free.
\section{\texorpdfstring{Graphlets of independence number at most two}{Graphlets of independence number at most two}}\label{sec:indtwo}
In this section, we show how to list the graphlets of every size that have no three pairwise
nonadjacent vertices. Our main tool, tuple splitting, is also a step of the
algorithm of Section~\ref{sec:six}. The vertices outside the reach set of a source form a clique, since any two nonadjacent vertices there would form an independent triple with the source.
A single unwanted forward edge from the reach set to a vertex \(v\) can rule out every
extension by a clique containing \(v\). There may be many such cliques.
We group the extensions containing \(v\) and filter the opposite family
once for the whole group. The choice of when to form a group bounds
the total cost of these scans. The proofs of this section are in
Appendix~\ref{app:omit-indtwo}.

\begin{theorem}\label{thm:indtwo}
Let \(H\) be a fixed connected graph on \(k\ge3\) vertices with no
independent set of size three. In a host graph with \(n\) vertices,
\(m\) edges and arboricity \(\alpha\), we can list all \(t\) induced copies
of \(H\), each exactly once, in deterministic \(O(n+\alpha^{k-2}m+t)\)
time. This includes every connected co-bipartite graphlet. Besides the output, the algorithm
uses \(O(n+\alpha^{k-2}m)\) words of space.
\end{theorem}

Theorem~\ref{thm:indtwo} requires that \(H\) has no independent set of size three. This condition is equivalent to saying that the complement
\(\overline H\) has no triangle, because three pairwise nonadjacent vertices of \(H\) form a triangle in \(\overline H\).
The single-core condition of Section~\ref{sec:sources} also excludes
four-cycles in \(\overline H\). For example, the bowtie
(graphlet~18) has no independent set of size three, but its complement contains an induced four-cycle through the four bowtie vertices of degree two, so it is not single-core.
For the bowtie, the most problematic acyclic orientation directs both triangles toward their shared vertex.
Both of the sources for this orientation fail to reach the two private vertices of the other triangle.
To handle this case, we will combine two partial copies that agree on the shared vertex. For other graphlets in the class handled in this section, the intersection of the two reach sets can be larger than a single vertex.

\ifFull
\subsection{\texorpdfstring{Tuple splitting}{Tuple splitting}}\label{sec:tuplegroups}
\else
\label{sec:tuplegroups}% the subsection heading is left out of the WADS version
\fi
Fix a degeneracy order of the host, with maximum forward degree \(d\).
(Tuple splitting uses only that every vertex has at most \(d\) later neighbors, so any order with this property would do.)
Assume \(m>0\), so \(d\ge1\). Recall from Idea~3 that we group the partial copies by the images of their shared vertices.
A \emph{tuple of host vertices} consists of the non-shared images of one partial copy, in a fixed order. For the bowtie in Figure~\ref{fig:tuplesplit}, these are the images
of \(x\) and \(y\) on the left side, and of \(x'\) and \(y'\) on the right side. In a list, we store each tuple as a \emph{record}, together with an identifier of its partial copy.
Two tuples of host vertices are \emph{compatible} if they are
disjoint and no edge joins them. We identify a tuple with its set
of vertices in set operations, retaining its record identifier.

\gdefinition{Frequent blockers}
The \emph{forward set} of a tuple \(B\) is
\(F(B)=B\cup\bigcup_{b\in B}N^+(b)\), which consists of the members of \(B\) and their later neighbors. Write \(F(x)=F((x))\) for
a singleton. We say that a vertex \(v\) \emph{blocks} \(B\) if \(v\in F(B)\). Then \(v\) is equal to a member of \(B\) or adjacent to one,
so no tuple that contains \(v\) is compatible with \(B\). For a current list \(\mathcal R\) of records, let
\[
 c_{\mathcal R}(v)=\bigl|\{i:v\in F(\mathcal R[i])\}\bigr|
\]
be the number of records that \(v\) blocks. The \emph{threshold} \(\theta\), with \(0<\theta<1\), says which fraction of the list a vertex must block to count as frequent.
We call \(v\) a \emph{frequent blocker} for \(\mathcal R\) at threshold \(\theta\) if it blocks more than \(\theta|\mathcal R|\) of the records, and we write
\[
 \mathcal B_\theta(\mathcal R)=
       \{v:c_{\mathcal R}(v)>\theta|\mathcal R|\}
\]
for the set of all frequent blockers. Each record contributes at
most once to \(c_{\mathcal R}(v)\), even if several entries point to
\(v\). A pair \(A,B\) is incompatible precisely when
\(A\cap F(B)\ne\emptyset\) or \(B\cap F(A)\ne\emptyset\), that is, when a member of \(A\) blocks \(B\) or a member of \(B\) blocks \(A\).

\emph{The splitting rule.} Let \(p,q\) be the left and right tuple lengths. If a left entry \(v\)
is a frequent blocker for the right list at threshold \(\theta=1/(4p)\),
group the left tuples containing \(v\). Erase \(v\) from these tuples
and recurse on them with just the right tuples compatible with \((v)\).
The other left tuples keep the entire right list. We split symmetrically
on a right entry using the threshold \(\theta=1/(4q)\). When neither split
applies, we test all remaining pairs.

\emph{Why these thresholds work.} The threshold decides when we split, and it has two purposes. First, every split must pay for its scan of the opposite list.
A split on a left entry \(v\) scans the entire list \(\mathcal R\), but \(v\) blocks more than \(\theta|\mathcal R|\) of its records, so it suffices to charge \(1/\theta\) units of time to each
blocked record. Within one call, a record \(B\) is charged at most once by each of the at most \(q(d+1)\) members of \(F(B)\), since a split on \(v\) removes all left tuples that contain \(v\). So for constant \(\theta\), the
scans take only \(O(d)\) time per record. Second, when we stop splitting, enough of the remaining pairs must be compatible. At this point, each of the \(p\) entries of a left tuple blocks at most
a \(\theta\) fraction of the right tuples, so together they block at most a fraction of \(p\theta=1/4\). The same holds with left and right exchanged. So at least half of the remaining pairs
are compatible, and they pay for testing all of them. The exact value of \(\theta\) is not important, as long as it is a small enough constant. The exclusion trees of
Section~\ref{sec:sixindex} use frequent blockers with \(\theta=1/128\).

In Figure~\ref{fig:tuplesplit}, the right list has five tuples and \(p=2\), so the threshold for a left entry is \(1/8\). The vertex \(3\) blocks the
three right tuples that contain it, so \(c_{\mathcal R}(3)=3>5/8\), and \(3\) is a frequent blocker. It does not block \((4,5)\), because its edge to \(4\) is directed from \(3\) to~\(4\). The left tuples that
contain \(3\) are still incompatible with \((4,5)\), but we find this in the other direction, since \(4\) blocks every tuple that contains~\(3\).

\begin{lemma}\label{lem:tuplegroups}
Let \(\mathcal L,\mathcal R\) be nonempty lists of \(L,R\) records,
respectively, each a tuple of distinct host vertices of fixed length
\(p\) on the left and \(q\) on the right. Equal tuples in different
records are allowed. Given the forward lists, all \(z\) compatible
pairs of records can be reported exactly once in deterministic
\(O(Ld^q+Rd^p+z)\) time, with \(O(n)\) initialization shared among
all calls.
\end{lemma}

\ifFull
\subsection{\texorpdfstring{Joining the two reach sets}{Joining the two reach sets}}\label{sec:reachjoin}
\else
\label{sec:reachjoin}% the subsection heading is left out of the WADS version
\fi
Since sources are pairwise nonadjacent, each acyclic orientation in
Theorem~\ref{thm:indtwo} has at most two sources. With one source,
a forward search suffices. With two, their reach sets cover \(H\)
and intersect by connectivity.

\gdefinition{Roles and maps}
We also call the vertices of \(H\) \emph{roles}, to distinguish them from the vertices of the host. Fix an acyclic orientation
of \(H\). An \emph{induced directed map} of a set \(Y\) of roles assigns to each role in \(Y\) a host vertex, its \emph{image}, such that different roles have
different images, and the host has an arc from one image to another exactly when the orientation has an arc between their roles in the same direction.
For the set of roles that one source reaches, the images form a partial copy in the sense of Idea~3 in Section~\ref{sec:ideas}.

\gdefinition{Shared and private vertices}

For two chosen sources \(a,b\), write \(A=R_a\) and \(B=R_b\). Set
\[
 S=A\cap B,\qquad P=A\setminus S,\qquad Q=B\setminus S,\qquad
 X=V(H)\setminus(A\cup B).
\]
The vertices in \(S\) are \emph{shared}, those in \(P\) and \(Q\)
are \emph{private} to the left and right, respectively, and \(X\)
contains the remaining roles. No edge joins \(P\) to \(Q\), since
its head would be reachable from both sources. Throughout the joins,
\(\phi(Y)\) lists the images of the roles of \(Y\) in a fixed order,
and \(\phi|_Y\) denotes the restriction of the map to \(Y\).

For Theorem~\ref{thm:indtwo}, \(X=\emptyset\). Enumerate the induced
directed maps of \(A\) and \(B\) separately along rooted spanning trees
and group them by their restriction to \(S\). Within each group,
Lemma~\ref{lem:tuplegroups} pairs the tuples \(\phi(P)\) and \(\psi(Q)\)
from the two sides. Since the maps agree on \(S\), compatibility of
these tuples is exactly what remains to check.

% Sequential induced listing. The proof uses the sizes of reach sets only.
\section{\texorpdfstring{A classification through six vertices}{A classification through six vertices}}\label{sec:six}
\begin{theorem}\label{thm:six}
Let \(H\) be a fixed connected graph on \(3\le k\le6\) vertices.
Unless \(H=C_6\), we can list the \(t\) vertex sets inducing \(H\)
in a graph with \(n\) vertices, \(m\) edges and arboricity \(\alpha\),
each exactly once, in deterministic \(O(n+m\alpha^{k-2}+t)\) time. 
Under the triangle detection conjecture, \(C_6\)
admits no such algorithm, even on host graphs of degeneracy at most two.
\end{theorem}

The upper bound is unconditional. It comes from one algorithm that takes
\(H\) as part of its input and treats all the patterns in the same way,
including those that Theorems~\ref{thm:multipartite}, \ref{thm:twosource},
and~\ref{thm:indtwo} already cover, and the five-vertex patterns, for which Theorem~\ref{thm:allfive} in Appendix~\ref{sec:allfive}
gives more direct searches. For each acyclic
orientation of \(H\), we cover the non-sources by two reach sets, possibly
equal. We then assign the remaining sources while joining the maps
of the two sets by Lemma~\ref{lem:tuplegroups}. The proofs of
Lemma~\ref{lem:sixcover} and Theorem~\ref{thm:six} are in
Appendix~\ref{app:omit-six}.

\bfparagraph{Working space.}
The algorithms also differ in the space that they need besides the output.
The algorithms of Theorems~\ref{thm:multipartite} and~\ref{thm:twosource} use only
\(O(n+\alpha^{k-3}m)\) words, because they test their candidates in buffers of \(O(n+m)\)
trials and report each copy as soon as it passes its tests. The algorithm of Theorem~\ref{thm:indtwo}
uses \(O(n+\alpha^{k-2}m)\) words, because tuple splitting stores the
forward sets of the tuples. None of these bounds depends on \(t\). The
algorithm of Theorem~\ref{thm:six} uses \(O(n+\alpha^{k-2}m+t)\) words. The exclusion trees account
for the first two terms. The last term arises because the algorithm can find the same copy a constant number of times, and it
removes the duplicates by sorting all vertex sets that it has found.

\ifFull
\subsection{\texorpdfstring{Why only the alternating six-cycle escapes}{Why only the alternating six-cycle escapes}}\label{sec:sixcover}
\else
\label{sec:sixcover}% the subsection heading is left out of the WADS version
\fi
\begin{lemma}\label{lem:sixcover}
In any acyclic orientation of \(H\) as above, except the alternating
orientation of \(C_6\), we can choose two sources \(a,b\), possibly
equal, with reach sets \(A,B\) such that \(A\cap B\ne\emptyset\), \(A\cup B\) contains every
non-source, and every source outside \(A\cup B\) has all its neighbors
in \(A\).
\end{lemma}

Fix \(A=R_a,B=R_b\) once per orientation. Use the shared set \(S\),
private sets \(P,Q\), and remaining set \(X\) of
Section~\ref{sec:reachjoin}, with sizes \(s,p,q,r\), respectively.
Each reach set includes its source. We have \(s\ge1\), since the
chosen sets intersect, and \(p+s,q+s\ge2\). No edge joins \(P\) to
\(Q\), as its head would be shared. The vertices of \(X\) are
independent sources with all neighbors in \(A\). When \(a=b\) we have
\(P=Q=\emptyset\) and a single map of \(S\) suffices.

The next theorem explains why we cannot incorporate the six-cycle into our positive results.
It uses the \emph{triangle detection conjecture}~\cite{AbboudW14}. This conjecture states that there is a constant \(\delta>0\) such that every algorithm that decides whether a graph with \(m\) edges
contains a triangle takes at least \(m^{1+\delta-o(1)}\) expected time 
in the standard RAM model with \(O(\log n)\)-bit words.

\begin{theorem}\label{prop:c6}
Suppose that for some function \(f\), the induced six-cycles
of every graph could be listed in time \(\tO(n+f(\alpha)m+t)\). Then a triangle in a graph with \(m\) edges could be detected in \(\tO(m)\)
time, which the triangle detection conjecture rules out.
\end{theorem}

\begin{proof}
Let \(G\) be a graph with \(m\) edges in which we wish to detect a triangle, given by the list of its edges. We may assume that \(m\ge1\).
First remove the isolated vertices of \(G\), which lie in no triangle, and relabel the
others by sorting the endpoints of the edges. This takes \(\tO(m)\) time, and it leaves at most \(2m\) vertices.
Form a graph \(H\) by subdividing every edge of \(G\) (replacing the edge by a two-edge path through a new subdivision vertex), so that \(H\) has at most \(3m\) vertices and \(2m\) edges. Then the triangles in \(G\) correspond one-for-one with the induced six-cycles of \(H\). (Every six-cycle of \(H\) is induced, because a chord would be a third edge at a subdivision vertex.) \(H\) has arboricity at most two: if we partition the edges of \(H\) into two subsets, so that each two-edge path that replaces an edge of \(G\) has one edge in each subset, then each subset will be acyclic. Run the six-cycle listing algorithm on \(H\), stopping when it terminates with no output, outputs a six-cycle, or exceeds the running time bound of the algorithm for \(t=0\) and arboricity at most two. This bound is \(\tO(m\cdot\max\{1,f(1),f(2)\})=\tO(m)\). In the former case, output that there is no triangle; in the latter two cases, output that a triangle exists.
\end{proof}
The proof runs the listing algorithm only on subdivided graphs, whose degeneracy is at most two. So the conclusion holds even for algorithms that work only on host graphs of degeneracy at most two.
Bera, Pashanasangi, and Seshadhri use the same reduction to show that
counting induced six-cycles is hard~\cite{BeraPashanasangiSeshadhri20}.

\ifFull
\subsection{\texorpdfstring{Exclusion trees for the remaining sources}{Exclusion trees for the remaining sources}}\label{sec:sixindex}
\else
\label{sec:sixindex}% the subsection heading is left out of the WADS version
\fi
Fix a host degeneracy order with forward degree at most \(d\). We may
assume \(m>0\), so \(d\ge1\).

\emph{The idea, by example.} Our example is the path \(P_6\) of Idea~4, with the host graph of Figure~\ref{fig:exclusion}. Its reach sets are \(A=\{a,u,v\}\) and \(B=\{b,v,w\}\),
and \(c\) is the only remaining source, so \(X=\{c\}\). Consider the map of \(A\) with \(a\mapsto3\), \(u\mapsto11\), and \(v\mapsto7\). It already tells us that the image of \(c\) must point
to \(11\) and must avoid \(3\) and~\(7\). The image of \(c\) must also avoid the images of \(b\) and~\(w\), but these depend on the map of \(B\), and many maps of \(B\) can fit the same map of~\(A\). We cannot
afford a separate search for \(c\) for every such pair of maps, because most pairs may give no copy. So we search for \(c\) as soon as we know the map of \(A\), and we prepare the answer in such a way that we can combine it with all matching maps of \(B\) together.

In general, even if the maps of \(A\) and \(B\) fit together,
there may be no way to extend them to \(X\). We therefore start the
search for each source in \(X\) before the join. The map of \(A\) alone gives us
the images \(U\ne\emptyset\) of all neighbors of this source. The image of the source must point to
all of \(U\) and avoid the other fixed images \(T\), where avoiding
means being distinct and nonadjacent. In the example, \(U=\{11\}\) and \(T=\{3,7\}\). We have \(|U|+|T|\le k-1\).
For a short answer we can test every entry immediately.
For a long answer the index identifies which \emph{future} exclusions, that is, which images that the map of \(B\) supplies later,
could invalidate many entries at once.

\gdefinition{Exclusion tree}
An exclusion tree stores an apex list together with shorter versions of it, from which some conflicting entries have already been removed.
Every node holds a list. An edge labeled \(y\) leads from a list to the same list without the entries that \(y\) blocks. We create such an edge only if \(y\) is a frequent blocker
in the sense of Section~\ref{sec:tuplegroups}, because otherwise the shorter list would save us little. The formal definition is as follows.
Build the apex index \(\mathcal A_{\mathcal I}\) for \(\mathcal I=\{1,\ldots,k-1\}\).
For each nonempty block \(\mathcal A_{\mathcal I}[U]=C^-(U)\), build a tree
\(\mathcal E_U\) with that block as its root array. Regard each
entry \(x\) as a singleton record with \(F(x)=\{x\}\cup N^+(x)\), so \(y\) blocks \(x\) if \(x=y\) or \(x\) points to \(y\).
Set \(K=128\), so a vertex is frequent if it blocks more than a \(1/128\) fraction of a list. At a node with array \(L\) of length \(g>0\)
and depth less than \(k-1-|U|\), store the frequent blockers
\[
 J(L)=\mathcal B_{1/K}(L),\qquad
 L\mathbin{\downarrow}y=[x\in L:y\notin F(x)]\quad(y\in J(L)).
\]
Here \(J(L)\) labels the outgoing edges and \(L\mathbin{\downarrow}y\)
is the child array on edge \(y\). There are at most \(K(d+1)\)
such edges, since \(\sum_v c_L(v)\le g(d+1)\). Empty arrays and
nodes at the depth limit have no children and use \(J(L)=\emptyset\).
The depth limit is large enough, because a query excludes at most \(k-1-|U|\) vertices.
It is safe to set \(J(L)=\emptyset\) at the depth limit, even if some vertex blocks many entries of \(L\). A query that gets this far has already excluded \(k-1-|U|\) vertices, so all other images are fixed, and no later image can block an entry.
In Figure~\ref{fig:exclusion}(c), the root holds the apex list of \(U=\{11\}\). The edge labeled \(7\) removes the entries \(3\), \(4\), and \(5\), which point to \(7\), and the edge
labeled \(6\) below it removes \(1\) and \(2\) as well.

For \(|U|=u\), the total root length is at most \(md^{u-1}\), by
choosing a first arc and then \(u-1\) more forward neighbors.
Generate these records and group them by radix sorting. At each expanded
array, count frequencies and store, for each vertex \(y\) with positive
count, the list of entries it blocks. For each frequent vertex \(y\),
mark those entries, scan the array to copy the unmarked entries to
the child array, and clear the marks. This costs
\(O(dg)\) time, using direct addressing and clearing only touched
entries. Total length grows by a factor of at most \(K(d+1)\) per level.
Leaves need no frequency table. The cost for size \(u\) is therefore
\(O(n+md^{u-1}d^{k-1-u})=O(n+md^{k-2})\) time and space.

\emph{Exclusion query.} A query walks down the tree and uses the members of \(T\) as directions. Every step removes all entries that one member of \(T\) blocks, at the cost of following a single edge.
More precisely, in \(\mathsf{Avoid}(U,T)\), start at the root
of \(\mathcal E_U\) and follow a child for
any still unprocessed frequent member of \(T\), breaking ties in a
fixed order. Mark that member processed. A missing or empty array
gives no answers. Each deleted entry conflicts with a member of \(T\). If the depth limit
is reached, all of \(T\) has been processed and no further descent
is possible. Otherwise stop when no unprocessed member is frequent.
Return one of the following.
\begin{itemize}
\item \emph{Short list.} If \(g\le K(d+1)\), scan \(L\) and return the exact list
\([x\in L:F(x)\cap T=\emptyset,\ x\notin\bigcup_{y\in T}N^+(y)]\).
This also checks the reverse arcs from processed vertices.
We do not traverse the lists \(N^+(x)\) for this, since that could take \(\Theta(d^2)\) time.
Instead, we ask for each of the \(O(g)=O(d)\) pairs \((x,y)\in L\times T\) whether \(x=y\) or
\(xy\) is an edge of \(G\), and we answer the edge queries of all requests of the same stage
together by radix sorting them with the edges of \(G\).
\item \emph{Long list.} Otherwise return the pair \((L,J(L))\) by reference. The caller
tests entries against all exclusions when expanding the product.
\end{itemize}
In the example, the query for \(U=\{11\}\) and \(T=\{3,7\}\) leads to the list \([1,2,9,10]\). This list is short, so we scan it. The scan rejects \(9\), because \(7\) points to it, and
returns the candidates \(1\), \(2\), and \(10\) for~\(c\). When the join later supplies \(b\mapsto6\) and \(w\mapsto8\), the candidates \(1\) and \(2\) fail, because both point to~\(6\), and
\(c\mapsto10\) gives the copy in the figure. Figure~\ref{fig:exclusion}(c) shows the simpler situation of Idea~4, where the images of \(b\) and \(w\) are already known. Then \(T=\{3,7,6,8\}\), and
the query also follows the edge labeled~\(6\).

We do not scan a long list during the query. The join tries its entries later, and the copies that it finds pay for these trials, because only a small fraction of
the entries can fail. The following calculation shows this. For a processed \(y\in T\), no remaining entry has \(y\in F(x)\).
For an unprocessed \(y\in T\), at most \(g/K\) entries do.
For a long array we may add further exclusions outside \(J(L)\)
while keeping the total number of fixed images at most \(k-1\).
Each excluded \(y\) rules out at most \(g/K\) entries by \(y\in F(x)\)
and at most \(d\) more by \(x\in N^+(y)\). Hence the fraction that
fails is at most
\[
             (k-1)(1/K+d/g)\le 10/K {}<8\%.
\]
Apart from batching, each request costs \(O(d)\) time, since the
depth is constant and only the frequent vertices and short arrays
are scanned.

\emph{Joining the maps.} For each map of \(A\), try the candidates
of a short list one at a time, updating the other queries after each
choice. In the example, the three candidates for \(c\) give three left tuples, each with its own image of~\(c\).
We cannot do the same for a long list, because there may be no map of \(B\) that pays for so many tuples. Instead, we postpone the choice and put a placeholder for the entire list into the left tuple.
Once only long lists remain, represent each by an auxiliary
vertex in the left tuple with arcs to its frequent blockers \(J(L)\).
This vertex stands for an entry of \(L\) that we choose later, and its arcs forbid exactly the vertices that block many entries of \(L\) at once.
Tuple splitting then pairs this tuple only with right tuples that avoid
these blockers. For each such pair we test the product of the deferred
lists, of which at least half the choices give valid maps
(Appendix~\ref{sec:sixjoin}). A blocker may still allow some completions.
We handle these separately by fixing a right role to the blocker and
repeating the queries. For example, suppose that the list for \(c\) in \(P_6\) has \(601\) entries and that \(500\) of them point to the same vertex~\(b'\). Then \(b'\) is a frequent blocker, so
the join does not pair the list with a map that sends \(b\) to~\(b'\). To find the copies with \(b\mapsto b'\), we fix this image and query again. The edge labeled \(b'\) removes the \(500\) entries in one step.
Appendix~\ref{sec:sixjoin} works out this example, and Figure~\ref{fig:reachjoin} shows it. Each such step has \(O(d)\) branches but shortens
the right tuple by one, saving a factor of \(d\) in the corresponding
term of Lemma~\ref{lem:tuplegroups}.

\ifFull
\subsection{\texorpdfstring{Induced paths through a small dense subgraph}{Induced paths through a small dense subgraph}}\label{sec:corepaths}
\else
\bfparagraph{Induced paths through a small dense subgraph.}\label{sec:corepaths}
\fi
A small subgraph can determine the arboricity of the entire host.
For \(P_4\) and \(P_6\), we can search separately for the paths that
meet this subgraph and those that avoid it. To choose the subgraph,
we use the core decomposition of the \emph{host}, distinct from the
cores of a graphlet in Section~\ref{sec:range}.

\begin{theorem}\label{thm:corepaths}
For each integer \(b\ge 1\), let \(S_b\) be the vertex set of the
\((b+1)\)-core of \(G\), the largest induced subgraph of minimum degree
at least \(b+1\), and let \(h_b=|S_b|\), taking \(h_b=0\) if the core
is empty. For \(\ell\in\{2,3\}\), we can list the \(t\) induced copies
of \(P_{2\ell}\) in \(G\), each exactly once, in deterministic time
\[
 O\!\left(n+t+\min_{b\ge 1}
     \left\{h_b m^{\ell-1}+m b^{2\ell-2}\right\}\right).
\]
\end{theorem}

Appendix~\ref{app:corepaths} gives the proof.

Taking \(b\) equal to the degeneracy (or one if \(m=0\)) makes
\(S_b\) empty and recovers the bound of Theorem~\ref{thm:six}, since
the degeneracy is at most \(2\alpha\). Taking \(b=1\)
gives the \(nm^{\ell-1}\) terms in the comparison with the path-listing algorithms of Agrawal and Komarath in the introduction. Since
\((b+1)h_b\le 2m\), the first term \(h_bm^{\ell-1}\) is at most \(2m^\ell/b\). We balance it with the second term \(mb^{2\ell-2}\) by taking
\(b=\lceil m^{(\ell-1)/(2\ell-1)}\rceil\) for \(m>0\), which gives the
\(m^{5/3}\) and \(m^{13/5}\) terms for \(P_4\) and \(P_6\), respectively.

For example, join a vertex of \(K_{r,r}\) by a bridge to an endpoint
of a path on \(\lceil r^{5/2}\rceil\) vertices, for \(r\ge 2\).
Then \(n=\Theta(m)\), \(\alpha=\Theta(r)=\Theta(m^{2/5})\), and
\(h_1=2r\). For \(P_4\), taking \(b=1\) gives \(O(m^{7/5}+t)\) time,
improving on both \(O(m^{5/3}+t)\) and \(O(m^{9/5}+t)\).
Indeed, \(t=O(m)\), since \(K_{r,r}\) contains no induced \(P_4\)
and only \(O(r^2)\) copies cross the bridge.

\section{Conclusion and open questions}\label{sec:end}

We list the induced copies of every connected graphlet with three to six
vertices except the six-cycle in \(O(n+\alpha^{k-2}m+t)\) time, and the
six-cycle admits no such bound under the triangle detection conjecture
(Theorem~\ref{thm:six}). For the paths \(P_4\) and \(P_6\), we also give a bound that is better when the dense part of the host is small (Theorem~\ref{thm:corepaths}).
Several questions remain. Which other connected graphlets with seven or
more vertices can be listed within this bound? For which graphlets other than cliques are our bounds optimal? They are not optimal for \(P_3\), whose copies can be listed in \(O(m+t)\) time on connected host graphs~\cite{AgrawalKomarath26}. For cliques there are conditional lower
bounds in specific arboricity regimes~\cite{KirkpatrickM24}, and we do not know
comparable lower bounds for the other graphlets.

\section*{Research methods}
We used generative AI tools to assist with algorithm design, literature checks, and generating and revising the text, data, and figures of this work. All such content was reviewed, verified, and revised by the
authors, who take full responsibility for the paper's contents.

\section*{Funding}
David Eppstein and Michael T. Goodrich were supported in part by NSF Grant No.~2212129.

\renewcommand{\emph}[1]{\textit{#1}}
\bibliography{pods_references}

\begin{thebibliography}{10}

\bibitem{AbboudW14}
Amir Abboud and Virginia~Vassilevska Williams.
\newblock Popular conjectures imply strong lower bounds for dynamic problems.
\newblock In {\em 55th {IEEE} Annual Symposium on Foundations of Computer
  Science ({FOCS} 2014)}, pages 434--443. {IEEE} Computer Society, 2014.
\newblock \href {https://doi.org/10.1109/FOCS.2014.53}
  {\path{doi:10.1109/FOCS.2014.53}}.

\bibitem{AgrawalKomarath26}
Priyanshi Agrawal and Balagopal Komarath.
\newblock Faster algorithms for induced subgraph pattern listing.
\newblock arXiv:2612.40365, 2026.
\newblock URL: \url{https://arxiv.org/abs/2612.40365}.

\bibitem{AhmedEtAl15}
Nesreen~K. Ahmed, Jennifer Neville, Ryan~A. Rossi, and Nick Duffield.
\newblock Efficient graphlet counting for large networks.
\newblock In {\em Proceedings of the 15th IEEE International Conference on Data
  Mining (ICDM)}, pages 1--10, 2015.
\newblock \href {https://doi.org/10.1109/ICDM.2015.141}
  {\path{doi:10.1109/ICDM.2015.141}}.

\bibitem{ayz}
Noga Alon, Raphael Yuster, and Uri Zwick.
\newblock Finding and counting given length cycles.
\newblock {\em Algorithmica}, 17(3):209--223, 1997.
\newblock \href {https://doi.org/10.1007/BF02523189}
  {\path{doi:10.1007/BF02523189}}.

\bibitem{BarabasiAlbert99}
Albert-L{\'a}szl{\'o} Barab{\'a}si and R{\'e}ka Albert.
\newblock Emergence of scaling in random networks.
\newblock {\em Science}, 286(5439):509--512, 1999.
\newblock \href {https://doi.org/10.1126/science.286.5439.509}
  {\path{doi:10.1126/science.286.5439.509}}.

\bibitem{BeraGLSS22}
Suman~K. Bera, Lior Gishboliner, Yevgeny Levanzov, C.~Seshadhri, and Asaf
  Shapira.
\newblock Counting subgraphs in degenerate graphs.
\newblock {\em Journal of the ACM}, 69(3), 2022.
\newblock Article 23.
\newblock \href {https://doi.org/10.1145/3520240} {\path{doi:10.1145/3520240}}.

\bibitem{BeraPashanasangiSeshadhri20}
Suman~K. Bera, Noujan Pashanasangi, and C.~Seshadhri.
\newblock Linear time subgraph counting, graph degeneracy, and the chasm at
  size six.
\newblock In {\em 11th Innovations in Theoretical Computer Science Conference
  (ITCS 2020)}, volume 151 of {\em LIPIcs}, pages 38:1--38:20, 2020.
\newblock \href {https://doi.org/10.4230/LIPIcs.ITCS.2020.38}
  {\path{doi:10.4230/LIPIcs.ITCS.2020.38}}.

\bibitem{BernhartKainen79}
Frank Bernhart and Paul~C. Kainen.
\newblock The book thickness of a graph.
\newblock {\em Journal of Combinatorial Theory, Series B}, 27(3):320--331,
  1979.
\newblock \href {https://doi.org/10.1016/0095-8956(79)90021-2}
  {\path{doi:10.1016/0095-8956(79)90021-2}}.

\bibitem{BeutelXGPF13}
Alex Beutel, Wanhong Xu, Venkatesan Guruswami, Christopher Palow, and Christos
  Faloutsos.
\newblock {CopyCatch}: Stopping group attacks by spotting lockstep behavior in
  social networks.
\newblock In {\em Proceedings of the 22nd International World Wide Web
  Conference ({WWW})}, pages 119--130. ACM, 2013.
\newblock \href {https://doi.org/10.1145/2488388.2488400}
  {\path{doi:10.1145/2488388.2488400}}.

\bibitem{Bodlaender98}
Hans~L. Bodlaender.
\newblock A partial $k$-arboretum of graphs with bounded treewidth.
\newblock {\em Theoretical Computer Science}, 209(1--2):1--45, 1998.
\newblock \href {https://doi.org/10.1016/S0304-3975(97)00228-4}
  {\path{doi:10.1016/S0304-3975(97)00228-4}}.

\bibitem{BollobasRST01}
B{\'e}la Bollob{\'a}s, Oliver Riordan, Joel Spencer, and G{\'a}bor Tusn{\'a}dy.
\newblock The degree sequence of a scale-free random graph process.
\newblock {\em Random Structures \& Algorithms}, 18(3):279--290, 2001.
\newblock \href {https://doi.org/10.1002/rsa.1009}
  {\path{doi:10.1002/rsa.1009}}.

\bibitem{bressancount}
Marco Bressan.
\newblock Faster algorithms for counting subgraphs in sparse graphs.
\newblock {\em Algorithmica}, 83(8):2578--2605, 2021.
\newblock \href {https://doi.org/10.1007/s00453-021-00811-0}
  {\path{doi:10.1007/s00453-021-00811-0}}.

\bibitem{Burt92}
Ronald~S. Burt.
\newblock {\em Structural Holes: The Social Structure of Competition}.
\newblock Harvard University Press, Cambridge, MA, 1992.
\newblock \href {https://doi.org/10.4159/9780674029095}
  {\path{doi:10.4159/9780674029095}}.

\bibitem{ChenDL23}
Ke~Chen, Adrian Dumitrescu, and Andrzej Lingas.
\newblock Finding small complete subgraphs efficiently.
\newblock arXiv:2308.11146v4, 2026.
\newblock Preliminary version by Dumitrescu and Lingas in IWOCA 2023, LNCS
  13889, pp. 185--196.
\newblock \href {https://doi.org/10.48550/arXiv.2308.11146}
  {\path{doi:10.48550/arXiv.2308.11146}}.

\bibitem{cn}
Norishige Chiba and Takao Nishizeki.
\newblock Arboricity and subgraph listing algorithms.
\newblock {\em SIAM Journal on Computing}, 14(1):210--223, 1985.
\newblock \href {https://doi.org/10.1137/0214017} {\path{doi:10.1137/0214017}}.

\bibitem{ChrEpp-TCS-91}
Marek Chrobak and David Eppstein.
\newblock {Planar orientations with low out-degree and compaction of adjacency
  matrices}.
\newblock {\em Theoretical Computer Science}, 86(2):243{--}266, 1991.
\newblock \href {https://doi.org/10.1016/0304-3975(91)90020-3}
  {\path{doi:10.1016/0304-3975(91)90020-3}}.

\bibitem{ChungLu02}
Fan Chung and Linyuan Lu.
\newblock Connected components in random graphs with given expected degree
  sequences.
\newblock {\em Annals of Combinatorics}, 6(2):125--145, 2002.
\newblock \href {https://doi.org/10.1007/PL00012580}
  {\path{doi:10.1007/PL00012580}}.

\bibitem{CorneilPS85}
Derek~G. Corneil, Yehoshua Perl, and Lorna~K. Stewart.
\newblock A linear recognition algorithm for cographs.
\newblock {\em SIAM Journal on Computing}, 14(4):926--934, 1985.
\newblock \href {https://doi.org/10.1137/0214065} {\path{doi:10.1137/0214065}}.

\bibitem{CvetkovicPetric84}
Drago{\v{s}} Cvetkovi{\'c} and Milenko Petri{\'c}.
\newblock A table of connected graphs on six vertices.
\newblock {\em Discrete Mathematics}, 50:37--49, 1984.
\newblock \href {https://doi.org/10.1016/0012-365X(84)90033-5}
  {\path{doi:10.1016/0012-365X(84)90033-5}}.

\bibitem{DanischBalalauSozio18}
Maximilien Danisch, Oana Balalau, and Mauro Sozio.
\newblock Listing $k$-cliques in sparse real-world graphs.
\newblock In {\em Proceedings of the 2018 World Wide Web Conference (WWW)},
  pages 589--598, 2018.
\newblock \href {https://doi.org/10.1145/3178876.3186125}
  {\path{doi:10.1145/3178876.3186125}}.

\bibitem{DemaineEtAl19}
Erik~D. Demaine, Felix Reidl, Peter Rossmanith, Fernando~S{\'a}nchez Villaamil,
  Somnath Sikdar, and Blair~D. Sullivan.
\newblock Structural sparsity of complex networks: Bounded expansion in random
  models and real-world graphs.
\newblock {\em Journal of Computer and System Sciences}, 105:199--241, 2019.
\newblock \href {https://doi.org/10.1016/j.jcss.2019.05.004}
  {\path{doi:10.1016/j.jcss.2019.05.004}}.

\bibitem{DorogovtsevGM06}
Sergey~N. Dorogovtsev, Alexander~V. Goltsev, and Jos{\'e} F.~F. Mendes.
\newblock $k$-core organization of complex networks.
\newblock {\em Physical Review Letters}, 96(4):040601, 2006.
\newblock \href {https://doi.org/10.1103/PhysRevLett.96.040601}
  {\path{doi:10.1103/PhysRevLett.96.040601}}.

\bibitem{eppstein}
David Eppstein, Michael~T. Goodrich, Michael Mitzenmacher, and Manuel~R.
  Torres.
\newblock 2--3 cuckoo filters for faster triangle listing and set intersection.
\newblock In {\em Proceedings of the 36th Symposium on Principles of Database
  Systems (PODS)}, pages 247--260, New York, NY, 2017. ACM.
\newblock \href {https://doi.org/10.1145/3034786.3056115}
  {\path{doi:10.1145/3034786.3056115}}.

\bibitem{EppsteinLofflerStrash13}
David Eppstein, Maarten L{\"o}ffler, and Darren Strash.
\newblock Listing all maximal cliques in large sparse real-world graphs in
  near-optimal time.
\newblock {\em ACM Journal of Experimental Algorithmics}, 18:3.1:1--3.1:21,
  2013.
\newblock \href {https://doi.org/10.1145/2543629} {\path{doi:10.1145/2543629}}.

\bibitem{EppsteinSpiro12}
David Eppstein and Emma~S. Spiro.
\newblock The $h$-index of a graph and its application to dynamic subgraph
  statistics.
\newblock {\em Journal of Graph Algorithms and Applications}, 16(2):543--567,
  2012.
\newblock \href {https://doi.org/10.7155/jgaa.00273}
  {\path{doi:10.7155/jgaa.00273}}.

\bibitem{EppsteinStrash11}
David Eppstein and Darren Strash.
\newblock Listing all maximal cliques in large sparse real-world graphs.
\newblock In {\em Proceedings of the 10th International Symposium on
  Experimental Algorithms ({SEA})}, volume 6630 of {\em Lecture Notes in
  Computer Science}, pages 364--375. Springer, 2011.
\newblock \href {https://doi.org/10.1007/978-3-642-20662-7_31}
  {\path{doi:10.1007/978-3-642-20662-7_31}}.

\bibitem{ErdosHajnal66}
Paul Erd{\H{o}}s and Andr{\'a}s Hajnal.
\newblock On chromatic number of graphs and set-systems.
\newblock {\em Acta Mathematica Academiae Scientiarum Hungaricae},
  17(1--2):61--99, 1966.
\newblock \href {https://doi.org/10.1007/BF02020444}
  {\path{doi:10.1007/BF02020444}}.

\bibitem{ErdosRenyi59}
Paul Erd{\H{o}}s and Alfr{\'e}d R{\'e}nyi.
\newblock On random graphs {I}.
\newblock {\em Publicationes Mathematicae Debrecen}, 6(3--4):290--297, 1959.
\newblock \href {https://doi.org/10.5486/PMD.1959.6.3-4.12}
  {\path{doi:10.5486/PMD.1959.6.3-4.12}}.

\bibitem{GaoPS18}
Pu~Gao, Xavier P{\'e}rez-Gim{\'e}nez, and Cristiane~M. Sato.
\newblock Arboricity and spanning-tree packing in random graphs.
\newblock {\em Random Structures \& Algorithms}, 52(3):495--535, 2018.
\newblock \href {https://doi.org/10.1002/rsa.20743}
  {\path{doi:10.1002/rsa.20743}}.

\bibitem{Gilbert59}
Edgar~N. Gilbert.
\newblock Random graphs.
\newblock {\em The Annals of Mathematical Statistics}, 30(4):1141--1144, 1959.
\newblock \href {https://doi.org/10.1214/aoms/1177706098}
  {\path{doi:10.1214/aoms/1177706098}}.

\bibitem{Hakimi65}
S.~Louis Hakimi.
\newblock On the degrees of the vertices of a directed graph.
\newblock {\em Journal of the Franklin Institute}, 279(4):290--308, 1965.
\newblock \href {https://doi.org/10.1016/0016-0032(65)90340-6}
  {\path{doi:10.1016/0016-0032(65)90340-6}}.

\bibitem{HoangKSS13}
Ch{\'i}nh~T. Ho{\`a}ng, Marcin Kami{\'n}ski, Joe Sawada, and R.~Sritharan.
\newblock Finding and listing induced paths and cycles.
\newblock {\em Discrete Applied Mathematics}, 161(4--5):633--641, 2013.
\newblock \href {https://doi.org/10.1016/j.dam.2012.01.024}
  {\path{doi:10.1016/j.dam.2012.01.024}}.

\bibitem{HocevarDemsar14}
Toma{\v{z}} Ho{\v{c}}evar and Janez Dem{\v{s}}ar.
\newblock A combinatorial approach to graphlet counting.
\newblock {\em Bioinformatics}, 30(4):559--565, 2014.
\newblock \href {https://doi.org/10.1093/bioinformatics/btt717}
  {\path{doi:10.1093/bioinformatics/btt717}}.

\bibitem{JainS20}
Shweta Jain and C.~Seshadhri.
\newblock Provably and efficiently approximating near-cliques using the
  {Tur{\'a}n} shadow: {PEANUTS}.
\newblock In {\em Proceedings of the Web Conference ({WWW})}, pages 1966--1976.
  ACM, 2020.
\newblock \href {https://doi.org/10.1145/3366423.3380264}
  {\path{doi:10.1145/3366423.3380264}}.

\bibitem{JansonLN10}
Svante Janson, Tomasz {\L}uczak, and Ilkka Norros.
\newblock Large cliques in a power-law random graph.
\newblock {\em Journal of Applied Probability}, 47(4):1124--1135, 2010.
\newblock \href {https://doi.org/10.1239/jap/1294170524}
  {\path{doi:10.1239/jap/1294170524}}.

\bibitem{JansonLR00}
Svante Janson, Tomasz {\L}uczak, and Andrzej Ruci{\'n}ski.
\newblock {\em Random Graphs}.
\newblock John Wiley \& Sons, New York, 2000.
\newblock \href {https://doi.org/10.1002/9781118032718}
  {\path{doi:10.1002/9781118032718}}.

\bibitem{KanNaoRud-SIDMA-92}
Sampath Kannan, Moni Naor, and Steven Rudich.
\newblock Implicit representation of graphs.
\newblock {\em {SIAM} J. Discret. Math.}, 5(4):596--603, 1992.
\newblock \href {https://doi.org/10.1137/0405049} {\path{doi:10.1137/0405049}}.

\bibitem{KazanaS20}
Wojtek Kazana and Luc Segoufin.
\newblock First-order queries on classes of structures with bounded expansion.
\newblock {\em Logical Methods in Computer Science}, 16(1), 2020.
\newblock Article 25.
\newblock \href {https://doi.org/10.23638/LMCS-16(1:25)2020}
  {\path{doi:10.23638/LMCS-16(1:25)2020}}.

\bibitem{KirkpatrickM24}
Yael Kirkpatrick and Surya Mathialagan.
\newblock A note on the conditional optimality of {Chiba} and {Nishizeki}'s
  algorithms.
\newblock arXiv:2407.08562, 2024.
\newblock \href {https://doi.org/10.48550/arXiv.2407.08562}
  {\path{doi:10.48550/arXiv.2407.08562}}.

\bibitem{KoanaN21}
Tomohiro Koana and Andr{\'e} Nichterlein.
\newblock Detecting and enumerating small induced subgraphs in $c$-closed
  graphs.
\newblock {\em Discrete Applied Mathematics}, 302:198--207, 2021.
\newblock \href {https://doi.org/10.1016/j.dam.2021.06.019}
  {\path{doi:10.1016/j.dam.2021.06.019}}.

\bibitem{Kostochka84}
Alexandr~V. Kostochka.
\newblock Lower bound of the {H}adwiger number of graphs by their average
  degree.
\newblock {\em Combinatorica}, 4(4):307--316, 1984.
\newblock \href {https://doi.org/10.1007/BF02579141}
  {\path{doi:10.1007/BF02579141}}.

\bibitem{KovacsEtAl19}
Istv{\'a}n~A. Kov{\'a}cs, Katja Luck, Kerstin Spirohn, Yang Wang, Carl Pollis,
  Sadie Schlabach, Wenting Bian, Dae-Kyum Kim, Nishka Kishore, Tong Hao,
  Michael~A. Calderwood, Marc Vidal, and Albert-L{\'a}szl{\'o} Barab{\'a}si.
\newblock Network-based prediction of protein interactions.
\newblock {\em Nature Communications}, 10:1240, 2019.
\newblock \href {https://doi.org/10.1038/s41467-019-09177-y}
  {\path{doi:10.1038/s41467-019-09177-y}}.

\bibitem{KumarRRT99}
Ravi Kumar, Prabhakar Raghavan, Sridhar Rajagopalan, and Andrew Tomkins.
\newblock Trawling the {Web} for emerging cyber-communities.
\newblock {\em Computer Networks}, 31(11--16):1481--1493, 1999.
\newblock \href {https://doi.org/10.1016/S1389-1286(99)00040-7}
  {\path{doi:10.1016/S1389-1286(99)00040-7}}.

\bibitem{LiEtAl20}
Rong-Hua Li, Sen Gao, Lu~Qin, Guoren Wang, Weihua Yang, and Jeffrey~Xu Yu.
\newblock Ordering heuristics for $k$-clique listing.
\newblock {\em Proceedings of the VLDB Endowment}, 13(11):2536--2548, 2020.
\newblock \href {https://doi.org/10.14778/3407790.3407843}
  {\path{doi:10.14778/3407790.3407843}}.

\bibitem{LickWhite70}
Don~R. Lick and Arthur~T. White.
\newblock $k$-degenerate graphs.
\newblock {\em Canadian Journal of Mathematics}, 22(5):1082--1096, 1970.
\newblock \href {https://doi.org/10.4153/CJM-1970-125-1}
  {\path{doi:10.4153/CJM-1970-125-1}}.

\bibitem{LiuSST21}
Xiaozhou Liu, Yudi Santoso, Venkatesh Srinivasan, and Alex Thomo.
\newblock Distributed enumeration of four node graphlets at quadrillion-scale.
\newblock In {\em Proceedings of the 33rd International Conference on
  Scientific and Statistical Database Management (SSDBM)}, pages 85--96. ACM,
  2021.
\newblock \href {https://doi.org/10.1145/3468791.3468805}
  {\path{doi:10.1145/3468791.3468805}}.

\bibitem{Luczak91}
Tomasz {\L}uczak.
\newblock Size and connectivity of the $k$-core of a random graph.
\newblock {\em Discrete Mathematics}, 91(1):61--68, 1991.
\newblock \href {https://doi.org/10.1016/0012-365X(91)90162-U}
  {\path{doi:10.1016/0012-365X(91)90162-U}}.

\bibitem{MaharajTH19}
Sridevi Maharaj, Brennan Tracy, and Wayne~B. Hayes.
\newblock {BLANT}---fast graphlet sampling tool.
\newblock {\em Bioinformatics}, 35(24):5363--5364, 2019.
\newblock \href {https://doi.org/10.1093/bioinformatics/btz603}
  {\path{doi:10.1093/bioinformatics/btz603}}.

\bibitem{matula}
David~W. Matula and Leland~L. Beck.
\newblock Smallest-last ordering and clustering and graph coloring algorithms.
\newblock {\em Journal of the ACM}, 30(3):417--427, 1983.
\newblock \href {https://doi.org/10.1145/2402.322385}
  {\path{doi:10.1145/2402.322385}}.

\bibitem{Milo02}
Ron Milo, Shai Shen-Orr, Shalev Itzkovitz, Nadav Kashtan, Dmitri Chklovskii,
  and Uri Alon.
\newblock Network motifs: Simple building blocks of complex networks.
\newblock {\em Science}, 298(5594):824--827, 2002.
\newblock \href {https://doi.org/10.1126/science.298.5594.824}
  {\path{doi:10.1126/science.298.5594.824}}.

\bibitem{MoharThomassen01}
Bojan Mohar and Carsten Thomassen.
\newblock {\em Graphs on Surfaces}.
\newblock Johns Hopkins University Press, Baltimore, MD, 2001.

\bibitem{MorrisonBHG06}
Julie~L. Morrison, Rainer Breitling, Desmond~J. Higham, and David~R. Gilbert.
\newblock A lock-and-key model for protein--protein interactions.
\newblock {\em Bioinformatics}, 22(16):2012--2019, 2006.
\newblock \href {https://doi.org/10.1093/bioinformatics/btl338}
  {\path{doi:10.1093/bioinformatics/btl338}}.

\bibitem{MutzelOS98}
Petra Mutzel, Thomas Odenthal, and Mark Scharbrodt.
\newblock The thickness of graphs: A survey.
\newblock {\em Graphs and Combinatorics}, 14(1):59--73, 1998.
\newblock \href {https://doi.org/10.1007/PL00007219}
  {\path{doi:10.1007/PL00007219}}.

\bibitem{nash}
C.~St. J.~A. Nash-Williams.
\newblock Decomposition of finite graphs into forests.
\newblock {\em Journal of the London Mathematical Society}, s1-39(1):12, 1964.
\newblock \href {https://doi.org/10.1112/jlms/s1-39.1.12}
  {\path{doi:10.1112/jlms/s1-39.1.12}}.

\bibitem{NesetrilOdM12}
Jaroslav Ne{\v{s}}et{\v{r}}il and Patrice {Ossona de Mendez}.
\newblock {\em Sparsity: Graphs, Structures, and Algorithms}, volume~28 of {\em
  Algorithms and Combinatorics}.
\newblock Springer, Berlin, Heidelberg, 2012.
\newblock \href {https://doi.org/10.1007/978-3-642-27875-4}
  {\path{doi:10.1007/978-3-642-27875-4}}.

\bibitem{OrtmannB14}
Mark Ortmann and Ulrik Brandes.
\newblock Triangle listing algorithms: Back from the diversion.
\newblock In {\em Proceedings of the 16th Workshop on Algorithm Engineering and
  Experiments (ALENEX)}, pages 1--8, 2014.
\newblock \href {https://doi.org/10.1137/1.9781611973198.1}
  {\path{doi:10.1137/1.9781611973198.1}}.

\bibitem{OrtmannB17}
Mark Ortmann and Ulrik Brandes.
\newblock Efficient orbit-aware triad and quad census in directed and
  undirected graphs.
\newblock {\em Applied Network Science}, 2(1):13, 2017.
\newblock \href {https://doi.org/10.1007/s41109-017-0027-2}
  {\path{doi:10.1007/s41109-017-0027-2}}.

\bibitem{Penrose03}
Mathew Penrose.
\newblock {\em Random Geometric Graphs}, volume~5 of {\em Oxford Studies in
  Probability}.
\newblock Oxford University Press, Oxford, 2003.
\newblock \href {https://doi.org/10.1093/acprof:oso/9780198506263.001.0001}
  {\path{doi:10.1093/acprof:oso/9780198506263.001.0001}}.

\bibitem{PinarSV17}
Ali Pinar, C.~Seshadhri, and Vaidyanathan Vishal.
\newblock {ESCAPE}: Efficiently counting all 5-vertex subgraphs.
\newblock In {\em Proceedings of the 26th International Conference on World
  Wide Web (WWW)}, pages 1431--1440, 2017.
\newblock \href {https://doi.org/10.1145/3038912.3052597}
  {\path{doi:10.1145/3038912.3052597}}.

\bibitem{PittelSW96}
Boris Pittel, Joel Spencer, and Nicholas Wormald.
\newblock Sudden emergence of a giant $k$-core in a random graph.
\newblock {\em Journal of Combinatorial Theory, Series B}, 67(1):111--151,
  1996.
\newblock \href {https://doi.org/10.1006/jctb.1996.0036}
  {\path{doi:10.1006/jctb.1996.0036}}.

\bibitem{Przulj07}
Nata{\v{s}}a Pr{\v{z}}ulj.
\newblock Biological network comparison using graphlet degree distribution.
\newblock {\em Bioinformatics}, 23(2):e177--e183, 2007.
\newblock \href {https://doi.org/10.1093/bioinformatics/btl301}
  {\path{doi:10.1093/bioinformatics/btl301}}.

\bibitem{PrzuljCJ04}
Nata{\v{s}}a Pr{\v{z}}ulj, Derek~G. Corneil, and Igor Jurisica.
\newblock Modeling interactome: Scale-free or geometric?
\newblock {\em Bioinformatics}, 20(18):3508--3515, 2004.
\newblock \href {https://doi.org/10.1093/bioinformatics/bth436}
  {\path{doi:10.1093/bioinformatics/bth436}}.

\bibitem{RibeiroEtAl21}
Pedro Ribeiro, Pedro Paredes, Miguel E.~P. Silva, David Apar{\'\i}cio, and
  Fernando Silva.
\newblock A survey on subgraph counting: Concepts, algorithms, and applications
  to network motifs and graphlets.
\newblock {\em ACM Computing Surveys}, 54(2):28:1--28:36, 2021.
\newblock \href {https://doi.org/10.1145/3433652} {\path{doi:10.1145/3433652}}.

\bibitem{Riordan08}
Oliver Riordan.
\newblock The $k$-core and branching processes.
\newblock {\em Combinatorics, Probability and Computing}, 17(1):111--136, 2008.
\newblock \href {https://doi.org/10.1017/S0963548307008589}
  {\path{doi:10.1017/S0963548307008589}}.

\bibitem{SaneiMehriST18}
Seyed-Vahid Sanei-Mehri, Ahmet~Erdem Sar{\i}y{\"u}ce, and Srikanta Tirthapura.
\newblock Butterfly counting in bipartite networks.
\newblock In {\em Proceedings of the 24th {ACM} {SIGKDD} International
  Conference on Knowledge Discovery and Data Mining ({KDD})}, pages 2150--2159.
  ACM, 2018.
\newblock \href {https://doi.org/10.1145/3219819.3220097}
  {\path{doi:10.1145/3219819.3220097}}.

\bibitem{ShinER18}
Kijung Shin, Tina Eliassi-Rad, and Christos Faloutsos.
\newblock Patterns and anomalies in $k$-cores of real-world graphs with
  applications.
\newblock {\em Knowledge and Information Systems}, 54(3):677--710, 2018.
\newblock \href {https://doi.org/10.1007/s10115-017-1077-6}
  {\path{doi:10.1007/s10115-017-1077-6}}.

\bibitem{SzekeresWilf68}
George Szekeres and Herbert~S. Wilf.
\newblock An inequality for the chromatic number of a graph.
\newblock {\em Journal of Combinatorial Theory}, 4(1):1--3, 1968.
\newblock \href {https://doi.org/10.1016/S0021-9800(68)80081-X}
  {\path{doi:10.1016/S0021-9800(68)80081-X}}.

\bibitem{Thomason84}
Andrew Thomason.
\newblock An extremal function for contractions of graphs.
\newblock {\em Mathematical Proceedings of the Cambridge Philosophical
  Society}, 95(2):261--265, 1984.
\newblock \href {https://doi.org/10.1017/S0305004100061521}
  {\path{doi:10.1017/S0305004100061521}}.

\bibitem{WilliamsWWY15}
Virginia {Vassilevska Williams}, Joshua~R. Wang, Richard~Ryan Williams, and
  Huacheng Yu.
\newblock Finding four-node subgraphs in triangle time.
\newblock In {\em Proceedings of the 26th Annual ACM-SIAM Symposium on Discrete
  Algorithms (SODA)}, pages 1671--1680. SIAM, 2015.
\newblock \href {https://doi.org/10.1137/1.9781611973730.111}
  {\path{doi:10.1137/1.9781611973730.111}}.

\bibitem{WangC12}
Jia Wang and James Cheng.
\newblock Truss decomposition in massive networks.
\newblock {\em Proceedings of the VLDB Endowment}, 5(9):812--823, 2012.
\newblock \href {https://doi.org/10.14778/2311906.2311909}
  {\path{doi:10.14778/2311906.2311909}}.

\bibitem{WattsStrogatz98}
Duncan~J. Watts and Steven~H. Strogatz.
\newblock Collective dynamics of `small-world' networks.
\newblock {\em Nature}, 393(6684):440--442, 1998.
\newblock \href {https://doi.org/10.1038/30918} {\path{doi:10.1038/30918}}.

\bibitem{YuPTG06}
Haiyuan Yu, Alberto Paccanaro, Valery Trifonov, and Mark Gerstein.
\newblock Predicting interactions in protein networks by completing defective
  cliques.
\newblock {\em Bioinformatics}, 22(7):823--829, 2006.
\newblock \href {https://doi.org/10.1093/bioinformatics/btl014}
  {\path{doi:10.1093/bioinformatics/btl014}}.

\bibitem{ZechnerL14}
Niklas Zechner and Andrzej Lingas.
\newblock Efficient algorithms for subgraph listing.
\newblock {\em Algorithms}, 7(2):243--252, 2014.
\newblock \href {https://doi.org/10.3390/a7020243}
  {\path{doi:10.3390/a7020243}}.

\bibitem{ZhangEtAl24Pseudo}
Yalong Zhang, Rong-Hua Li, Qi~Zhang, Hongchao Qin, Lu~Qin, and Guoren Wang.
\newblock Efficient algorithms for pseudoarboricity computation in large static
  and dynamic graphs.
\newblock {\em Proceedings of the {VLDB} Endowment}, 17(11):2722--2734, 2024.
\newblock \href {https://doi.org/10.14778/3681954.3681958}
  {\path{doi:10.14778/3681954.3681958}}.

\end{thebibliography}

\renewcommand{\emph}[1]{\textbf{\textit{#1}}}
\clearpage
\appendix
% ---------------------------------------------------------------------
% Appendices A-E hold material moved out of the body to meet the page
% limit (Dec 2026). The moved text is unchanged.
% ---------------------------------------------------------------------
\section{\texorpdfstring{Omitted proofs and details: complete multipartite graphlets}{Omitted proofs and details: complete multipartite graphlets}}\label{app:omit-multi}
This appendix contains the proofs and details omitted from Section~\ref{sec:classical}, in the order of that section.

\ifFull
\begin{proof}[Proof of Lemma~\ref{lem:sqrtL}]
Repeatedly delete a vertex of minimum remaining degree \cite{matula}. Let
\(v\) be a vertex whose degree at the moment of its deletion is largest,
say \(d^*\), and let \(G'\) be the subgraph induced by the vertices that
remain just before \(v\) is deleted. Since \(v\) has minimum degree in
\(G'\), every vertex of \(G'\) has degree at least \(d^*\) in \(G'\). In the
deletion order every vertex has at most \(d^*\) later neighbors, so
\(d\le d^*\). Conversely, in any vertex order the earliest vertex of \(G'\)
has all of its neighbors in \(G'\) later in the order, hence at least
\(d^*\) later neighbors, so \(d\ge d^*\). Thus \(G'\) has minimum degree
\(d\). If \(d\ge1\), then \(G'\) has at least \(d+1\) vertices, each of
degree at least \(d\), so \(G'\) has at least \(d(d+1)/2\) edges, and hence
\(d(d+1)/2\le m\). The inequality is trivial when \(d=0\). It gives
\(d^2<2m\), so \(d<\sqrt{2m}\).

Partitioning the forward edges by their position in the forward list of their earlier endpoint gives \(d\) forests, since the earliest vertex of a cycle would have two outgoing edges in the same part. Hence \(\alpha\le d\). 
\end{proof}
\fi

\begin{proof}[Proof of Lemma~\ref{lem:forward}]
Every edge lies in exactly one forward list, which gives the first equation.
Every forward wedge is counted once, by its pair of ends, which gives the
second. For a vertex \(v\) put \(x=d^+(v)\), so \(0\le x\le d\). Then
\[
 \binom x2=\frac{x(x-1)}2\le\frac{x(d-1)}2,\qquad
 \binom x3=\frac{x(x-1)(x-2)}6\le\frac{x(d-1)(d-2)}6 ,
\]
where the second inequality is trivial for \(x\le2\), because then the left
side is zero and \((d-1)(d-2)\ge0\) for every integer \(d\). Summing over
\(v\) and using \(\sum_vx=m\) gives the bounds on \(\Pi_2\) and \(\Pi_3\).
The earliest vertex of a triangle is the center of a forward wedge whose
ends are the other two vertices. Distinct triangles give distinct wedges, so
\(T\le\Pi_2\). For the last claims, \(d\le2\alpha-1\) when \(m\ge1\), as noted above. Hence \((d-1)/2\le\alpha-1\), and
\((d-1)(d-2)/6\le(2\alpha-2)(2\alpha-3)/6\le4\alpha^2/6\).
\end{proof}

\begin{proof}[Proof of Lemma~\ref{lem:indepsets}]
First, \(g\ge a^2\ge a(a-1)\). Since \((1-x_0)\cdots(1-x_{a-1})\ge
1-(x_0+\cdots+x_{a-1})\) for numbers \(x_i\in[0,1]\),
\[
 \binom ga=\frac{g^a}{a!}\prod_{i=0}^{a-1}\Bigl(1-\frac ig\Bigr)
 \ \ge\ \frac{g^a}{a!}\Bigl(1-\frac{a(a-1)}{2g}\Bigr)\ \ge\ \frac{g^a}{2\cdot a!}.
\]
Second, \(S\) spans at most \(dg\) edges, since in a degeneracy order every member of \(S\) has at most \(d\) later neighbors in \(S\), and each
of them lies in \(\binom{g-2}{a-2}\le g^{a-2}/(a-2)!\) of the \(a\)-element
subsets. At most \(dg^{a-1}/(a-2)!\) subsets therefore contain an edge, and
this is at most \(g^a/(4\cdot a!)\) because \(g\ge4a(a-1)d\). The remaining
subsets, at least \(g^a/(2\cdot a!)-g^a/(4\cdot a!)\) of them, are
independent.
\end{proof}

\begin{figure}[!hbt]
\centering
\begin{tikzpicture}[x=1cm,y=1cm,font=\small,
 v/.style={circle,draw=black!82,fill=white,minimum size=5.8mm,inner sep=.5pt},
 key/.style={v,line width=1.3pt,draw=black},
 apex/.style={v,fill=blue!16},
 e/.style={->,>=stealth,line width=.6pt,draw=black!72,shorten >=.5pt},
 lab/.style={font=\footnotesize,inner sep=1.5pt},
 bld/.style={->,>=stealth,draw=black!45,line width=.5pt,shorten <=2pt,shorten >=2pt}]
 \node[apex] (a) at (0,1.3) {\(a\)};
 \node[apex] (b) at (0,0) {\(b\)};
 \node[apex] (c) at (0,-1.3) {\(c\)};
 \node[key] (x) at (2.3,1.3) {\(x\)};
 \node[key] (y) at (2.3,0) {\(y\)};
 \node[key] (z) at (2.3,-1.3) {\(z\)};
 \foreach \p in {a,b,c}{\foreach \q in {x,y,z}{\draw[e] (\p) -- (\q);}}
 \draw[e] (x) -- (y);
 \draw[e] (y) -- (z);
 \draw[e] (x) to[out=-25,in=25,looseness=1.25] (z);
 % building the triple apex index
 \draw[black!24] (3.45,1.85) -- (3.45,-1.6);
 \node[lab,anchor=west,font=\footnotesize\bfseries] at (3.65,1.75) {Forward lists};
 \node[lab,anchor=west] (fa) at (3.7,1.25) {\(a\colon x,y,z\)};
 \node[lab,anchor=west] (fb) at (3.7,.75) {\(b\colon x,y,z\)};
 \node[lab,anchor=west] (fc) at (3.7,.25) {\(c\colon x,y,z\)};
 \node[lab,anchor=west] at (3.7,-.25) {\(x\colon y,z\)};
 \node[lab,anchor=west] at (3.7,-.75) {\(y\colon z\)};
 \node[lab,anchor=west] at (3.7,-1.25) {\(z\colon\emptyset\)};
 \node[lab,anchor=west,font=\footnotesize\bfseries] at (6.15,1.75) {Records};
 \node[lab,anchor=west] (ra) at (6.2,1.25) {\((x,y,z;\,a)\)};
 \node[lab,anchor=west] (rb) at (6.2,.75) {\((x,y,z;\,b)\)};
 \node[lab,anchor=west] (rc) at (6.2,.25) {\((x,y,z;\,c)\)};
 \node[lab,anchor=west,font=\footnotesize\bfseries] at (8.5,1.75) {Triple apex index};
 \node[lab,anchor=west,draw=blue!55!black,fill=blue!10,rounded corners=1pt,inner xsep=3pt,inner ysep=2pt] (ix) at (8.55,.75) {\((x,y,z)\mapsto[a,b,c]\)};
 \foreach \i in {a,b,c}{\draw[bld] (f\i.east) -- (r\i.west);}
 \foreach \i in {a,b,c}{\draw[bld] (r\i.east) -- (ix.west);}
\end{tikzpicture}
\caption{A triple apex list, used by the search for \(K_5-e=K_{1,1,1,2}\). Deleting a vertex of minimum remaining degree, breaking ties alphabetically, gives the order \(a\prec b\prec c\prec x\prec y\prec z\), and here \(d=3\). Each edge is an arrow from its earlier to its later endpoint. The host has three induced copies of \(K_5-e\), each formed by the triangle \(x,y,z\) (bold) and two of \(a\), \(b\), and \(c\) (blue). The forward lists of \(a\), \(b\), and \(c\) all contain \(\{x,y,z\}\), so each of these vertices writes a record with key \((x,y,z)\), and sorting the records groups them into the apex list \(C^-(x,y,z)=[a,b,c]\), the only entry of the triple apex index. From \(s=a\), the search chooses the triangle \(R=\{x,y,z\}\) in \(N^+(a)\) and scans \(\Gamma(R)\), which is \(N^+(x)=[y,z]\) followed by \(C^-(R)=[a,b,c]\). It rejects \(y\), \(z\), and \(a\), and it accepts \(b\) and \(c\), which follow \(a\) and are not adjacent to it. From \(s=b\) it accepts \(c\), so each copy is found exactly once.}
\label{fig:triple-apex}
\end{figure}
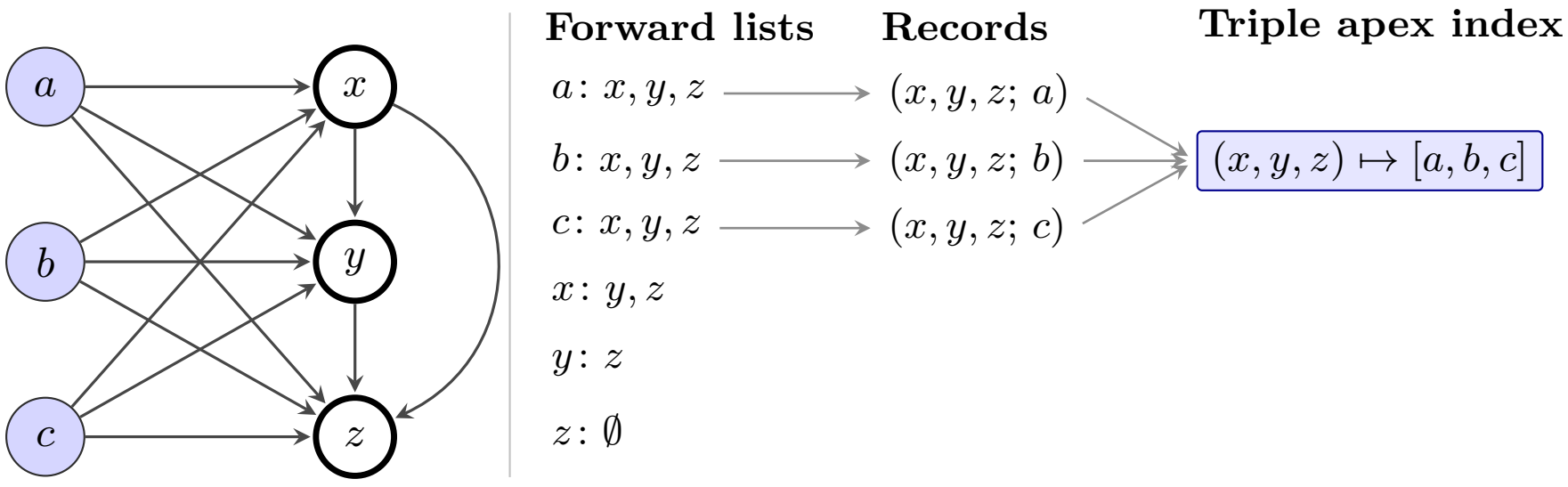

\bfparagraph{Building the apex index.}
Figure~\ref{fig:triple-apex} shows an example for \(J=\{3\}\). In general, for a set \(J\) of positive integers, the apex index for \(J\) is built
as follows.
\begin{enumerate}
\item\label{step:base}  \emph{Order and forward lists.} Radix-sort the two directed copies of each edge into lexicographic order by tail and head, with a stable pass by head followed by a stable pass by tail, which gives sorted adjacency arrays. Compute \(\prec\) by peeling with buckets \cite{matula}, and record the position \(\mathrm{pos}(v)\in[0,n)\) of every vertex in it. Visit the vertices in the order \(\prec\), and append each visited vertex \(v\) to the forward list of each earlier neighbor of \(v\). Every forward list is then sorted by \(\prec\), and numbering the forward lists one after another gives the table of forward edges.
\item\label{step:records} \emph{Records.} Fix \(j\in J\). Visit the vertices
\(v\) in the order \(\prec\). For each of them, generate the \(j\)-element
subsets of \(N^+(v)\) in lexicographic order with \(j\) nested loops over the
sorted list, and for each subset \(R=\{x_1\prec\cdots\prec x_j\}\) write the
record \((\mathrm{pos}(x_1),\ldots,\mathrm{pos}(x_j);v)\).
\item\label{step:sort} \emph{Sorting.} Sort the records by their keys
\((\mathrm{pos}(x_1),\ldots,\mathrm{pos}(x_j))\) with \(j\) passes of a
stable counting sort, from the last coordinate to the first. The records
with the same set \(R\) are then consecutive, and their last entries form the
apex list \(C^-(R)\).
\item\label{step:store} \emph{Storing.} Store the apex lists one after
another in an array \(A_j\), and store the distinct keys in lexicographic
order in a directory \(D_j\), each with the offset and the length of its
block in \(A_j\).
\end{enumerate}
\gdefinition{Apex index}
Write \(\mathcal A_J=(\mathrm{pos},N^+,(D_j,A_j)_{j\in J})\) for the
index just built. For \(|R|\in J\), the lookup \(\mathcal A_J[R]\)
returns the block \(C^-(R)\), represented by its offset and length.
An absent key returns the empty block. A batch of lookups merges its sorted
keys with \(D_j\). A single lookup uses the following binary search.

A request for a set \(R\) with \(|R|=j\) sorts the members of \(R\) by
position and binary searches for its key in \(D_j\). An absent key means
that \(c^-(R)=0\). Otherwise the block gives \(c^-(R)\), and the \(i\)th
member of \(C^-(R)\) is read from \(A_j\). 

\begin{proof}[Proof of Lemma~\ref{lem:setindex}]
\emph{Size.} For \(0\le x\le d\) we have
\(\binom xj=x(x-1)\cdots(x-j+1)/j!\le x\,d^{j-1}/j!\), and summing over the
vertices with \(\sum_vd^+(v)=m\) gives the bound on \(\Pi_j\).

\emph{Construction.} We use the construction described above.
Step~\ref{step:base} takes \(O(n+m)\) time, since radix sorting the edges and peeling with buckets take \(O(n+m)\) time \cite{matula}, and forming the forward lists touches each edge once. In Step~\ref{step:records}, the nested loops
produce each record in \(O(1)\) time, so all \(\Pi_j\) records take
\(O(n+\Pi_j)\) time. In Step~\ref{step:sort}, every coordinate is an integer
in \([0,n)\), so each of the \(j\) passes takes \(O(n+\Pi_j)\) time. Because
the records were generated in the order \(\prec\) of their apexes and the
sort is stable, every apex list is itself sorted by \(\prec\).
Step~\ref{step:store} takes \(O(\Pi_j)\) time and space.

\emph{Requests.} Sorting the members of \(R\) takes \(O(1)\) time for
constant \(j\). Comparing two keys takes \(O(j)\) time, and \(D_j\) has at
most \(\Pi_j\le n^{j+1}\) entries, so the binary search takes \(O(\log n)\)
time. For a batch of \(q\) requests, radix sorting the requested keys takes \(O(n+q)\) time,
and merging them with \(D_j\) for all \(j\in J\) takes \(O(q+\sum_{j\in J}\Pi_j)\) time and gives each request the offset
and the length of its block. Summing over \(j\in J\) gives the claimed time and space.
\end{proof}

\bfparagraph{The apex indexes used in this paper.}
\leavevmode For complete multipartite graphlets with at most six vertices,
Algorithm~1 requires orders at most four. By
Lemma~\ref{lem:forward} and the bound above, with \(d\le2\alpha-1\) when
\(m\ge1\), their numbers of records are
\[
 \Pi_1=m,\qquad \Pi_2\le(\alpha-1)m,\qquad \Pi_3\le\tfrac23\alpha^2m,\qquad
 \Pi_4\le\tfrac{d^3m}{24}\le\tfrac13\alpha^3m .
\]
For the exclusion trees of Section~\ref{sec:sixindex} we also
allow keys of size \(k-1\). At \(k=6\) this adds order five, with
\(\Pi_5\le d^4m/120\) by Lemma~\ref{lem:setindex}.

The apex index of order one is the set of earlier-neighbor lists, which is
the transpose of the forward lists and takes \(O(n+m)\) time and space. In
every order, the construction is a single scan of the forward lists followed
by radix sorting. It uses no hashing and no randomization, it stores at
most \(j+3\) words per record of order \(j\) besides the \(O(n+m)\) words of
the forward lists, and its lookups are binary searches. A
hash table keyed by the set \(R\) would answer requests in \(O(1)\) expected
time, but it would be randomized, and a sorted directory keeps every lookup a
fixed sequence of comparisons. The index is static: it is built once and
then only read.

\begin{proof}[Proof of Lemma~\ref{lem:gammaR}]
Let \(z\) be a common neighbor. If \(x_0\prec z\), then \(z\in N^+(x_0)\), and
\(z\notin C^-(R)\) since \(z\) does not precede \(x_0\). If \(z\prec x_0\),
then \(z\) precedes every member of \(R\), so \(R\subseteq N^+(z)\), that is,
\(z\in C^-(R)\), and \(z\notin N^+(x_0)\).  Members of \(C^-(R)\) are adjacent to every member of \(R\) by definition. An entry \(z\) of \(N^+(x_0)\) is adjacent to \(x_0\), so it is a common neighbor exactly when \(z\notin R\) and \(z\) is adjacent to every member of \(R\) other than \(x_0\). The inequalities hold because \(C^-(R)\) consists of common neighbors, every common neighbor is an entry, \(d^+(x_0)\le d\), and \(c^-(R)\le c(R)\). In particular, no member of \(R\) is a
common neighbor, since no vertex is adjacent to itself.
\end{proof}

\bfparagraph{Which index each graphlet needs.}
Step~3 of Algorithm~1 reads the list \(C^-(X)\) for a set \(X\) of \(k-a\)
vertices whenever the part of \(v\) has size \(a\ge2\). The algorithm therefore uses the index of
Lemma~\ref{lem:setindex} for the set sizes \(J=\{k-a_i:\ a_i\ge2\}\). The
pair apex index is needed precisely when \(2\in J\). If \(J\) is
nonempty, its largest key size is \(k\) minus the size of the smallest
part of size at least two. The clique minus an edge,
\(K_k-e=K_{1,\ldots,1,2}\), attains the maximum \(k-2\) for every \(k\),
which gives the bound \(O(n+\alpha^{k-3}m)\) in
Theorem~\ref{thm:multipartite}. Table~\ref{tab:indexsizes} lists the index
needed by each complete multipartite graphlet with at most six vertices.
Cliques need only the order and the forward lists.

\begin{table}[htbp]

\caption{The set sizes \(J=\{k-a_i:\ a_i\ge2\}\) and the index used by
Algorithm~1 for each complete multipartite graphlet with at most six
vertices. By Lemma~\ref{lem:setindex}, the lists for sets of size \(j\) take
\(O(\alpha^{j-1}m)\) words, in addition to \(O(n+m)\) words for the
adjacency data.}
\label{tab:indexsizes}
\centering\small
\begin{tabular}{@{}>{\raggedright\arraybackslash}p{5.0cm}l>{\raggedright\arraybackslash}p{5.6cm}@{}}
\toprule
Graphlet & \(J\) & Index\\
\midrule
Triangle, \(K_4\), \(K_5\), \(K_6\) & \(\emptyset\) & Forward lists only\\
Stars \(K_{1,2}\), \(K_{1,3}\), \(K_{1,4}\), \(K_{1,5}\) & \(\{1\}\) & Apex lists of single vertices, \(O(n+m)\) words\\
Square \(K_{2,2}\), diamond \(K_{1,1,2}\), books \(K_{1,1,3}\), \(K_{1,1,4}\) & \(\{2\}\) & Pair apex index, \(O(n+\alpha m)\) words\\
\(K_{2,3}\) & \(\{2,3\}\) & Pair and triple apex indexes, \(O(n+\alpha^2m)\) words\\
Wheel \(K_{1,2,2}\), \(K_5-e\), \(K_{3,3}\), \(K_{1,1,1,3}\) & \(\{3\}\) & Triple apex index, \(O(n+\alpha^2m)\) words\\
\(K_{2,4}\), \(K_{1,2,3}\) & \(\{2,4\}\), \(\{3,4\}\) & Two apex indexes, including the quadruple one, \(O(n+\alpha^3m)\) words\\
Octahedron \(K_{2,2,2}\), \(K_{1,1,2,2}\), \(K_6-e\) & \(\{4\}\) & Quadruple apex index, \(O(n+\alpha^3m)\) words\\
\bottomrule
\end{tabular}
\end{table}

\begin{proof}[Proof of Theorem~\ref{thm:multipartite}]
\emph{Correctness.} First let \(a=1\). Then the branch reports \(\{v\}\cup X\) for every set \(X\subseteq N^+(v)\) that passes the test of step~1. Since \(v\) precedes all members of \(X\) and is adjacent to all of them, this is a copy
in which the earliest vertex \(v\) is a part by itself. Every such copy is reported exactly once, because it determines \(v\) and~\(X\). Now let \(a\ge2\).
Let \(P\cup X\) be reported, with \(P=\{v\}\cup Y\cup Z\).
Every member of \(X\) is adjacent to \(v\), because \(X\subseteq N^+(v)\), to
every member of \(Y\) by the test of step~4, and to every member of \(Z\),
because \(Z\subseteq C^-(X)\). The set \(P\) has \(a\) distinct vertices, is
disjoint from \(X\), and is independent. Since \(X\) induces \(H\) with one
part of size \(a\) deleted, the \(k\) vertices induce a copy of \(H\) in which
\(P\) is a part, and its earliest vertex is \(v\). Conversely, let \(Q\) be a
copy with earliest vertex \(v\), and let \(P\) be the part of \(Q\) containing
\(v\), of size \(a\). The set \(X=Q\setminus P\) lies in \(N^+(v)\) and is
chosen in step~1 for this \(a\). The other members of \(P\) are
common neighbors of \(X\) that follow \(v\), are not adjacent to \(v\), and
are pairwise nonadjacent. By Lemma~\ref{lem:gammaR}, each of them occurs
exactly once in \(\Gamma(X)\), so exactly one split \(j\) and one choice of
\(Y\) and \(Z\) give \(P\setminus\{v\}\). Hence \(Q\) is reported exactly once,
in the branch for the size of the part containing its earliest vertex.

\emph{Trials for the vertex and the key.} Each branch tries \(n\) vertices
\(v\). A partial choice of \(j\ge1\) members of \(N^+(v)\) leaves at most the
positions after its last member, so over all \(v\) the trials for \(X\) number
at most \(\Pi_1+\cdots+\Pi_{k-a}\). By~\eqref{eq:pij} this is
\(O(m+d^{k-a-1}m)\).

\emph{Completion trials.} Fix \(a\ge2\) and a set \(X\) that passes the test of step~1.
Write \(b=c^-(X)\) and \(h=d^+(x)\), where \(x=\min_\prec X\). Exactly \(b\)
vertices \(v\) give this key, namely the members of \(C^-(X)\), since the test
of step~1 depends only on \(X\). Over all these vertices and all splits, the
number of trials, including those that fail, is
\begin{equation}\label{eq:multipartite-trials}
 L_a(X)=b\sum_{j=0}^{a-1}\binom hj\binom b{a-1-j}
       =b\binom{h+b}{a-1}.
\end{equation}
The equality counts the subsets of two disjoint lists. It includes choices
that reuse \(v\) or fail an independence test. Each feasible prefix extends to
a full trial before testing, so the number of nonempty completion prefixes is
at most \((a-1)L_a(X)\).

Assume \(m>0\), so \(d\ge1\). If \(b<4a^2(d+1)\), then \(h+b=O(d)\) and
\(L_a(X)=O(bd^{a-1})\). Summing over short lists,
\[
 \sum_{\text{short }X} L_a(X)
 \le O(d^{a-1})\sum_{|X|=k-a}c^-(X)
 =O(d^{a-1}\Pi_{k-a})=O(md^{k-2}),
\]
since each record \((X;v)\) contributes once. If \(b\ge4a^2(d+1)\), then
\(L_a(X)=O(b^a)\). By Lemma~\ref{lem:indepsets}, at least \(b^a/(4\cdot a!)\)
independent \(a\)-subsets \(I\) lie in \(C^-(X)\). Each \(X\cup I\) induces
\(H\). All of \(I\) precedes every vertex of \(X\), so \(I\) is the part
containing the earliest vertex of this copy, and the copy determines \(I\),
\(a\), and \(X\). Thus the sum over long lists is \(O(t)\). The charge is for
the entire key, even if a particular vertex \(v\) or split produces no output.

\emph{Total.} Let \(N\) be the sum of~\eqref{eq:multipartite-trials} over the
distinct sizes \(a\ge2\) and the sets \(X\) that pass the test of step~1, plus \(\Pi_{k-1}\) if \(H\) has
a part of size one, which counts the trials of that branch. These are the
trials that fill all \(k\) positions, where a trial that we reject can use the same vertex twice, and \(N=O(md^{k-2}+t)\). Including the
vertices \(v\) and the partial choices of \(X\), the algorithm makes
\(O(n+md^{k-2}+t)\) trials. If \(m=0\), there is no copy. As
\(J\subseteq\{1,\ldots,k-2\}\), Lemma~\ref{lem:setindex} gives
\(O(n+\alpha^{k-3}m)\) construction time and space.

\emph{Deterministic implementation.} For \(a\ge2\), iterate over the grouped
records \((X;v)\) of the apex index. Each record has a pointer to its block,
which avoids a directory search. Test each distinct key once. For \(a=1\),
generate the forward subsets directly. For fixed \(k\), each test needs only a
constant number of adjacency tests. 
Batch the key tests and then the candidate tests
in buffers of \(n+m\) trials. Radix-sort each buffer's queries by their two
endpoints, merge them with the sorted edge file, and scatter the answers back
to their trials. Each full buffer takes \(O(n+m)\) time, with at most one
partial buffer per phase. Feasible fixed-size subsets are generated in
constant amortized time by increasing positions. The total time is therefore
\(O(n+m+\sum_{j\in J}\Pi_j+N)=O(n+\alpha^{k-2}m+t)\).
\end{proof}

\ifFull
\begin{proof}[Proof of Corollary~\ref{cor:multipartitelist}]
A complete multipartite graph is determined by the multiset of its part
sizes, which is a partition of its number of vertices, and it is connected
exactly when there are at least two parts. Five and six have six and ten
partitions into at least two parts, and three and four have two and four.
Checking the nonadjacency classes identifies the graphlets of
Figure~\ref{fig:graphlets}. For example, graphlet~27 is the wheel with four
spokes, whose two pairs of opposite rim vertices and its hub form the parts
of \(K_{1,2,2}\).
\end{proof}
\fi

\bfparagraph{Examples.}
The following graphs show which terms of the bound are needed. The graph
\(K_{2,r}\) has \(\binom r2\) induced squares and \(\binom r3\) induced copies of
\(K_{2,3}\). Adding the edge between its two vertices of degree \(r\) gives
\(K_{1,1,r}\), with \(\binom r2\) induced diamonds and \(\binom r3\) induced
books. In these graphs the term \(t\) dominates the other terms of the bound,
as it must, since every copy is reported.

\section{\texorpdfstring{Omitted proofs and details: single-core graphlets}{Omitted proofs and details: single-core graphlets}}\label{app:omit-core}
This appendix contains the proofs omitted from Section~\ref{sec:range}, followed by examples and a comparison with earlier work.

\begin{proof}[Proof of Lemma~\ref{lem:twosource}]
Suppose first that \(\overline H\) contains neither. The sources of an
acyclic orientation of \(H\) are pairwise nonadjacent in \(H\), so they form
a clique of \(\overline H\), and there are at most two of them. If there is
one source, every vertex is reachable from it. Suppose that there are two
sources \(s_1\) and \(s_2\), and that neither reaches every vertex other than
the other. Then some vertex \(u\ne s_2\) is not reachable from \(s_1\), and
some vertex \(w\ne s_1\) is not reachable from \(s_2\). Every vertex is
reachable from a source, so \(u\) is reachable only from \(s_2\), \(w\) only
from \(s_1\), and \(u\ne w\). An edge between \(s_1\) and \(u\) would be
directed away from the source \(s_1\), so \(s_1u\) is an edge of
\(\overline H\), and so is \(s_2w\). An edge between \(u\) and \(w\) would make
one of them reachable from the source of the other, so \(uw\) is an edge of
\(\overline H\) as well. Together with \(s_1s_2\), these edges form the
four-cycle \(s_1s_2wu\) in \(\overline H\), a contradiction.

Conversely, if \(\overline H\) has a triangle, an order that puts its three
vertices first makes all three of them sources, and none of them reaches the
other two. If \(\overline H\) has no triangle but a four-cycle \(s_1s_2wu\),
then its diagonals \(s_1w\) and \(s_2u\) are edges of \(H\). Order \(s_1\),
\(s_2\), \(u\), and \(w\) first, followed by the other vertices. The only
earlier neighbor of \(u\) is \(s_2\), and the only earlier neighbor of \(w\) is
\(s_1\), so \(u\) is reachable only from \(s_2\), and \(w\) only from \(s_1\).
Every later vertex is adjacent to \(s_1\) or to \(s_2\), since \(\overline H\)
has no triangle, so \(s_1\) and \(s_2\) are the only sources, and neither of
them reaches every vertex other than the other.
\end{proof}

\begin{proof}[Proof of Lemma~\ref{lem:avoidset}]
Recall that we have a simple graph \(L\) with no isolated vertices and \(\ell\) edges. After $O(\ell)$ preprocessing time, we wish to answer queries that list the \(r\) edges of \(L\) that have no endpoint in a set \(S\) of at most \(s\) vertices of \(L\), in query time \(O((s+1)^2+r)\).

\emph{Preprocessing.} Let \(B\) be the set of heavy vertices of \(L\), that is, a set of \(\min\{2s+2,|V(L)|\}\)
vertices of \(L\) of the largest degrees, and let \(D\) be the smallest
degree of a member of \(B\). Order $B$ arbitrarily and, at each member of
\(B\), store the list of incident edges. Separately, store the list \(E'\) of the remaining edges in \(L\) that have no endpoint in \(B\). Counting
sort by degree finds \(B\), so all of this takes \(O(|V(L)|+\ell)=O(\ell)\)
time.

\emph{Heavy vertices.} In each query, for each \(h\in B\setminus S\), scan the edges at
\(h\). Skip an edge \(\{h,y\}\) if \(y\in S\), or if \(y\in B\) precedes
\(h\) in the order of \(B\), and list it otherwise. Every edge with an
endpoint in \(B\) and no endpoint in \(S\) is listed exactly once,
from its first endpoint in \(B\). Each \(h\) skips at most \(|S|+|B|\)
edges, so this step takes \(O((s+1)^2+r)\) time.

\emph{Light vertices.} In each query, scan \(E'\) and list the edges that have no endpoint in \(S\). We need only analyze the case that \(E'\) is nonempty. An edge of \(E'\) that is skipped has an endpoint in \(S\setminus B\), of degree at most \(D\), so at most \(sD\) edges are skipped. Because
\(E'\) is nonempty, \(|V(L)|>2s+2\), so \(B\setminus S\) has at least
\(s+2\) vertices, each with at least \(D-s\) edges to vertices outside
\(S\). These edges are listed by the first step, and each is counted at
most twice, so \(r\ge(s+2)(D-s)/2\). Hence \(D\le2r/(s+2)+s\), and the number
of skipped edges is at most \(sD\le2r+s^2\). This step therefore takes
\(O((s+1)^2+r)\) time.
\end{proof}

\begin{proof}[Proof of Lemma~\ref{lem:avoidall}]
We describe the structure for one family \(\mathcal F\), which we call its \emph{disjointness index}
\(\mathcal D_s(\mathcal F)\), and we build it for all families at the same time. A query with \(S\) returns precisely the
members \(B\in\mathcal F\) satisfying \(B\cap S=\emptyset\).

\emph{Preprocessing.}
Set \(b=2(s+1)\). Start with the entire family. In rounds
\(q=p-1,p-2,\ldots,1\), count the remaining sets containing each
\(q\)-subset \(A\). If the count exceeds \(b^{p-q}\), store \(A\) with the
list of \emph{all} these sets. After forming all lists of the round,
remove their union. Store the selected keys of size \(q\) recursively
as a family of distinct \(q\)-sets. Keep the final residual family as
an array. For \(p=1\) there are no rounds. For construction, give each family a tuple identifier. Generate
the constantly many subset records per set, radix-sort by family
and subset, and mark all removed sets by their record numbers.
There are constantly many rounds and recursive subproblems for
fixed \(p\), each with total input size \(O(L)\). Each radix sort handles the
records of all families together, in \(O(n+L)\) time, so the term \(O(n)\) is paid only a
constant number of times and not once per family. When all lists are complete,
we radix-sort the triples consisting of a family identifier,
a set, and a key whose list contains the set. In every list, we then
store one bit with each entry, which tells whether the key of this list is the first
key, in a fixed order, whose list contains the entry.

\emph{Query.}
At the start of round \(q\), each \((q+1)\)-set occurs at most
\(b^{p-q-1}\) times. This follows from the preceding round, or from
distinctness in the first round. Recursively report the selected keys
disjoint from \(S\), and scan their lists. For such a key \(A\), at most
\(s b^{p-q-1}\) entries meet \(S\), by counting supersets of
\(A\cup\{z\}\) for \(z\in S\). Thus more than half the list survives.
An entry belongs to at most \(2^p\) lists. When scanning a list, report an entry exactly when it is disjoint from \(S\) and its stored bit marks this list as its first within the family. This takes \(O(1)\) time per entry since \(p\) is fixed and membership in \(S\) takes constant time. A disjoint entry has
all its keys disjoint, so this rule loses none. The sum of
the lengths scanned is at most \(2^{p+1}r\), which also bounds
the number of recursively reported keys. In the final array at
most \(s b^{p-1}\) entries meet \(S\), by the singleton bound. Scanning
it and adding the recursive costs proves the claim by induction.
\end{proof}

\begin{proof}[Proof of Theorem~\ref{thm:twosource}]
\emph{Correctness.} Every copy has exactly one orientation, and the fixed map
from which it is reported. If the orientation has one source, every other
vertex follows an in-neighbor and so lies in its forward list, so the fixed
map is a valid forward map of all \(k\) vertices, and step~1 reports the copy
once. If it has two sources, the fixed map restricted to the core is a
valid forward map, hence a core. The image \(y\) of \(x\) precedes the images of
\(A\), which therefore form a tuple of members of \(N^+(y)\), and the images of
\(P\) differ from \(y\) and are not adjacent to it, so they avoid \(S_y\). Step~3
lists the core once from this tuple and reports the copy. Conversely, every
report of step~3 is a valid core together with a vertex \(y\) that precedes
and is adjacent to the images of \(A\) and is neither equal nor adjacent to
the images of \(P\). Since \(N_H(x)=A\), these vertices induce a copy with
orientation \(\vec H\).

\emph{Time.} If \(m=0\), there are no copies. Otherwise
\(1\le d\le2\alpha-1\). Step~1 enumerates at most
\(\sum_vd^+(v)\,d^{k-2}=d^{k-2}m\) forward maps of all \(k\) vertices, after
\(O(n)\) choices for the image of \(s\), and checks each of them in \(O(k^2)\)
time. Step~2 likewise enumerates at most \(d^{k-3}m\) forward maps of the
core, so there are \(K\le d^{k-3}m\) cores, and their arrays, link graphs, or
disjointness indexes take \(O(n+K)\) time. Recall that we use a disjointness index for \(p\ge3\). It stores a family of \(p\)-element sets, here the family
\(\mathcal F_{A'}\) of the images of \(P\) in the group \(\mathcal K_{\vec H}[A']\) of the core table, so that we can list the sets that avoid \(S_y\) without scanning all the others. For this purpose, if many members of the family
contain the same smaller set, they are grouped into lists, each with such a smaller set as its key. If the key contains a vertex of \(S_y\), then a query skips the entire list. This generalizes the lists of the heavy vertices in a link graph.
We build the disjointness indexes of all groups together, by applying
Lemma~\ref{lem:avoidall} once to all families \(\mathcal F_{A'}\). Step~3 has at most
\(j!\,\Pi_j\le d^{j-1}m\) tuples by~\eqref{eq:pij}. Each of them costs \(O(d)\)
for marking and unmarking, plus \(O(d^p)\) for finding the cores that
avoid \(S_y\), by a scan for \(p=1\) and by Lemmas~\ref{lem:avoidset}
and~\ref{lem:avoidall} for \(p\ge2\), plus the number of listed cores. Since
\(p\ge1\) and \(j-1+p=k-2\), this is \(O(d^{k-2}m)\) plus the number of listed
cores, in total. A listed core that fails the nonadjacency test has an image \(y'\) of
a vertex of \(P\) that is adjacent to \(y\). Since \(y'\notin N^+(y)\), the edge
is directed from \(y'\) to \(y\), so \(y\in N^+(y')\). The core, the vertex of
\(P\), and the position of \(y\) in \(N^+(y')\) determine the listed core, so at
most \(pdK=O(d^{k-2}m)\) listed cores fail this test. The rest give valid maps, at most \(k!\) per
copy before the canonicality test. Batch adjacency tests on maps and
on listed cores separately by the radix-sort procedure of
Theorem~\ref{thm:multipartite}. Avoidance itself uses direct marks for
\(S_y\), so these tests may be deferred. For the link graphs, radix-sort
incidences by group and vertex to assign local indices, and combine
equal unordered edges before applying Lemma~\ref{lem:avoidset}. Summing over the orientations gives the bound.

\emph{Space.} The cores and the structures built on them take \(O(n+K)\) words. The tuples of
step~3 take \(O(d^{j-1}m)\) words, and \(j\le k-2\) because \(p\ge1\). The adjacency tests use buffers of
\(O(n+m)\) trials. Together this is \(O(n+d^{k-3}m)\) words. Each copy is reported from only one map, which
we recognize when we test it, so we do not need to store the copies.
\end{proof}

\subsection{\texorpdfstring{Examples and earlier work}{Examples and earlier work}}\label{sec:p4}

\begin{figure}[htbp]
\centering
\begin{tikzpicture}[x=1cm,y=1cm,
 cv/.style={circle,draw=black,fill=white,inner sep=0pt,minimum size=4.6mm,font=\footnotesize},
 core/.style={cv,fill=rangeorange!25,draw=rangeorange!80!black},
 src/.style={cv,line width=1.1pt},
 arc/.style={-{Stealth[length=1.8mm]},line width=.7pt,shorten >=.5pt,shorten <=.5pt}]
\foreach \dx/\tag in {0/(a),3.6/(b),7.2/(c)}{
 \node[font=\small] at (\dx,-1.45) {\tag};
}
% positions on a regular pentagon: a top, then b, c, d, e counterclockwise
\def\pent#1#2{%
 \coordinate (a#1) at ($(#2,0)+(90:1)$);
 \coordinate (b#1) at ($(#2,0)+(162:1)$);
 \coordinate (c#1) at ($(#2,0)+(234:1)$);
 \coordinate (d#1) at ($(#2,0)+(306:1)$);
 \coordinate (e#1) at ($(#2,0)+(18:1)$);}
\pent{P}{0}\pent{Q}{3.6}\pent{R}{7.2}
% (a) one source, sink adjacent to it
\node[src] (A1) at (aP) {$a$}; \node[cv] (B1) at (bP) {$b$}; \node[cv] (C1) at (cP) {$c$};
\node[cv] (D1) at (dP) {$d$}; \node[cv] (E1) at (eP) {$e$};
\draw[arc] (A1)--(B1); \draw[arc] (B1)--(C1); \draw[arc] (C1)--(D1); \draw[arc] (D1)--(E1); \draw[arc] (A1)--(E1);
% (b) one source, sink opposite
\node[src] (A2) at (aQ) {$a$}; \node[cv] (B2) at (bQ) {$b$}; \node[cv] (C2) at (cQ) {$c$};
\node[cv] (D2) at (dQ) {$d$}; \node[cv] (E2) at (eQ) {$e$};
\draw[arc] (A2)--(B2); \draw[arc] (B2)--(C2); \draw[arc] (C2)--(D2); \draw[arc] (E2)--(D2); \draw[arc] (A2)--(E2);
% (c) two sources a and d; the core {a,b,c,e} is shaded
\node[core,line width=1.1pt] (A3) at (aR) {$a$}; \node[core] (B3) at (bR) {$b$}; \node[core] (C3) at (cR) {$c$};
\node[src] (D3) at (dR) {$d$}; \node[core] (E3) at (eR) {$e$};
\draw[arc] (A3)--(B3); \draw[arc] (B3)--(C3); \draw[arc] (D3)--(C3); \draw[arc] (D3)--(E3); \draw[arc] (A3)--(E3);
\end{tikzpicture}
\caption{The three orientations of an induced five-cycle by a degeneracy order, up to symmetry, with sources drawn bold. In (a) and (b) the source \(a\) reaches every vertex, and the copy is found from \(a\) by following forward lists. In (c) the source \(a\) reaches the shaded core \(eabc\), an induced path, and the second source \(d\) has the two ends \(c,e\) of the core in its forward list and must avoid \(a\) and \(b\).}
\label{fig:c5}
\end{figure}
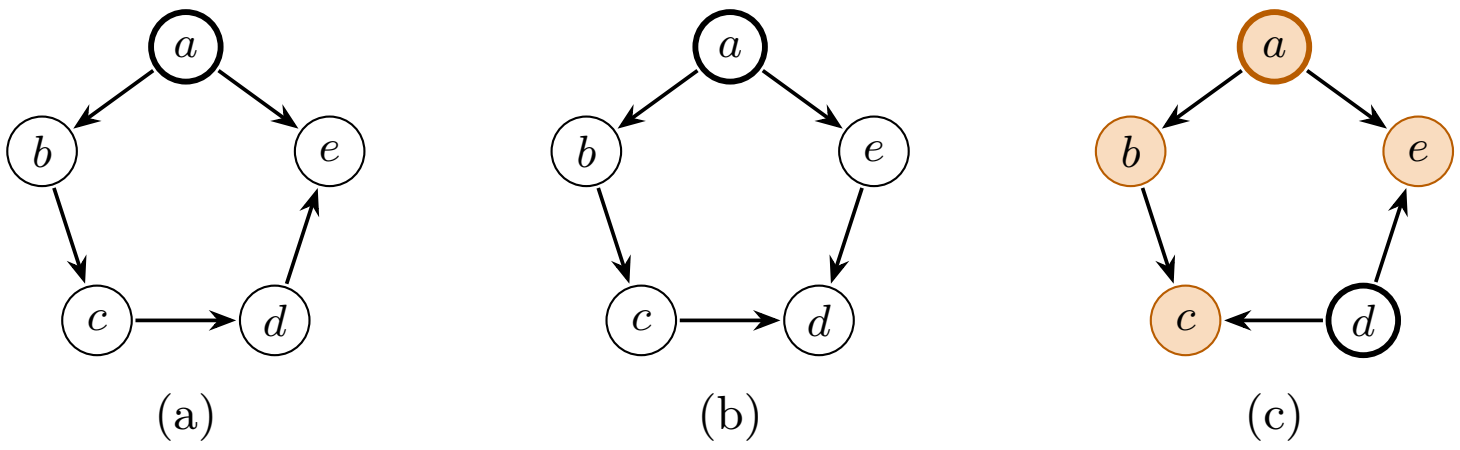

\bfparagraph{The five-cycle.}
Up to symmetry, a degeneracy order orients an induced five-cycle in three
ways (Figure~\ref{fig:c5}). With one source, the two directed paths from the
source to the sink have lengths one and four, or two and three, and step~1
finds the copy among at most \(d^3m\) forward maps. Two sources cannot be
adjacent, so with two sources the five edges form four directed paths that
alternate between the sources and the two sinks. Exactly one of these paths
has length two, say \(a\to b\to c\), and the orientation is \(a\to b\to
c\leftarrow d\to e\leftarrow a\). The source \(a\) reaches \(a\), \(b\), \(c\), and
\(e\), so the core is the induced path \(eabc\), with \(a\) before \(b\) and \(e\),
and \(b\) before \(c\). There are at most \(d^2m\) such cores. The second source
\(d\) is adjacent to the two ends \(c\) and \(e\) of the core and must avoid \(a\)
and \(b\), so \(p=2\), and step~3 makes at most \(2\Pi_2\le dm\) requests, each
answered by Lemma~\ref{lem:avoidset} in \(O(d^2)\) time plus its output. By
Theorem~\ref{thm:twosource}, the induced five-cycles are listed in
\(O(n+\alpha^3m+t)\) time.

\bfparagraph{Paths, paws, and cliques with one more vertex.}
For \(P_4\), the cores of the orientations with two sources are the induced
three-vertex paths whose center is not their last vertex, at most \(3dm/2\) of
them; the others, whose center is last, can number \(\Theta(m^2)\) at bounded
arboricity, as in \(K_{2,r}\), but are never needed. For the paw and for
\(K_q\) together with a vertex adjacent to \(j\) of its vertices, the cores are
the triangles and the \(q\)-cliques, and the second source is the extra
vertex when it precedes all of its neighbors and the first vertex of the
clique is not one of them. If both of these sources reach all other vertices that are not sources, we choose the first vertex of the clique as the first source~\(s\). With the complements described in
Section~\ref{sec:sources}, Theorem~\ref{thm:twosource} gives the following
bounds.

\begin{corollary}\label{cor:twosource}
The induced copies of \(P_4\) and of the paw can be listed in
\(O(n+\alpha^2m+t)\) time, and those of the five-cycle and of graphlets~19, 21,
23, 24, 25, and~26 in \(O(n+\alpha^3m+t)\) time. For \(q\ge3\) and \(1\le j\le q-2\), the
induced copies of \(K_q\) together with a vertex adjacent to exactly \(j\) of
its vertices can be listed in \(O(n+\alpha^{q-1}m+t)\) time.
\end{corollary}

\bfparagraph{The other graphlets with at most five vertices.}
Eight graphlets of Figure~\ref{fig:graphlets} are neither complete
multipartite nor single-core: graphlets~9, 10, 12, 13, 14, 16, 17, and~18.
Graphlets~13 and~18 have no three pairwise nonadjacent vertices, but each
has an orientation in which neither of its two sources reaches every vertex
that is not a source. The other six have
an orientation with three sources. Appendix~\ref{sec:allfive} handles all eight. It groups pairs of directed
triples by their shared sink and bounds conflicts between sources by
counting directed edges with prescribed later neighbors.
For graphlets~13 and~18, Section~\ref{sec:indtwo} gives another
algorithm. It allows each source to miss arbitrarily many
vertices reached by the other source, extending the bound
to every connected graphlet of independence number at most two.
The algorithm of Section~\ref{sec:six} covers all eight as well.
For the six-cycle, which also has an orientation with three sources,
no search of our kind exists under the triangle detection conjecture
(Theorem~\ref{prop:c6}).

\bfparagraph{Earlier work.}
To our knowledge, no earlier bound for listing the induced copies of \(P_4\),
of the paw, or of the five-cycle depends on the arboricity and the output.
Ho\`ang et al.\ list the induced paths with \(k\ge4\) vertices in
\(O(n^{k-1}+p_k+k\,c_k)\) time, where \(p_k\) and \(c_k\) are the numbers of
induced paths and of chordless cycles with \(k\) vertices~\cite{HoangKSS13}.
For \(P_4\), their algorithm pairs, for every edge, a neighbor of one end that
is not adjacent to the other end with such a neighbor of the other end, and
every adjacent pair closes an induced four-cycle. On \(K_{2,r}\), it
therefore takes \(\Theta(m^2)\) time and finds no copy. In \(c\)-closed graphs,
in which any two vertices with at least \(c\) common neighbors are adjacent,
Koana and Nichterlein enumerate the induced copies of \(P_4\) and of the paw
in \(O(cnm)\) time~\cite{KoanaN21}. Their parameter is unrelated to
degeneracy, and their bound does not depend on the output. For every fixed
pattern, Zechner and Lingas list the induced copies output-sensitively with
fast matrix multiplication, with bounds in terms of \(n\)~\cite{ZechnerL14}.
For these small patterns, faster algorithms are known for counting and for detection. At small arboricity, Ortmann and Brandes
compute a four-vertex census in \(O(n+\alpha^2m)\) time. Their
\(O(\alpha m)\) bound for the cycle-counting step excludes the
four-clique computation required by the equations for induced counts~\cite{OrtmannB17}, and Bera,
Pashanasangi, and Seshadhri count the copies of every pattern with five
vertices, including the five-cycle, in linear expected time at bounded
degeneracy~\cite{BeraPashanasangiSeshadhri20}. (They count subgraphs that need not be induced. The induced counts follow from these counts by solving a linear system.) An induced \(P_4\) can be found in linear
time~\cite{CorneilPS85}, and a paw in \(O(n^\omega)\)
time~\cite{WilliamsWWY15}. Systems for graphlet enumeration list all induced
four-vertex graphlets together, with \(O(m^2)\) work or with bounds in terms
of the maximum degree~\cite{LiuSST21}.

\section{\texorpdfstring{Direct searches for five vertices}{Direct searches for five vertices}}\label{sec:allfive}
Eight graphlets in Figure~\ref{fig:graphlets} are neither complete multipartite nor single-core: 9, 10, 12, 13, 14,
16, 17, and~18. The algorithm of Section~\ref{sec:six} also covers them. The
searches in this section are more direct, and they use neither tuple splitting
nor exclusion trees. We use the single-core algorithm on
\emph{individual orientations} and give two more searches for the
orientations it misses. Throughout this section, \(d\) is the degeneracy of the host graph, so every forward list
has at most \(d\) members. We assume \(m>0\), so \(d\le2\alpha-1\) and every \(O(d^3m)\) bound is also an \(O(\alpha^3m)\) bound.

\begin{theorem}\label{thm:allfive}
For every fixed connected five-vertex graph \(H\), we can list all \(t\) induced
copies exactly once in deterministic \(O(n+\alpha^3m+t)\) time.
\end{theorem}
\begin{proof}
If \(H\) is complete multipartite, we use the algorithm of Theorem~\ref{thm:multipartite}. Otherwise, we proceed as follows.

\emph{Overview.} We compute a degeneracy order of the host graph and direct every edge from its earlier to its later endpoint. This also directs the edges of every copy
of \(H\), and they form an acyclic orientation of~\(H\). There are at most \(5!\) such orientations, which is a constant. We go through them one at a time, taking only one of several isomorphic orientations.
For each orientation \(\vec H\), we list the copies that have this orientation.

A \emph{trial} assigns a host vertex, its image, to each of the five vertices of \(\vec H\), and it tests whether the images form a copy. The images must be distinct, and two images must be
joined by an arc exactly when the corresponding vertices of \(\vec H\) are, in the same direction. To keep the notation simple, we use the same letter for a vertex of \(\vec H\) and for its image.
A trial needs only a constant number of adjacency tests. We collect the trials in batches of \(n+m\) trials and answer the adjacency tests of each batch together by radix sorting, as in the proof of Theorem~\ref{thm:multipartite}.
So \(T\) trials take \(O(n+m+T)\) time. If \(\vec H\) has symmetries, then the same copy can pass several trials with different assignments, but at most \(5!\) of them. We report it only
for the lexicographically first of these assignments, so we report it once.

It remains to show, for every orientation \(\vec H\), how to find \(O(d^3m+t)\) trials that include all copies with this orientation and that never try the same assignment twice. Finding them must take only \(O(n+d^3m+t)\) time.

\emph{The cases.} Let \(s\) be a source of \(\vec H\) whose reach set \(R_s\) is as large as possible. Recall that \(R_s\) contains \(s\) and all vertices that \(s\) reaches along directed paths.
We distinguish four cases by the size of~\(R_s\).
\begin{itemize}
\item \textbf{Case 1: \(|R_s|=5\).} The source \(s\) reaches every vertex, so we find all copies from the image of \(s\) by following forward lists, as in step~1 of the single-core search in Section~\ref{sec:twosourcealg}.
There are at most \(d^3m\) forward maps, and each of them gives one trial.
\item \textbf{Case 2: \(|R_s|=4\).} Let \(x\) be the vertex that \(s\) does not reach. No arc enters \(x\), because the tail of this arc would lie in \(R_s\), and then \(s\) would also reach~\(x\).
So \(x\) is a second source, and \(s\) reaches every other vertex. This is exactly the situation of the single-core search, so we run \(\mathsf{Core}(G,\vec H)\), which takes \(O(n+d^3m+t)\) time by the proof of Theorem~\ref{thm:twosource}.
(In a single-core graphlet, \emph{every} orientation has this property. But the search treats each orientation separately, and it needs the property only for the orientation at hand.)
\item \textbf{Case 3: \(|R_s|\le2\).} No vertex is the tail of two arcs, and no directed path has two arcs, because otherwise some source would reach at least three vertices. Since \(H\) is connected,
this means that all arcs have the same head. So \(H\) is a star. A star is complete multipartite, so we have already handled it.
\item \textbf{Case 4: \(|R_s|=3\).} This is the main case. A single source would reach all five vertices, so there are at least two sources. If there were four sources, then all of them would point to the only other vertex, because sources
are never adjacent to each other, and every source would reach only two vertices. So there are two or three sources. We treat two sources in \textbf{Case~4a} and three sources in \textbf{Case~4b} below. Figure~\ref{fig:fivecases} shows both cases.
\end{itemize}

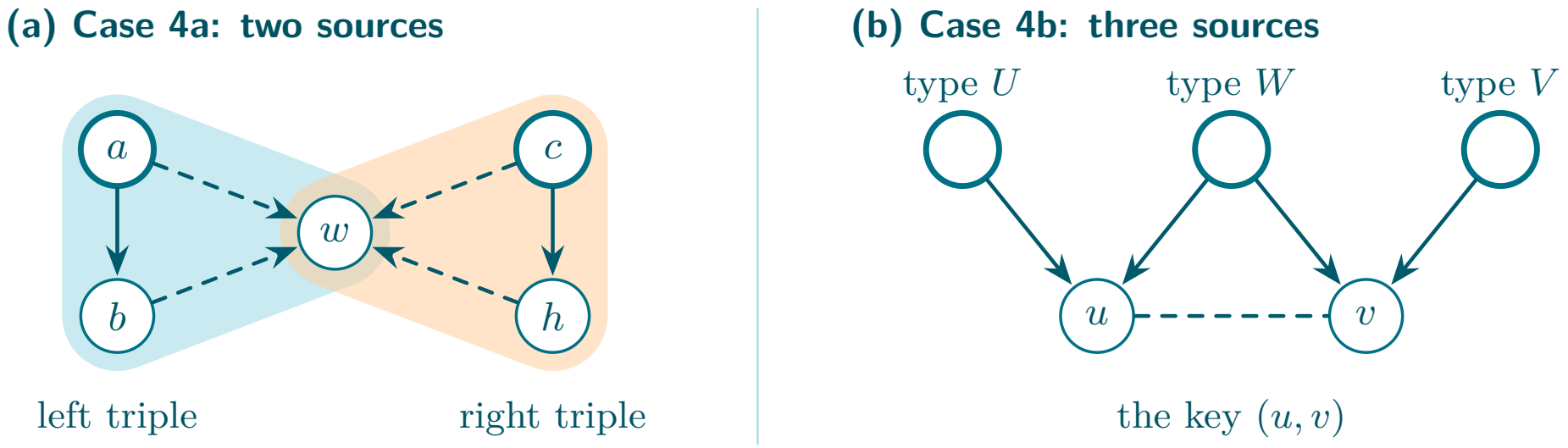
\begin{figure}[htbp]
\centering
\begin{tikzpicture}[gdiagram,opt/.style={garc,dashed}]
  % (a) two sources
  \node[gtitle,anchor=west] at (-1.0,2.55) {(a) Case 4a: two sources};
  \coordinate (ca) at (0,1.6); \coordinate (cb) at (0,.3); \coordinate (cw) at (1.7,.95);
  \coordinate (cc) at (3.4,1.6); \coordinate (ch) at (3.4,.3);
  \begin{scope}[transparency group,opacity=.55]
    \path[fill=resultcyan!38,draw=resultcyan!38,line width=8.6mm,line join=round] (ca)--(cb)--(cw)--cycle;
  \end{scope}
  \begin{scope}[transparency group,opacity=.55]
    \path[fill=orange!38,draw=orange!38,line width=8.6mm,line join=round] (cc)--(ch)--(cw)--cycle;
  \end{scope}
  \node[gvertex,line width=1.3pt] (a) at (ca) {\(a\)}; \node[gvertex] (b) at (cb) {\(b\)}; \node[gvertex] (w) at (cw) {\(w\)};
  \node[gvertex,line width=1.3pt] (c) at (cc) {\(c\)}; \node[gvertex] (h) at (ch) {\(h\)};
  \draw[garc] (a)--(b); \draw[garc] (c)--(h);
  \foreach \s in {a,b,c,h}{\draw[opt] (\s)--(w);}
  \node at (0,-.5) {left triple}; \node at (3.4,-.5) {right triple};
  \draw[resultcyan!38] (5.0,-.7)--(5.0,2.7);
  % (b) three sources
  \begin{scope}[shift={(6.6,0)}]
  \node[gtitle,anchor=west] at (-1.0,2.55) {(b) Case 4b: three sources};
  \node[gvertex,line width=1.3pt] (xu) at (0,1.6) {}; \node[gvertex,line width=1.3pt] (xw) at (2.1,1.6) {}; \node[gvertex,line width=1.3pt] (xv) at (4.2,1.6) {};
  \node[gvertex] (u) at (1.05,.3) {\(u\)}; \node[gvertex] (v) at (3.15,.3) {\(v\)};
  \draw[garc] (xu)--(u); \draw[garc] (xw)--(u); \draw[garc] (xw)--(v); \draw[garc] (xv)--(v);
  \draw[draw=resultcyan!58!black,line width=.85pt,dashed] (u)--(v);
  \node at (0,2.1) {type \(U\)}; \node at (2.1,2.1) {type \(W\)}; \node at (4.2,2.1) {type \(V\)};
  \node at (2.1,-.5) {the key \((u,v)\)};
  \end{scope}
\end{tikzpicture}
\caption{The two main cases for five vertices. The sources have bold circles. (a)~The two sources \(a\) and \(c\) reach three vertices each, and they share only~\(w\). At least one of the two dashed arcs on each side is present.
(b)~Each of the three sources points to \(u\), to \(v\), or to both, and this determines its type. The picture shows one source of each type, but several sources can have the same type. The vertices \(u\) and \(v\) may be adjacent.}\label{fig:fivecases}
\end{figure}

\emph{The plan for Case~4.} We say that two host vertices \emph{conflict} if they are equal or adjacent. In both subcases, we put copies together from parts that must not conflict with each other.
If the parts of a trial have no conflict, then the trial finds a copy, so the copies pay for all trials of this kind. It remains to bound the number of trials that have a conflict between their parts, and we do this in two ways. In some cases, we count
the conflicting pairs directly and find that there are only \(O(d^3m)\) of them. For long lists, there can be many more of them. But then we show that a constant fraction of all combinations have no conflict, so the copies pay for all combinations. In this way, we get \(O(d^3m+t)\) trials in total.

\emph{Filtering a list without copying it.} In both subcases, we use arrays of candidate vertices from which we want to exclude some entries. We call the entries that we want to exclude \emph{forbidden}, and we call the other entries the \emph{exact survivors}.
We cannot always write out the exact survivors, because we may have to exclude just a few entries from the same long array again and again. Instead, we use the following \emph{filtering rule}.
Suppose that we know the forbidden entries, and let \(F\) be their number. An entry that is forbidden for several reasons counts only once. We use marks to recognize such repetitions.
\begin{itemize}
\item If at least half of the array is forbidden, we copy the exact survivors to a new array and use the new array. The old array has at most \(2F\) entries, so this takes \(O(F)\) time.
\item Otherwise, we use the old array as it is. It has fewer than twice as many entries as there are exact survivors.
\end{itemize}
In both cases, we spend only \(O(1+F)\) time, and the array that we use has at most twice as many entries as there are exact survivors. An old array still contains its forbidden entries, but this does no harm, because a trial with such an entry fails.

\par\medskip\noindent\textbf{Case 4a: two sources, each reaching three vertices.}\enspace
\emph{Structure.} Let \(a\) and \(c\) be the two sources. Together they reach all five vertices, and each of them reaches at most three. If their reach sets were disjoint, then \(H\) would not be connected, because the head of an edge between the two sets would lie in both.
So both sources reach exactly three vertices, and they share exactly one of them, which we call~\(w\). Let \(\{a,b,w\}\) and \(\{c,h,w\}\) be the two reach sets (Figure~\ref{fig:fivecases}(a)). This case occurs for
graphlets~9 (the path), 13, and~18 (the bowtie). We use three facts about this orientation.
\begin{itemize}
\item The vertex \(w\) is a sink, because both sources would also reach the head of any arc that leaves~\(w\).
\item The orientation contains the arcs \(a\to b\) and \(c\to h\), because \(a\) reaches \(b\) and \(c\) reaches \(h\), but not through the sink~\(w\).
\item No edge joins \(a\) or \(b\) to \(c\) or~\(h\), because both sources would reach its head.
\end{itemize}
So a copy consists of a \emph{left triple} \((a,b,w)\) and a \emph{right triple} \((c,h,w)\) with the same vertex \(w\), such that neither \(a\) nor \(b\) conflicts with \(c\) or~\(h\).

\emph{Listing the triples.} There are at most \(dm\) left triples. We choose the arc \(a\to b\) in \(m\) ways, and then we choose \(w\) from the forward list of \(a\) or \(b\), whichever points to \(w\) in~\(\vec H\).
We keep a triple only if its three vertices have the arcs that \(\vec H\) requires and no others. We list the right triples in the same way. We cannot afford to try all pairs of a left and a right triple with the same \(w\), since too many of them can have a conflict.

\emph{Grouping by heads.} For every \(w\) and \(b\), let \(L_b\) be the list of all vertices \(a\) such that \((a,b,w)\) is a left triple. For every \(w\) and \(h\), let \(R_h\) be the list of all \(c\) such that \((c,h,w)\) is a right triple.
Now fix \(w\) and the two heads \(b\) and \(h\). We have to find the pairs of an entry \(a\) of \(L_b\) and an entry \(c\) of \(R_h\) without a conflict. Since \(b\) and \(h\) are fixed, we can recognize some conflicts by looking at only one of these entries.
\begin{itemize}
\item We forbid the entry \(a\) if \(h\) is equal to \(a\) or \(b\), or if there is an arc from \(a\) or \(b\) to~\(h\). In other words, we forbid \(a\) if \(h\in\{a,b\}\cup N^+(a)\cup N^+(b)\).
\item We forbid the entry \(c\) if \(b\in\{c,h\}\cup N^+(c)\cup N^+(h)\).
\end{itemize}
For every left triple \((a,b,w)\), there are at most \(2d+2\) heads \(h\) for which \(a\) is forbidden, so there are only \(O(d^2m)\) forbidden entries in total, over all \(w\), \(b\), and~\(h\). The same holds for the right triples. We generate a record for each of
them and radix sort the records by \((w,b,h)\). Then we go through all \(w\), \(b\), and \(h\) for which \(L_b\) and \(R_h\) are not empty, apply the filtering rule to both lists if they have forbidden entries, and try all pairs of entries from the two resulting arrays.
We visit these combinations in sorted order. The triples are sorted by \((w,b)\) and by \((w,h)\), so for every \(w\) we can go through its nonempty lists \(L_b\) and, for each of them, through its nonempty lists \(R_h\). At the same time, we read the sorted records, so we find the forbidden entries of a
combination without a search. If one of the two resulting arrays is empty, then we go on after constant time.

\emph{Counting the trials.} Both arrays have at most twice as many entries as exact survivors. So the number of trials is at most four times the number of pairs \((a,c)\) of exact survivors, summed over all \(w\), \(b\), and~\(h\).
Every such pair without a conflict gives a copy, so there are \(O(t)\) of these pairs. It remains to count the pairs of exact survivors that still have a conflict. Which conflicts can remain?
\begin{itemize}
\item No equality remains. We have excluded all equalities that involve \(b\) or~\(h\). If \(a=c\), then the arc \(c\to h\) is an arc from \(a\) to \(h\), so \(a\) is forbidden.
\item No arc into \(b\) or \(h\) from the other side remains, because we have excluded all of them.
\item So only arcs into \(a\) or \(c\) remain, namely \(a\to c\), \(b\to c\), \(c\to a\), and \(h\to a\).
\end{itemize}
We first count the pairs with an arc into~\(c\). There are at most \(dm\) choices for the left triple \((a,b,w)\). Then \(c\) lies in \(N^+(a)\cup N^+(b)\), so there are at most \(2d\) choices for \(c\), and finally there are at most \(d\) choices for \(h\in N^+(c)\).
So there are at most \(2d^3m\) such pairs, and by symmetry, there are at most \(2d^3m\) pairs with an arc into~\(a\). Altogether, we make \(O(d^3m+t)\) trials.

\emph{Time.} Generating and sorting the records and filtering the lists takes \(O(n+d^2m)\) time. We also spend constant time for every combination of \(w\), \(b\), and \(h\) with nonempty lists. If such a combination has no forbidden entries, then it leads to at least one trial, and at most \(O(d^2m)\)
combinations have forbidden entries. So Case~4a takes \(O(n+d^3m+t)\) time.

\par\medskip\noindent\pdfbookmark[4]{Three sources on five vertices}{par:threesources}\textbf{Case 4b: three sources.}\label{par:threesources}\enspace
\emph{Structure.} Let \(u\) and \(v\) be the two vertices that are not sources. Sources are never adjacent to each other, so every source points to \(u\), to \(v\), or to both (Figure~\ref{fig:fivecases}(b)). We say that a source has type \(U\) if it points only to \(u\), type \(V\) if it points
only to \(v\), and type \(W\) if it points to both. This case occurs for graphlets~9, 10, 12, 14, 16, and~17.

We first choose the images of \(u\) and \(v\), and we call the ordered pair \((u,v)\) a \emph{key}. For a fixed key, the image of every source must come from the list for its type. These lists are
\[
 \begin{aligned}
 U&=\{x: x\to u,\ \text{and } x \text{ does not conflict with } v\}=C^-(\{u\})\setminus (N(v)\cup\{v\}),\\
 V&=\{x: x\to v,\ \text{and } x \text{ does not conflict with } u\}=C^-(\{v\})\setminus (N(u)\cup\{u\}),\\
 W&=\{x: x\to u\text{ and }x\to v\}=C^-(\{u,v\}).
 \end{aligned}
\]
We call the lists for the types of the three sources the \emph{required lists}. If two sources have the same type, then the same list is required twice. A copy consists of a key whose two vertices are joined as in \(\vec H\), and one entry from the required list of each source, such that these three
entries do not conflict with each other.

\emph{Finding the keys.} We need only the keys for which no required list is empty. For each of them, let \(X\) be a smallest required list. We show that there are at most \(dm\) keys, and that
\begin{equation}\label{eq:smallestlist}
 \sum_{\text{keys }(u,v)}|X|\ \le\ dm .
\end{equation}
\begin{itemize}
\item \emph{Some source has type \(W\).} Then \(W\) is required, so \(|X|\le|W|\). An entry \(x\) of \(W\) has arcs to both \(u\) and \(v\). We can choose the arc \(x\to u\) in \(m\) ways and then \(v\in N^+(x)\) in at most \(d\) ways.
So the lists \(W\) of all keys together have at most \(dm\) entries. We list all these triples \((x,u,v)\) and sort them by \((u,v)\) to get the keys and their lists~\(W\).
\item \emph{No source has type \(W\).} Then \(u\) and \(v\) are adjacent, because otherwise \(H\) would not be connected. We name them such that \(u\to v\). So there are at most \(m\) keys. Since \(u\) is not a source, some source points to \(u\). Hence \(U\) is required, and \(|X|\le|U|\).
Every entry \(x\) of \(U\) gives a directed path \(x\to u\to v\). We can choose the arc \(x\to u\) in \(m\) ways and then \(v\in N^+(u)\) in at most \(d\) ways, so there are at most \(dm\) such paths.
\end{itemize}
In both cases, we first list candidates for the keys and then keep only those whose two vertices are joined as in~\(\vec H\). We ask the adjacency requests for all candidates in one batch and answer them by radix sorting, as in the proof of Theorem~\ref{thm:multipartite}.

\emph{Representing the lists \(U\) and \(V\).} We cannot write out \(U\) for every key, because the same vertex \(u\) can occur in many keys. Instead, we store the array \(C^-(\{u\})\) of all earlier neighbors of \(u\) once, and we forbid the entries that conflict with~\(v\). These are \(v\) itself, the entries that point to \(v\), which
are the members of \(W\), and the entries that \(v\) points to, which lie in \(N^+(v)\). So at most \(1+|W|+d\) entries are forbidden for each key, and \(O(d^2m)\) for all keys together. We can find all of them in \(O(n+d^2m)\) time. We treat \(V\) in the same way. In particular, we know the
sizes of all required lists.

\emph{Two facts about conflicts.} Let \(B=12(d+1)\). We call a list \emph{long} if it has more than \(B\) entries, and \emph{short} otherwise.
\begin{itemize}
\item \emph{Fact 1. For two long lists, which may be the same, fewer than \(1/6\) of the pairs with one entry from each list conflict.} To see this, let \(g\) and \(g'\) be the lengths of the lists. If two entries are adjacent, we charge the pair to the tail of the arc between them. Every entry is the tail of at most \(d\) arcs, so at most
\(d(g+g')\) pairs are adjacent. At most \(\min\{g,g'\}\) pairs are equal. Since \(g,g'>B\), the fraction of the \(gg'\) pairs that conflict is less than \((2d+1)/B<1/6\).
\item \emph{Fact 2. Over all keys together, there are only \(O(d^2m)\) conflicts between entries of lists of different types.} Two lists of different types have no entry in common, so the conflict is an arc \(z\to z'\). Since the types are different, at least one of \(z\) and \(z'\) points to \(u\), and at least one of them points to~\(v\).
We can choose the arc \(z\to z'\) in \(m\) ways, and then we choose \(u\) and \(v\) from \(N^+(z)\cup N^+(z')\) in at most \((2d)^2\) ways. In this way, we can also list all these conflicts in \(O(n+d^2m)\) time. We radix sort the candidates \((z,z',u,v)\) by \((u,v)\) and merge them with the sorted keys, discarding candidates with no matching key. For the remaining candidates, we use the vertex order and one batch of adjacency tests to determine which lists contain \(z\) and \(z'\). We keep only conflicts between different types and radix sort them by key, type, and entry.
\end{itemize}
Fact~2 does not hold for two entries of the same list, but Fact~1 will be enough for them.

\emph{The trials for one key.} We distinguish whether the smallest required list \(X\) is long or short.
\begin{itemize}
\item \emph{\(X\) is long.} Then all three required lists are long. By Fact~1, applied to each of the three pairs of sources, more than half of all combinations of three entries, one from each required list, have no conflict. Every such combination gives a copy. We apply the filtering rule to the three lists and try all combinations
of entries from the resulting arrays. Each array has at most twice as many entries as its list. So the number of trials is at most \(8\cdot2=16\) times the number of trials that find a copy, which is \(O(t)\) for all keys together.
\item \emph{\(X\) is short.} We write out \(X\) and choose one source for which \(X\) is the required list. We fix every entry \(x\) of \(X\) in turn as the image of this source. For the other two sources, we take their required lists and also forbid all entries that conflict with~\(x\). Let \(Y\) and \(Z\) be the lists of exact survivors. We apply the filtering rule and try all pairs of entries
from the two resulting arrays, which gives at most \(4\,|Y|\,|Z|\) trials. A pair in \(Y\times Z\) without a conflict gives a copy, so there are \(O(t)\) such pairs in total. We count the pairs with a conflict as follows.
 \begin{itemize}
 \item \emph{The other two sources have different types.} By Fact~2, there are only \(O(d^2m)\) conflicts over all keys. Each of them can occur for every \(x\) in the short list \(X\), which means at most \(B=O(d)\) times. So there are \(O(d^3m)\) pairs with a conflict.
 \item \emph{The other two sources have the same type.} Then \(Y=Z\). If \(Y\) is long, then by Fact~1 fewer than \(1/6\) of the pairs conflict, so the pairs without a conflict pay for them. If \(Y\) is short, then there are at most \(B^2=O(d^2)\) pairs. By~\eqref{eq:smallestlist}, there are at most \(dm\) choices
 for the key and~\(x\), so this gives \(O(d^3m)\) pairs in total.
 \end{itemize}
\end{itemize}
Altogether, we make \(O(d^3m+t)\) trials.

\emph{Time.} By the filtering rule, the time for filtering is proportional to the number of forbidden entries. For a long list \(X\), we filter once per key, which takes \(O(d^2m)\) time in total. For a short list \(X\), we first write out \(X\), which takes \(O(d^2m)\) time in total by the filtering rule and~\eqref{eq:smallestlist}. Then we filter once for every entry \(x\) of~\(X\). The entries that conflict with \(u\) or \(v\) are then forbidden
at most \(B\) times each, which gives \(O(Bd^2m)=O(d^3m)\). The entries that conflict with \(x\) and belong to a list of a different type are given by Fact~2, and there are \(O(d^2m)\) of them. If the list has the same type as \(x\), then it is \(X\) itself, and we compare \(x\) with all of its at most \(B\) entries.
By~\eqref{eq:smallestlist}, there are \(O(Bdm)=O(d^2m)\) such comparisons.
We collect their adjacency tests over all keys and answer them in one
batch by radix sorting in \(O(n+d^2m)\) time. Finally, the filtering rule takes constant time even if no entry is forbidden. This is also within the bound, because there are at most \(dm\) keys and, by~\eqref{eq:smallestlist}, at most \(dm\) choices for the key and an entry \(x\) of a short list. So Case~4b takes \(O(n+d^3m+t)\) time.

\emph{Conclusion.} In every case, the trials include all copies with orientation \(\vec H\), and the time is \(O(n+d^3m+t)\). Since \(d\le2\alpha-1\), this is \(O(n+\alpha^3m+t)\).
\end{proof}

\section{\texorpdfstring{Omitted proofs: independence number at most two}{Omitted proofs: independence number at most two}}\label{app:omit-indtwo}
This appendix contains the proofs omitted from Section~\ref{sec:indtwo}. The first proof analyzes tuple splitting, which finds all compatible pairs of tuples in two lists. The second proof uses tuple splitting to join the partial copies of two sources.

\begin{proof}[Proof of Lemma~\ref{lem:tuplegroups}]
\emph{The problem.} We are given a left list \(\mathcal L\) and a right list \(\mathcal R\). Every record in these lists is a tuple of host vertices with an identifier. We want to report all pairs of a left and a right record whose tuples are compatible, which means that they have no vertex in common
and that no edge joins them. Testing every pair would take time proportional to \(LR\), which is too slow if most pairs are incompatible. The idea of tuple splitting is to look for a single vertex that is responsible for many incompatible pairs, and to deal with all of these pairs together.

\emph{The procedure \(\mathsf{Split}(\mathcal L,\mathcal R)\).} Recall that a vertex \(v\) blocks a tuple \(B\) if \(v\) is a member of \(B\) or a later neighbor of a member of \(B\), and that \(F(B)\) is the set of all vertices that block~\(B\). Let \(p\) and \(q\) be the lengths of the left and right tuples, and let \(L\) and \(R\) always
denote the current numbers of records in the two lists.
\begin{enumerate}
\item \emph{Easy cases.} If one of the lists is empty, stop. If \(p=0\) or \(q=0\), then all tuples on one side are empty, so every pair is compatible. Report all pairs and stop.
\item \emph{Splitting.} Repeat the following as long as one of the two conditions holds and both lists are nonempty.
 \begin{itemize}
 \item If some vertex \(v\) of a left tuple blocks more than \(R/(4p)\) of the right tuples, do a \emph{left split} on~\(v\).
 \item If some vertex \(v\) of a right tuple blocks more than \(L/(4q)\) of the left tuples, do a \emph{right split} on~\(v\).
 \end{itemize}
\item \emph{Final test.} When no split is possible, test all pairs that remain, and report the compatible ones.
\end{enumerate}
A left split on \(v\) handles all left tuples that contain \(v\) together. It consists of four steps.
\begin{enumerate}
\item[(a)] Take all left records that contain \(v\) out of the left list, and erase \(v\) from their tuples. Let \(\mathcal L_v^-\) be the list of these shorter tuples, which have length \(p-1\).
\item[(b)] Scan the right list once, and collect the records whose tuples are compatible with the single vertex \(v\). These are the tuples \(B\) with \(v\notin F(B)\) and \(B\cap N^+(v)=\emptyset\). Let \(\mathcal R_{\perp v}\) be the list of these records.
\item[(c)] Call \(\mathsf{Split}(\mathcal L_v^-,\mathcal R_{\perp v})\) recursively.
\item[(d)] Continue with the other left records and with the \emph{entire} right list.
\end{enumerate}
A right split is the same with the two sides exchanged.

\emph{Example.} Figure~\ref{fig:tuplesplit}(d) shows the left split on \(v=3\). The three left tuples \((1,3)\), \((2,3)\), and \((3,4)\) contain \(3\), and erasing \(3\) turns them into \((1)\), \((2)\), and \((4)\). The only right tuple that is compatible with \(3\) is \((6,7)\). So the recursive call gets the lists
\([(1),(2),(4)]\) and \([(6,7)]\). The current call continues with the left tuples \((4,5)\) and \((6,7)\) and with all five right tuples.

\emph{Correctness.} Let \(A\) be a left tuple that contains \(v\), and let \(B\) be a right tuple. Then \(A\) and \(B\) are compatible exactly when \(v\) is compatible with \(B\) and the rest of \(A\) is compatible with~\(B\). Step~(b) checks the first condition, and the recursive call checks the second one.
So the recursive call reports exactly the compatible pairs whose left record contains~\(v\), and all other pairs stay in the current call. Hence every compatible pair is reported exactly once. The recursion ends, because every recursive call makes the tuples on one side shorter.

\emph{Time for the final test.} We show that at least half of the pairs in a final test are compatible, so the reported pairs pay for the test. There are only two ways in which \(A\) and \(B\) can be incompatible. Either a member of \(A\) blocks \(B\), or a member of \(B\) blocks~\(A\). Indeed, a common vertex blocks both tuples, and if an edge joins the
tuples, then the head of this edge blocks the tuple that contains the tail. Since no left split is possible, each of the \(p\) members of \(A\) blocks at most \(R/(4p)\) right tuples, so together they block at most \(R/4\) right tuples. Hence at most \(LR/4\) pairs are incompatible in the first way. By symmetry, at most \(LR/4\) pairs are
incompatible in the second way. So at least \(LR/2\) pairs are compatible.

\emph{Time for the scans.} Every left split scans the entire current right list. We show that these scans are cheap in total. Consider one call of \(\mathsf{Split}\), not counting its recursive calls, and let \(L_0\) and \(R_0\) be the sizes of its lists at the beginning. Let \(v_1,v_2,\ldots\) be the vertices of its left splits,
and let \(R_i\) be the size of the right list at the \(i\)th left split. We claim that
\begin{equation}\label{eq:splitscans}
 \sum_i R_i\ \le\ 4pq(d+1)R_0\ =\ O(dR_0).
\end{equation}
At the \(i\)th left split, \(v_i\) blocks more than \(R_i/(4p)\) of the right tuples. So we can pay for the scan of \(R_i\) records if we charge \(4p\) units of time to each right record that \(v_i\) blocks. How often can the same record be charged? If \(B\) is its tuple, then it is charged only by members of \(F(B)\), and \(F(B)\) has at most \(q(d+1)\)
members. The vertices \(v_1,v_2,\ldots\) are all different, because no left tuple of this call contains \(v_i\) after the split on~\(v_i\). So every right record is charged at most \(q(d+1)\) times, which proves~\eqref{eq:splitscans}. By symmetry, the scans of all right splits take \(O(dL_0)\) time.

\emph{Data structures.} We have to find the vertex for the next split quickly. At the beginning of a call, we compute the set \(F(B)\) for every right tuple~\(B\). For every vertex \(v\) that occurs in a left tuple, we store the list of the right records that \(v\) blocks and their number \(c_{\mathcal R}(v)\). We keep these vertices in an array of buckets,
where bucket \(i\) contains the vertices with \(c_{\mathcal R}(v)=i\). For every such vertex \(v\), we also store the list of the left records that contain \(v\), so a split on \(v\) finds them without a search. When the last left record that contains \(v\) leaves the current call, we remove \(v\) from its bucket. The best candidate for a left split is a vertex in the highest nonempty bucket. We store the same information with the two sides exchanged. Every record occurs in only \(O(d)\) of the stored lists. So when a split removes a record, we can update all lists and numbers in \(O(d)\) time,
if we use doubly linked lists. The numbers never increase during a call, so the highest nonempty bucket only moves down. In total, all these operations take \(O(d(L_0+R_0))\) time.

Before step~(a) of a left split on \(v\), use the stored list to flag the right records blocked by \(v\) and mark the vertices of \(N^+(v)\). Step~(b) collects the unflagged records whose tuples contain no marked vertex. This scan, including setting and clearing the flags and marks, takes \(O(d+R)\) time. We counted the updates for removed records above. Every split removes at least one record, so there are at most \(L_0+R_0\) splits. For the marks, we use arrays that are indexed by the vertices. We initialize these arrays only once for all calls, in \(O(n)\) time, and
after each use, we clear only the entries that we have changed. The arrays that lead from a vertex to its lists, its number, and its bucket are still in use while a recursive call runs. So every recursion depth has its own copy of them, and there are at most \(p+q+1\) depths, which is a constant.

In the final test, we go through the left tuples \(A\) one at a time. We mark all right records that are blocked by a member of \(A\), using the stored lists, and we mark all vertices of \(F(A)\). Then we scan the right list and report every unmarked record that contains no marked vertex. This takes \(O(d+R)\) time for each left tuple and \(O(dL+LR)\) time in total,
and the reported pairs pay for the term~\(LR\).

So one call takes \(O(d(L_0+R_0))\) time, not counting its recursive calls and the time that is proportional to the number of reported pairs.

\emph{Time for the recursion.} We show by induction on \(p+q\) that a call with all of its recursive calls takes \(O(L_0d^q+R_0d^p)\) time, not counting the time that is proportional to the number of reported pairs. If \(p=0\) or \(q=0\), then the call only reports pairs. Otherwise, \(p,q\ge1\), so the time
\(O(d(L_0+R_0))\) for the call itself is within the bound. Let \(\ell_i\) be the number of left records that contain \(v_i\) at the \(i\)th left split. The recursive call for this split gets \(\ell_i\) left records with tuples of length \(p-1\) and at most \(R_i\) right records. By induction, the recursive calls for all left splits take time proportional to
\[
 \sum_i\bigl(\ell_id^q+R_id^{p-1}\bigr)\ \le\ L_0d^q+O(dR_0)\cdot d^{p-1}\ =\ O(L_0d^q+R_0d^p).
\]
Here \(\sum_i\ell_i\le L_0\), because every left record leaves the current call at most once, and we used~\eqref{eq:splitscans} for the second term. The right splits are symmetric. This proves the time bound of the lemma.

\emph{Space.} At any time, at most \(p+q+1\) calls are active, since every recursive call shortens a tuple. Each of them stores \(O(d)\) words per record. So \(\mathsf{Split}\) uses \(O(d(L_0+R_0))\) words besides the arrays for the marks.
\end{proof}

\begin{proof}[Proof of Theorem~\ref{thm:indtwo}]
\emph{Overview.} We follow Idea~3. For each of the two sources, we list the partial copies that this source reaches. We group them by the images of the shared vertices, and we join the partial copies in each group by tuple splitting.

\emph{Orientations.} If \(m=0\), then there are no copies. Otherwise, we compute a degeneracy order and the forward lists in \(O(n+m)\) time. The order directs the edges of every copy of \(H\) and gives an acyclic orientation of~\(H\). There are at most \(k!\) such orientations, which is a constant, and we go through them one at a time, taking only one of several
isomorphic orientations. Let \(\vec H\) be the current one. Its sources are pairwise nonadjacent, and \(H\) has no three pairwise nonadjacent vertices. So \(\vec H\) has at most two sources.

\emph{Listing the maps of one reach set.} Let \(Y\) be the set of roles that one source reaches, and let \(r=|Y|\ge2\). Recall that an induced directed map of \(Y\) gives every role in \(Y\) an image, such that the images are joined by exactly the arcs that \(\vec H\) requires. To list all of these maps, we order the roles in \(Y\) such that the source comes first and every other role has
an in-neighbor that comes before it. We choose the images in this order. There are \(m\) choices for the first arc, and we choose every further image from the forward list of an earlier image, which gives at most \(d\) choices. So there are at most \(d^{r-2}m\) candidates. We test each of them. The adjacency tests are collected in batches and answered by radix sorting, as in the proof of
Theorem~\ref{thm:multipartite}. This takes \(O(n+d^{r-2}m)\) time. If \(\vec H\) has only one source, then this source reaches all \(k\) roles, so we find all copies in this way in \(O(n+d^{k-2}m)\) time.

\emph{Two sources.} Now let \(a\) and \(b\) be the two sources of \(\vec H\), and let \(A\) and \(B\) be their reach sets. Together they contain all roles. Recall that \(S=A\cap B\) contains the shared roles, and that \(P=A\setminus S\) and \(Q=B\setminus S\) contain the private roles of the left and the right side. Let \(s\), \(p\), and \(q\) be the sizes of
\(S\), \(P\), and \(Q\), so \(p+q+s=k\). We have \(p,q\ge1\), because \(a\in P\) and \(b\in Q\). We also have \(s\ge1\), because every edge of \(H\) lies inside \(A\) or inside \(B\), and \(H\) is connected.

We list all induced directed maps \(\phi\) of \(A\), which we call the \emph{left maps}, and all induced directed maps \(\psi\) of \(B\), which we call the \emph{right maps}. When do a left map and a right map together give a copy? Two roles that lie in the same reach set have already been tested. So only two conditions remain.
\begin{itemize}
\item The maps agree on the shared roles, which means that \(\phi(S)=\psi(S)\).
\item The tuples \(\phi(P)\) and \(\psi(Q)\) of the private images are compatible, because \(\vec H\) has no arc between \(P\) and~\(Q\).
\end{itemize}

\emph{Joining the maps.} We take care of the first condition by grouping. The \emph{key} of a map is the tuple \(\kappa\) of the images of the shared roles. We radix sort all maps by their keys. For every key \(\kappa\), let \(\mathcal L_\kappa\) be the list of the tuples \(\phi(P)\) of all left maps with this key, and let \(\mathcal R_\kappa\) be the list of the tuples
\(\psi(Q)\) of all right maps with this key. We store every tuple with an identifier of its map. We take care of the second condition by calling \(\mathsf{Split}(\mathcal L_\kappa,\mathcal R_\kappa)\) for every key that occurs on both sides. For every pair that is reported, we look up the two maps and combine them to a copy.

If \(\vec H\) has symmetries, then we find the same copy with several maps, but with at most \(k!\) of them. We report it only for the lexicographically first of these maps, so we report it once.

\emph{Time.} There are at most \(d^{p+s-2}m\) left maps and at most \(d^{q+s-2}m\) right maps. We add up the bound of Lemma~\ref{lem:tuplegroups} for all keys. Besides the \(O(n)\) time for the initialization and the \(O(t)\) time for the reported pairs, the calls of \(\mathsf{Split}\) take time proportional to
\[
 \sum_\kappa\bigl(|\mathcal L_\kappa|\,d^q+|\mathcal R_\kappa|\,d^p\bigr)\ \le\ d^{p+s-2}m\cdot d^q+d^{q+s-2}m\cdot d^p\ =\ 2d^{k-2}m .
\]
The last step uses \(p+q+s=k\). There are only constantly many orientations, and \(d\le2\alpha-1\), so the total time is \(O(n+\alpha^{k-2}m+t)\).

\emph{Space.} If there is only one source, we test the maps in batches of \(n+m\) maps and do not store them. If there are two sources, then \(p+s\) and \(q+s\) are at most \(k-1\), so there are \(O(d^{k-3}m)\) left and right maps. Since \(\mathsf{Split}\) uses \(O(d)\) words for each record, this gives \(O(n+d^{k-2}m)\) words in total. We can tell from a map alone whether
it is the lexicographically first one for its copy, so we do not need to store the copies.
\end{proof}

\section{\texorpdfstring{Omitted proofs and details: six vertices}{Omitted proofs and details: six vertices}}\label{app:omit-six}
This appendix contains the proofs of Lemma~\ref{lem:sixcover}, which chooses two reach sets, of Theorem~\ref{thm:six}, which lists the graphlets with at most six vertices, and of Theorem~\ref{thm:corepaths} on induced paths.

\begin{figure}[htbp]
\centering
\begin{tikzpicture}[gdiagram]
  \foreach \i/\titletext in {0/{(a) One maximal set},1/{(b) Two maximal sets},2/{(c) Three maximal sets}}{
    \begin{scope}[shift={(\i*4.58,0)}]
      \node[gtitle] at (0,2.36) {\titletext};
      \node[gsource] (c) at (-1.5,.46) {\(c\)};
      \node[gvertex] (u) at (-1.5,1.46) {\(u\)};
      \node[gsource] (a) at (0,1.80) {\(a\)};
      \node[gvertex] (v) at (1.5,1.46) {\(v\)};
      \node[gsource] (b) at (1.5,.46) {\(b\)};
      \node[gvertex] (w) at (0,.12) {\(w\)};
      \foreach \s/\t in {c/u,a/u,a/v,b/v,b/w}{\draw[garc] (\s)--(\t);}
      \ifnum\i=0
        \draw[garc,dashed] (a)--(w);
        \node at (0,-.42) {\(\{u,v,w\}\)};
      \fi
      \ifnum\i=1
        \node at (0,-.42) {\(\{u,v\},\,\{v,w\}\)};
      \fi
      \ifnum\i=2
        \draw[garc,dashed] (c)--(w);
        \node at (0,-.42) {\(\{u,v\},\,\{v,w\},\,\{u,w\}\)};
      \fi
    \end{scope}
  }
  \foreach \x in {2.29,6.87}{\draw[resultcyan!35] (\x,-.55)--(\x,2.45);}
\end{tikzpicture}
\caption{Reach covers of three orientations with the same sources
(shaded). On the path in (b), \(T_c=\{u\}\subset T_a\).
Adding \(a\to w\) gives (a), where \(T_a\) contains both other sets.
Adding \(c\to w\) instead gives (c), the alternating six-cycle.
Lemma~\ref{lem:sixcover} shows why these three cases suffice through
six vertices.}\label{fig:reachcover}
\end{figure}
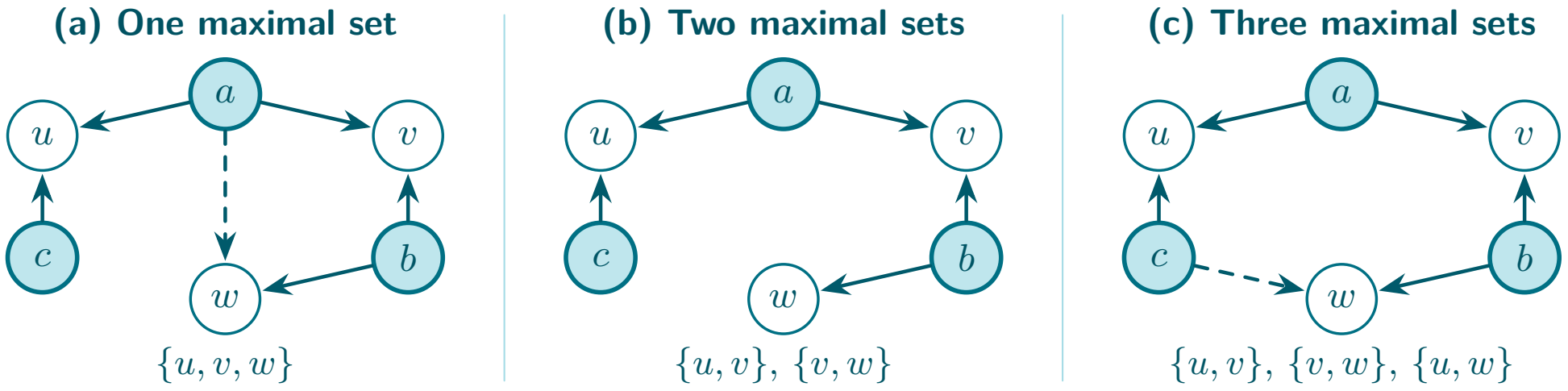

\begin{proof}[Proof of Lemma~\ref{lem:sixcover}]
For every source \(x\), let \(T_x=R_x\setminus\{x\}\) be the set of the non-sources that \(x\) reaches. All neighbors of \(x\) lie in \(T_x\), because all arcs at a source leave it. Every non-source is reached by some source, so the sets \(T_x\) together contain all non-sources.
Figure~\ref{fig:reachcover} shows three examples. We say that two of these sets \emph{overlap} if they have a member in common.

\emph{The sets are connected by overlaps.} We claim that we cannot divide the sources into two nonempty groups such that no set \(T_x\) of the first group overlaps with a set \(T_y\) of the second group. To see this, note that every edge of \(H\) lies inside some reach set \(R_x\), because a source that reaches the tail of an arc also reaches its head.
If there were two such groups, then the reach sets of the first group and those of the second group would have no vertex in common, and no edge would join them. But \(H\) is connected.

\emph{Maximal sets.} We call \(T_x\) \emph{maximal} if it is not a proper subset of another set \(T_y\). If several sources have the same maximal set, we keep only one of these sources. (In Section~\ref{sec:sources}, we called the family of the maximal sets the reach cover.) Every set \(T_x\) is contained in a maximal set, so the maximal sets still contain all non-sources. They are also still connected by overlaps, because two sets that overlap
are contained in two maximal sets that overlap or are the same. We distinguish cases by the number of maximal sets.
\begin{itemize}
\item \emph{One maximal set.} We choose its source as \(a\) and also as \(b\). Every set \(T_x\) is contained in \(T_a\), so all non-sources and all neighbors of the other sources lie in~\(A\). Here \(A=B\), so \(A\cap B\) is not empty.
\end{itemize}
Now suppose that there are at least two maximal sets. Each of them overlaps with another one, and neither of the two contains the other. So every maximal set has at least two members, and there are at least three non-sources. Since \(H\) has at most six vertices, there are at most three sources.
\begin{itemize}
\item \emph{Two maximal sets.} We choose their two sources. If there is a third source \(x\), then \(T_x\) is contained in one of the two maximal sets. We name the two chosen sources such that this is the set \(T_a\). Then all neighbors of \(x\) lie in~\(A\). Since the maximal sets are connected by overlaps, \(T_a\) and \(T_b\) overlap, so \(A\cap B\) is not empty.
\item \emph{Three maximal sets.} Then there are exactly three sources and exactly three non-sources. Every maximal set has at least two members, and none of them has three, because it would contain the other two. So the maximal sets are the three different pairs of non-sources. Suppose that there were an arc \(y\to y'\) between two non-sources.
Then every source that reaches \(y\) also reaches \(y'\), so both pairs that contain \(y\) would also contain \(y'\), which is impossible for two different pairs. So all arcs go from sources to non-sources, and every source points to exactly the two members of its pair. This is the alternating orientation of the six-cycle, which the lemma excludes.\qedhere
\end{itemize}
\end{proof}

\subsection{\texorpdfstring{Joining reach sets and assigning the remaining sources}{Joining reach sets and assigning the remaining sources}}\label{sec:sixjoin}
\begin{proof}[Proof of Theorem~\ref{thm:six}]
\emph{The six-cycle.} The statement about \(C_6\) follows from Theorem~\ref{prop:c6}. An algorithm with the time bound of Theorem~\ref{thm:six} would have the form that Theorem~\ref{prop:c6} excludes, with \(f(\alpha)=O(\alpha^4)\). The host graphs in the proof of Theorem~\ref{prop:c6} arise from another graph by subdividing every edge, so their degeneracy is at most two.

In the rest of the proof, \(H\) is not the six-cycle.

\emph{The setting.} We may assume that \(m>0\). We compute a degeneracy order, the forward lists, and the exclusion trees of Section~\ref{sec:sixindex}, which takes \(O(n+d^{k-2}m)\) time. Then we go through the acyclic orientations of \(H\) one at a time. For the current orientation \(\vec H\), we choose two sources \(a\) and \(b\) by Lemma~\ref{lem:sixcover}.
Their reach sets \(A\) and \(B\) divide the roles into four groups.
\begin{itemize}
\item \(S=A\cap B\) contains the shared roles.
\item \(P=A\setminus B\) contains the private roles of the left side.
\item \(Q=B\setminus A\) contains the private roles of the right side.
\item \(X\) contains the remaining roles. All of them are sources, and all of their neighbors lie in~\(A\).
\end{itemize}
Let \(s\), \(p\), \(q\), and \(r\) be the sizes of \(S\), \(P\), \(Q\), and \(X\), so \(p+q+s+r=k\). For the path \(P_6\) in Figure~\ref{fig:reachjoin}, we have \(S=\{v\}\), \(P=\{a,u\}\), \(Q=\{b,w\}\), and \(X=\{c\}\).
If Lemma~\ref{lem:sixcover} chooses the same source twice, so that \(a=b\), then \(P\) and \(Q\) are empty and \(S=A=B\). The algorithm below also works in this case, with empty right tuples.

As in the proof of Theorem~\ref{thm:indtwo}, we call the induced directed maps of \(A\) the left maps and those of \(B\) the right maps, and we list all of them. There are at most \(d^{p+s-2}m\) left maps and at most \(d^{q+s-2}m\) right maps. To get a copy, we have to combine a left map, a right map, and an image for every role in~\(X\), such that the following conditions hold.
\begin{enumerate}
\item[(1)] The left map and the right map agree on the shared roles in \(S\).
\item[(2)] The images of \(P\) are compatible with the images of \(Q\).
\item[(3)] The image of every role in \(X\) points to the images of its neighbors, and it avoids all other images. Recall that \emph{avoiding} a vertex means being different from it and not adjacent to it.
\end{enumerate}

\emph{Overview.} If \(X\) is empty, then only conditions (1) and (2) are left, and the algorithm is the same as for Theorem~\ref{thm:indtwo}. (This works for every independence number. The proof of Theorem~\ref{thm:indtwo} uses the independence number only to show that there are at most two sources, and Lemma~\ref{lem:sixcover} guarantees that some role is shared.) The new difficulty is to choose the images of the roles in \(X\). We proceed in four steps.
\begin{enumerate}
\item \emph{Search.} For every left map, we search for images of the roles in \(X\). We organize this search as a tree of \emph{states}, and in every state we ask \emph{queries} to the exclusion trees.
\item \emph{Left records.} The search produces left records for tuple splitting. If a role in \(X\) has too many possible images at this point, then the record contains a placeholder instead of an image. We call this placeholder an \emph{auxiliary vertex}.
\item \emph{Joining.} We use tuple splitting to find all pairs of a left record and a right map that fit together.
\item \emph{Reporting.} For each of these pairs, we replace the placeholders by actual host vertices and test whether we get a copy.
\end{enumerate}

\emph{States.} A \emph{state} describes how far the search has come. It says which roles already have an image, and which images they have. In every state, all roles in \(A\) have an image. In addition, the roles in some set \(X'\subseteq X\) and the roles in some set \(I\subseteq Q\) can have an image. We write \(\phi\) for the map that gives all of these images, and we require that \(\phi\) is an
induced directed map of \(A\cup X'\cup I\). For every left map, the search starts in the state that contains only this map, so \(X'=I=\emptyset\). From a state, the search can continue in several \emph{child states}. Each child state has the same images as its parent and one more. So the states for one left map form a tree, and its depth is at most \(r+q\).
It may be surprising that a state can contain images of roles in~\(Q\), which belong to the right side. We explain the reason below.

\emph{Queries.} In a state, we ask one query for every role \(x\in X\) that does not have an image yet. The query asks which host vertices can be the image of~\(x\). All neighbors of \(x\) lie in \(A\), so we know their images. Let \(U_x\) be the set of these images, and let \(Y_x\) be the set of all other images in this state. By condition~(3), the image of \(x\) must point to all vertices of \(U_x\)
and avoid all vertices of~\(Y_x\). This is the query \(\mathsf{Avoid}(U_x,Y_x)\) of Section~\ref{sec:sixindex}. Its answer has one of two forms.
\begin{itemize}
\item A \emph{short} answer is the exact list of all host vertices that satisfy both requirements. This list has only \(O(d)\) entries.
\item A \emph{long} answer is a list \(L_x\) with more than \(K(d+1)\) entries, where \(K=128\). It contains all host vertices that satisfy both requirements, but a few of its entries can violate the second one. We also get the set \(J_x=J(L_x)\) of the frequent blockers of this list. These are the vertices that block more than \(1/128\) of its entries, and there are only \(O(d)\) of them. If the query ends at the depth limit of the exclusion tree, then \(J_x\) is empty by definition. This does no harm, because all other roles then already have an image.
\end{itemize}
Why do we need the frequent blockers? The right map will add more images later, and the image of \(x\) must also avoid them. If one of these images is a frequent blocker of \(L_x\), then many entries of \(L_x\) become useless at once. We have to prepare for this case.

\emph{What we do in a state.} There are two rules.
\begin{itemize}
\item \textbf{Rule 1 applies if some answer is short.} We choose one role \(x\) with a short answer. For every host vertex \(y\) in this answer, we create a child state in which \(x\) gets the image~\(y\). If the answer is empty, then there is no child state, and this branch of the search ends without a copy. The child states ask their queries again, because now there is one more image to avoid.
\item \textbf{Rule 2 applies if all answers are long, or if all roles in \(X\) have an image.} Then we do two things.
 \begin{itemize}
 \item We produce a \emph{left record} for this state, as described below. It takes care of all right maps that do not use a frequent blocker.
 \item We create child states for the right maps that use a frequent blocker. Let \(J\) be the union of the sets \(J_x\) for all roles \(x\in X\) without an image. For every role \(v\in Q\setminus I\) and every vertex \(y\in J\), we create a child state in which \(v\) gets the image \(y\), provided that the images in this state still form an induced directed map. The queries in the child state then
 know that \(y\) has to be avoided. As long as \(y\) is a frequent blocker of the current list, following the edge labeled \(y\) in the exclusion tree removes all entries that \(y\) blocks in a single step. This is the reason why a state can contain images of roles in~\(Q\).
 \end{itemize}
\end{itemize}

\emph{Left records and auxiliary vertices.} The left record of a state is a tuple of \(p+r\) vertices with an identifier of the state. The tuple contains the images of the roles in \(P\) and one entry for every role \(x\in X\). If \(x\) has an image, then this entry is the image. Otherwise, the entry is a new vertex \(z_x\), which we call an \emph{auxiliary vertex}. It is a placeholder and stands for
``some entry of \(L_x\), which we will choose later''. An auxiliary vertex does not belong to the host graph, and it is never an image in a copy. Every record gets its own auxiliary vertices.

We give the auxiliary vertex \(z_x\) an arc to every vertex in \(J_x\), and no other arcs. What are these arcs good for? Recall that two tuples are incompatible if an edge joins them. So \(\mathsf{Split}\) will not pair a tuple that contains \(z_x\) with any right tuple that contains a frequent blocker of~\(L_x\). This is what we want, because we handle these right tuples in the child states of Rule~2.
For all other right tuples, only a few entries of \(L_x\) become useless, so it is safe to postpone the choice of the image.

\emph{Joining.} A left record and a right map fit together only if they agree on all roles to which both of them give an image. These are the shared roles in \(S\) and the roles in the set \(I\) of the state. So we define the \emph{key} of the left record as
\[
 \kappa=\bigl(\phi(S),\,I,\,\phi(I)\bigr).
\]
It consists of the images of the shared roles, the set \(I\) itself, and the images of the roles in~\(I\). The set \(I\) can be different in different states. So for every right map \(\psi\), we produce one \emph{right record} for each subset \(I\) of \(Q\). It has the key \((\psi(S),I,\psi(I))\), and its tuple consists of the other private images \(\psi(Q\setminus I)\).
Since \(Q\) has constant size, this gives only a constant number of right records for each right map.

We radix sort all records by their keys. For every key \(\kappa\), let \(\mathcal L_\kappa\) and \(\mathcal R_\kappa\) be the lists of the left and right records with this key. We call \(\mathsf{Split}(\mathcal L_\kappa,\mathcal R_\kappa)\) to find all compatible pairs. We can apply Lemma~\ref{lem:tuplegroups} although some left tuples contain auxiliary vertices. If we put
the auxiliary vertices before all host vertices in the degeneracy order, then every vertex still has only \(O(d)\) later neighbors.

\emph{Reporting.} Suppose that \(\mathsf{Split}\) reports a pair of a left record and a right record. The left record gives the images of all roles in \(A\cup X'\cup I\), and the right map \(\psi\) gives the images of all roles in \(B\). Only the roles in \(X\setminus X'\) do not have an image yet. We try all ways to choose an entry of \(L_x\) for each of these roles~\(x\). Every choice gives an image to all roles, and we test whether
this is a copy with orientation~\(\vec H\). We call such a test a \emph{trial}. If \(X'=X\), then there is just one trial.

\emph{Example.} Figure~\ref{fig:reachjoin} shows a part of the search for the path \(P_6\). We write \(a'\), \(b'\), and so on for the images of the roles \(a\), \(b\), and so on. Let \(d=2\), so an answer is long if it has more than \(K(d+1)=384\) entries.
\begin{itemize}
\item \emph{State~1} contains only the left map with the images \(a'\), \(u'\), and \(v'\). The query for \(c\) has \(U_c=\{u'\}\) and \(Y_c=\{a',v'\}\). Suppose that \(u'\) has \(601\) earlier neighbors, which are \(a'\) and \(600\) other vertices. Suppose that all of these \(600\) vertices avoid \(a'\) and \(v'\), but that \(500\) of them point to~\(b'\), while the other \(100\) avoid~\(b'\). The vertices \(a'\) and \(v'\) block at most one entry each, so they are not frequent blockers, and
the answer is the long list \(L_c\) of all \(601\) entries. The vertex \(b'\) is a frequent blocker, since \(500>601/128\). We apply Rule~2. The left record has the key \((v')\) and the tuple \((a',u',z_c)\), where the auxiliary vertex \(z_c\) has an arc to~\(b'\). So \(\mathsf{Split}\) does not pair this record with the right record \((b',w')\).
\item \emph{State~2} is the child state of State~1 in which \(b\) gets the image~\(b'\). Now \(Y_c=\{a',v',b'\}\). The query follows the edge labeled \(b'\) in the exclusion tree, which removes the \(500\) entries that point to~\(b'\). The shorter list has \(101\) entries, so a vertex that blocks a single entry is already a frequent blocker. Both \(a'\) and \(v'\) block the entry \(a'\), and the next step, on one of these two vertices, removes this entry. The answer is short, because only the \(100\) entries that avoid \(b'\) remain. We apply Rule~1.
\item \emph{State~3} is one of the \(100\) child states of State~2, in which \(c\) gets one of the \(100\) remaining vertices \(x\) as its image. All roles in \(X\) have an image, so Rule~2 applies. The left record has the key \((v',\{b\},b')\) and the tuple \((a',u',x)\). The right map with \(b\mapsto b'\) and \(w\mapsto w'\) has a right record with the same key and the tuple \((w')\). If \(w'\) is compatible
with \(a'\), \(u'\), and \(x\), then \(\mathsf{Split}\) reports this pair, and we have found a copy.
\end{itemize}

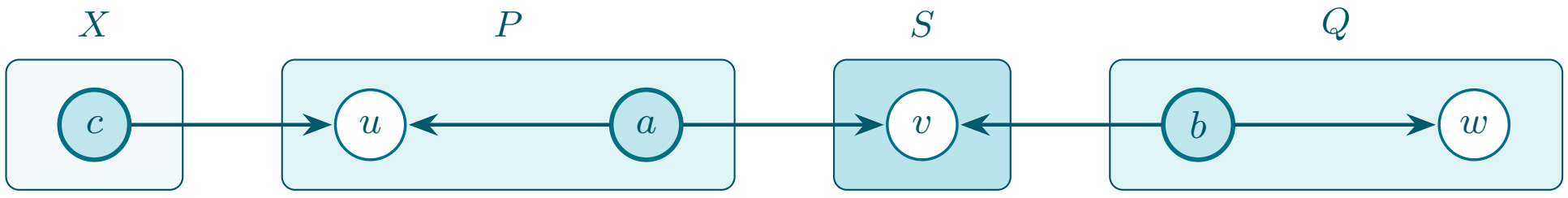
\begin{figure}[htbp]
\centering
\begin{tikzpicture}[gdiagram]
  \foreach \x/\y/\lab/\shade in {-.72/.72/{X}/4,1.53/5.22/{P}/12,6.03/7.47/{S}/27,8.28/11.97/{Q}/12}{
     \filldraw[draw=resultcyan!54!black,fill=resultcyan!\shade,rounded corners=3pt]
        (\x,2.56) rectangle (\y,3.62);
     \node at ({(\x+\y)*.5},3.91) {\(\lab\)};
  }
  \foreach \t [count=\i from 0] in {c,u,a,v,b,w}{
     \ifodd\i
       \node[gvertex] (\t) at (2.25*\i,3.09) {\(\t\)};
     \else
       \node[gsource] (\t) at (2.25*\i,3.09) {\(\t\)};
     \fi
  }
  \foreach \s/\t in {c/u,a/u,a/v,b/v,b/w}{\draw[garc] (\s)--(\t);}
  % the three states
  \node[gtitle] at (.75,2.05) {State};
  \node[gtitle] at (4.1,2.05) {Answer for \(c\)};
  \node[gtitle] at (6.95,2.05) {Key};
  \node[gtitle] at (9.15,2.05) {Left tuple};
  \node[gtitle] at (11.3,2.05) {Right tuple};
  \fill[resultcyan!10] (-.72,1.75) rectangle (11.97,1.0);
  \fill[resultcyan!10] (-.72,.25) rectangle (11.97,-.5);
  \draw[resultcyan!66!black,line width=.65pt] (-.72,1.75)--(11.97,1.75) (-.72,-.5)--(11.97,-.5);
  \node[anchor=west] at (-.62,1.375) {\textbf{1:} \(a',u',v'\)};
  \node[anchor=west] at (-.62,.625) {\textbf{2:} also \(b\mapsto b'\)};
  \node[anchor=west] at (-.62,-.125) {\textbf{3:} also \(c\mapsto x\)};
  \node at (4.1,1.375) {long, 601 entries: Rule 2};
  \node at (4.1,.625) {short, 100 entries: Rule 1};
  \node at (4.1,-.125) {no query left: Rule 2};
  \node at (6.95,1.375) {\((v')\)};
  \node at (9.15,1.375) {\((a',u',z_c)\)};
  \node at (11.3,1.375) {\((b',w')\)};
  \draw[garc,dashed] (9.85,1.375) -- (10.72,1.375);
  \node at (9.15,.625) {no left record};
  \node at (6.95,-.125) {\((v',\{b\},b')\)};
  \node at (9.15,-.125) {\((a',u',x)\)};
  \node at (11.3,-.125) {\((w')\)};
\end{tikzpicture}
\caption{Joining the two reach sets of the path in Figure~\ref{fig:reachcover}(b), with the remaining source~\(c\). The upper part shows the four groups of roles. The table follows one branch of the search tree. State~2 is a child of State~1, and State~3 is one of the \(100\) children of State~2.
The dashed arrow is the arc from the auxiliary vertex \(z_c\) to the frequent blocker \(b'\), which makes the two tuples in the first row incompatible.}\label{fig:reachjoin}
\end{figure}

\emph{No copy is lost.} Consider a copy with orientation \(\vec H\), and let \(\chi\) be a map that gives an image to every role and produces this copy. We show that one of our trials tests~\(\chi\). To do this, we follow a path in the search tree on which all images agree with~\(\chi\). We start in the state whose left map is the restriction of \(\chi\) to~\(A\).
\begin{itemize}
\item If Rule~1 applies to the current state, let \(x\) be the role that it chooses. The short answer is exact, so it contains \(\chi(x)\). We go to the child state in which \(x\) gets the image \(\chi(x)\).
\item If Rule~2 applies and some role \(v\in Q\setminus I\) has its image \(\chi(v)\) in the set \(J\) of frequent blockers, we go to the child state in which \(v\) gets the image \(\chi(v)\).
\item If Rule~2 applies and there is no such role, we stop. The restriction of \(\chi\) to \(B\) is a right map, and it has a right record with the same key as the left record of the current state. The two tuples are compatible. Indeed, the images of \(P\cup X'\) are compatible with those of \(Q\) in every copy, and the arcs of the auxiliary vertices lead only to vertices in \(J\),
which do not occur in the right tuple. So \(\mathsf{Split}\) reports this pair. For every role \(x\) without an image, \(\chi(x)\) is an entry of \(L_x\), because a query removes only entries that cannot be used together with the images of the state. So one of the trials for this pair tests~\(\chi\).
\end{itemize}
Every step gives an image to one more role, so we stop after at most \(r+q\) steps.

\emph{Every copy is found only a constant number of times.} A copy can be found with several maps \(\chi\) if \(\vec H\) has symmetries, but with at most \(k!\) of them. The same map \(\chi\) can be found on several paths in the search tree, because the roles can get their images in different orders. But there are only constantly many orders. At the end, we sort the vertices
of every copy that we have found, radix sort these vertex sets, and remove the duplicates.

\emph{At least half of the trials succeed.} Consider a pair of records that \(\mathsf{Split}\) reports. All roles in \(A\cup X'\cup B\) have an image, and these images satisfy the conditions (1)--(3). If \(X'=X\), then the only trial for this pair succeeds. Otherwise, let \(x\) be a role without an image, and let \(g>K(d+1)\) be the length of its list \(L_x\). How many entries of \(L_x\) fail because
of the images of the other roles that are already fixed? Every entry points to all vertices in \(U_x\), so only the other images matter. Let \(y\) be one of them.
\begin{itemize}
\item At most \(g/K\) entries are blocked by \(y\), which means that they are equal to \(y\) or point to~\(y\). If \(y\) is an image in the state, this holds because the query stops only when no vertex of \(Y_x\) is a frequent blocker any more, or when it has processed all of \(Y_x\) and \(y\) blocks no entry of the list. If \(y\) comes from the right tuple, this holds because \(\mathsf{Split}\) accepted the pair, so \(y\) is not in~\(J_x\).
\item At most \(d\) entries are later neighbors of \(y\), and \(d<g/K\).
\end{itemize}
So each of the at most five vertices \(y\) makes at most \(2g/K\) entries fail, and together they make at most a \(10/K\) fraction of \(L_x\) fail.

If two or more roles have no image, then two entries that we choose from two lists can also conflict with each other. Let \(g\) and \(g'\) be the lengths of the lists. Every entry has at most \(d\) later neighbors, so at most \(d(g+g')\) pairs are adjacent, and at most \(\min\{g,g'\}\) pairs are equal. Since \(g,g'>K(d+1)\), this is less than a \(2/K\) fraction of all \(gg'\) pairs.

The set \(X\) has at most four roles, because \(A\) has at least two. So there are at most four lists and at most six pairs of lists, and the fraction of the trials that fail is at most
\[
 \frac{4\cdot10+6\cdot2}{K}\ =\ \frac{52}{128}\ <\ \frac12 .
\]
So at least half of the trials for every reported pair succeed, and in particular at least one of them does. Since every copy is found only a constant number of times, there are \(O(t)\) reported pairs and \(O(t)\) trials.

\emph{Time for the search.} Every state has only \(O(d)\) child states. For Rule~1, this holds because a short answer has \(O(d)\) entries. For Rule~2, it holds because \(J\) has \(O(d)\) members and \(Q\) has constant size. There are at most \(d^{p+s-2}m\) left maps, and every step in the search tree multiplies the number of states by \(O(d)\). So the number of states with \(|X'|=i\) and \(|I|=j\) is
\begin{equation}\label{eq:states}
 O\bigl(d^{\,p+s-2+i+j}m\bigr).
\end{equation}
Since \(i\le r\), \(j\le q\), and \(p+q+s+r=k\), there are \(O(d^{k-2}m)\) states in total. Only a state in which some role in \(X\) has no image asks queries and creates auxiliary vertices with their arcs, which takes \(O(d)\) time. Such a state has \(i\le r-1\), so by~\eqref{eq:states} there are only \(O(d^{k-3}m)\) of them, and they take \(O(d^{k-2}m)\) time in total. Every other state takes only constant time.

\emph{Time for the joining.} Consider all keys whose set \(I\) has a fixed size \(j\). By~\eqref{eq:states}, there are \(O(d^{p+s-2+r+j}m)\) left records with such a key, and their tuples have length \(p+r\). There are \(O(d^{q+s-2}m)\) right records, and their tuples have length \(q-j\). By Lemma~\ref{lem:tuplegroups}, the calls of \(\mathsf{Split}\) for these keys take time proportional to
\[
 d^{p+s-2+r+j}m\cdot d^{q-j}+d^{q+s-2}m\cdot d^{p+r}\ =\ 2d^{k-2}m ,
\]
besides the initialization and the time for the reported pairs. Here we see why we can afford to fix images of roles in \(Q\). Every fixed image can multiply the number of left records by \(O(d)\), but it also makes the right tuples shorter by one, which saves a factor of \(d\) in the bound for \(\mathsf{Split}\).

\emph{Implementation details.} The search tree has constant depth, so we process all states of the same depth together. We answer the queries of these states in one batch. We look up the exclusion trees for the sets \(U_x\) and test the adjacencies for the short answers by radix sorting. All short answers together need only \(O(d^{k-2}m)\) adjacency tests.

For Rule~2, we first form all child states that we propose, and then we test in one batch which of them give an induced directed map. If all roles in \(X\) have an image, then \(J\) is empty and there are no proposals. So only the \(O(d^{k-3}m)\) states in which some role in \(X\) has no image propose child states, and each of them
proposes \(O(d)\). All proposals together, including those that we reject, therefore take \(O(d^{k-2}m)\) time.

We also collect the trials for all keys in one buffer. Whenever it contains \(n+m\) trials, we answer all of their adjacency requests together by radix sorting. This takes \(O(n+m)\) time for each full buffer and for the last one, which may not be full. Since there are \(O(t)\) trials, all trials together take \(O(n+m+t)\) time.

We number the auxiliary vertices by \(n,n+1,\ldots\), after the numbers of the host vertices. There are \(O(d^{k-3}m)\) of them, so the arrays for the marks in \(\mathsf{Split}\) have \(O(n+d^{k-3}m)\) entries, and we initialize them once. An auxiliary vertex does not occur in a right tuple, and it is not a later neighbor of any vertex, so it blocks no right tuple. Hence \(\mathsf{Split}\) never does
a left split on an auxiliary vertex.

\emph{Space.} The exclusion trees take \(O(n+d^{k-2}m)\) words. There are \(O(d^{k-2}m)\) states and records, and we need \(O(d)\) words only for the \(O(d^{k-3}m)\) states that ask queries. \(\mathsf{Split}\) uses \(O(d)\) words for each record, but only if the tuples on both sides are nonempty. Then \(j\le q-1\) and \(p+r\ge1\), so there are only \(O(d^{k-3}m)\) such records.
We also store the copies that we have found, until we remove the duplicates. So the algorithm uses \(O(n+d^{k-2}m+t)\) words in total.

Altogether, the algorithm takes \(O(n+d^{k-2}m+t)\) time for each of the constantly many orientations. Since \(d\le2\alpha-1\), this is the bound of the theorem.
\end{proof}

\subsection{Listing induced paths by core decomposition}\label{app:corepaths}
\begin{proof}[Proof of Theorem~\ref{thm:corepaths}]
\emph{Idea.} Fix an integer \(b\ge1\) for now, and recall that \(S_b\) is the vertex set of the \((b+1)\)-core of~\(G\) and that \(h_b=|S_b|\). We divide the copies of \(P_{2\ell}\) into two kinds. A copy of the first kind contains at least one vertex of~\(S_b\). We find these copies by a separate search from every vertex of \(S_b\), which we can afford if \(S_b\) is small.
A copy of the second kind contains no vertex of~\(S_b\). It lies in the rest of the graph, which has small arboricity, so we can use Theorem~\ref{thm:six}.

\emph{Copies that meet \(S_b\).} We use one result of Agrawal and Komarath~\cite[Lemma~8]{AgrawalKomarath26} as a black box, and nothing
else from their paper. (The lemma number refers to version~1 of their preprint.) What we use is the following. Let \(\ell\in\{2,3\}\), and let \(G'\) be a connected graph with
\(m'\) edges. After \(O(m')\) preprocessing, given any vertex \(r\) of \(G'\) and any position \(j\in\{1,\ldots,2\ell\}\), we can
list all ordered induced paths \((v_1,\ldots,v_{2\ell})\) in \(G'\) with \(v_j=r\), each exactly once,
in \(O((m')^{\ell-1}+q_{r,j})\) time, where \(q_{r,j}\) is the number of these paths.

We apply this result to the connected components of~\(G\). The preprocessing of all components takes \(O(n+m)\) time. Then we search from every vertex \(r\in S_b\) and for every position \(j\) on the path. There are \(2\ell h_b\) such searches, and each of them takes \(O(m^{\ell-1}+q_{r,j})\) time.

These searches find the same copy several times, because a path can be read from both of its ends, and because it can contain several vertices of~\(S_b\). To report every copy once, we fix an order of the vertices, and we report a path only if \(v_1<v_{2\ell}\) and \(r\) is the first of its vertices in \(S_b\). Exactly one of the searches that find a copy satisfies this. A copy is found at most twice for
each of its at most \(2\ell\) vertices in \(S_b\). So the numbers \(q_{r,j}\) add up to at most \(4\ell t\), and all searches together take \(O(n+m+h_bm^{\ell-1}+t)\) time.

\emph{Copies that avoid \(S_b\).} We get \(S_b\) if we repeatedly delete a vertex of degree at most \(b\) until no such vertex is left. In the order of these deletions, every vertex of \(G-S_b\) has at most \(b\) later neighbors in \(G-S_b\). So \(G-S_b\) has degeneracy at most \(b\), and its arboricity is at most \(b\) as well. The copies of \(P_{2\ell}\) in \(G-S_b\) are exactly the copies in \(G\) that avoid~\(S_b\).
Theorem~\ref{thm:six} with \(k=2\ell\) lists them in \(O(n+mb^{2\ell-2}+t)\) time.

\emph{Choosing \(b\).} It remains to find a value of \(b\) for which \(h_bm^{\ell-1}+mb^{2\ell-2}\) is smallest. We do this before we list any copies. We compute one order of deletions in which we always delete a vertex of minimum remaining degree~\cite{matula}. For every \(b\), the set \(S_b\) consists of the first vertex whose degree at the time of its deletion is greater than \(b\), and of all vertices after it.
If there is no such vertex, then \(S_b\) is empty. So we can scan the order once and keep track of the largest degree at deletion that we have seen so far. Whenever this number grows from \(b_1\) to \(b_2\), the set \(S_b\) starts at the current vertex for all \(b\) with \(b_1\le b<b_2\). In this way, we find all numbers \(h_b\) with \(1\le b\le n\), and then the best \(b\), in \(O(n+m)\) time. Larger values of \(b\) cannot
be better, because \(S_b\) is already empty for \(b=n\).
\end{proof}

% Appendix on sparsity (Dec 2026).
% sparsity.tex -- appendix for wads_main.tex (Dec 2026).
% Input it after \appendix. It uses only the theorem environments of the
% LIPIcs class and the packages booktabs and array.
\section{When sparse graphs have small degeneracy}\label{app:sparsity}
Our time bounds are stated in terms of the arboricity \(\alpha\) or the
degeneracy \(d\) of the host graph, and they are most useful when these
parameters are small, say constant or polylogarithmic in \(n\). This appendix
collects reasons to expect this. It is expository, and we claim no new results
in it. The facts in Sections~\ref{sec:sparsity-relations}
and~\ref{sec:sparsity-parameters} are folklore or standard, and the
statements about random graphs in Section~\ref{sec:sparsity-random} are
known, often in sharper asymptotic forms, which we cite.
\ifFull\else To save space, this version omits the references for the standard
definitions and facts; the full version of this paper gives them.
\fi
We include them, with
short self-contained proofs and explicit failure probabilities, for the
convenience of readers who want to know when our bounds apply.

Section~\ref{sec:sparsity-relations} recalls why the degeneracy, the
arboricity, and the maximum density of a graph are within a factor of two of
each other. Section~\ref{sec:sparsity-parameters} lists well-known graph
parameters that bound the degeneracy from above, so that every class of graphs
in which one of them is small has small degeneracy.
Section~\ref{sec:sparsity-random} reviews why sparse random graphs have small
degeneracy with high probability: a random graph with \(n\) vertices and \(m\)
edges has degeneracy \(O(m/n+1)\), and there are corresponding bounds for
random graphs with given expected degrees, including power-law degrees, and
for graphs that grow by preferential attachment.

\subsection{Degeneracy, arboricity, and density}\label{sec:sparsity-relations}
For a graph \(H\), write \(n_H\) and \(m_H\) for its numbers of vertices and
edges, and \(\delta(H)\) for its minimum degree. The \emph{degeneracy} of a
graph \(G\) is \(d(G)=\max_{H\subseteq G}\delta(H)\), where \(H\) ranges over the
nonempty subgraphs of \(G\)~\cite{LickWhite70}. Equivalently, \(d(G)\) is the
least \(r\) such that the vertices can be ordered so that every vertex has at
most \(r\) later neighbors, and repeatedly deleting a vertex of minimum degree
gives such an order~\cite{matula}. The number \(d(G)+1\) is also known as the
coloring number of \(G\)\citeFull{ErdosHajnal66,SzekeresWilf68}. The
\emph{arboricity} \(\alpha(G)\) is the least number of forests that cover the
edges, and by the theorem of Nash-Williams~\cite{nash},
\begin{equation}\label{eq:nashwilliams}
 \alpha(G)=\max_{H\subseteq G,\ n_H\ge2}\left\lceil\frac{m_H}{n_H-1}\right\rceil .
\end{equation}
The \emph{maximum density} is \(\rho(G)=\max_{H\subseteq G}m_H/n_H\), where \(H\) again ranges over the nonempty subgraphs, and
\(2\rho(G)\) is the maximum average degree of a subgraph. The
\emph{pseudoarboricity} \(\psi(G)\) is the least \(r\) such that the edges can be
oriented so that every vertex has at most \(r\) outgoing edges, and
\(\psi(G)=\lceil\rho(G)\rceil\) by a theorem of Hakimi\citeFull{Hakimi65}.

\begin{theorem}[Degeneracy, arboricity, and density]\label{prop:sparsity-relations}
Every graph \(G\) with at least one edge satisfies
\begin{enumerate}
\item \(\rho(G)<d(G)\le2\rho(G)\),
\item \(\alpha(G)\le d(G)\le2\alpha(G)-1\), and
\item \(\rho(G)\le\psi(G)\le\alpha(G)\le\psi(G)+1\).
\end{enumerate}
\end{theorem}
\begin{proof}
Write \(d\), \(\alpha\), \(\rho\), and \(\psi\) for the four parameters of \(G\). Fix
an order of the vertices in which every vertex has at most \(d\) later
neighbors, and let \(H\) be a subgraph with \(n_H\ge1\). Counting every edge of
\(H\) at its earlier endpoint, and noting that the last vertex of \(H\) has no
later neighbor in \(H\), gives
\begin{equation}\label{eq:sparsity-edges}
 m_H\le d\,(n_H-1).
\end{equation}
Hence \(m_H/n_H<d\), which is the first inequality of~(1),
and \(\lceil m_H/(n_H-1)\rceil\le d\) for \(n_H\ge2\), which
by~\eqref{eq:nashwilliams} is the first inequality of~(2). Now let \(H\) be a
subgraph with \(\delta(H)=d\). Then \(m_H\ge dn_H/2\), so \(d\le2\rho\). Moreover
\(H\) is covered by \(\alpha\) forests, each with at most \(n_H-1\) edges, so
\(dn_H/2\le m_H\le\alpha(n_H-1)<\alpha n_H\). Thus \(d<2\alpha\), and \(d\le2\alpha-1\)
since both are integers.

For~(3), orient the edges so that every vertex has at most \(\psi\) outgoing
edges. Every edge of a subgraph \(H\) leaves a vertex of \(H\), so
\(m_H\le\psi n_H\) and \(\rho\le\psi\). Rooting every tree of \(\alpha\) forests that
cover the edges, and directing every edge toward the root of its tree, gives
every vertex at most one outgoing edge in each forest, so \(\psi\le\alpha\).
Finally, let \(n_H\ge2\). If \(n_H\ge\psi+1\), then
\(m_H\le\psi n_H\le(\psi+1)(n_H-1)\). If \(n_H\le\psi\), then
\(m_H\le n_H(n_H-1)/2\le(\psi+1)(n_H-1)\). In both cases
\(\lceil m_H/(n_H-1)\rceil\le\psi+1\), so \(\alpha\le\psi+1\)
by~\eqref{eq:nashwilliams}.
\end{proof}

The bounds in~(2) are tight. A tree has \(\alpha=d=1\), and the complete graph
\(K_{2r}\) has \(d=2r-1\) and \(\alpha=r\), since by~\eqref{eq:nashwilliams} its
arboricity is \(\lceil r(2r-1)/(2r-1)\rceil\). That the two parameters are
linearly related is well known~\cite{ayz,EppsteinLofflerStrash13}, and the
inequalities \(\alpha\le d\le2\alpha-1\) are stated, for example,
in~\cite{ChenDL23}. By Theorem~\ref{prop:sparsity-relations}, a bound of the
form \(O(n+\alpha^{k-2}m+t)\) for a fixed \(k\) is the same, up to a constant
factor, whether it is written with the arboricity, the degeneracy, the
pseudoarboricity, or the maximum density.

\subsection{Parameters that bound the degeneracy}\label{sec:sparsity-parameters}
Table~\ref{tab:sparsity-parameters} gives upper bounds on the degeneracy
in terms of other graph parameters. Substituting these bounds for \(d\)
in our listing times can give much weaker estimates.
For example, a star has degeneracy one and unbounded maximum degree, and a
planar grid has degeneracy two and unbounded treewidth.

\begin{table}[tbp]
\caption{Parameters that bound the degeneracy \(d\) of a graph \(G\) with at
least one edge. Each bound follows from the fact that the parameter does not
increase when a subgraph is taken, together with the stated reason for
a vertex of small degree.}
\label{tab:sparsity-parameters}
\centering\small
\begin{tabular}{@{}>{\raggedright\arraybackslash}p{.30\linewidth}>{\raggedright\arraybackslash}p{.20\linewidth}>{\raggedright\arraybackslash}p{.44\linewidth}@{}}
\toprule
Parameter & Bound & Reason\\
\midrule
Maximum degree \(\Delta\) & \(d\le\Delta\) & Every vertex has degree at most \(\Delta\).\\
\(h\)-index \(h\)\citeFull{EppsteinSpiro12} & \(d\le h\) & At most \(h\) vertices have degree more than \(h\).\\
Vertex cover number \(\mathrm{vc}\) & \(d\le\mathrm{vc}\) & A vertex outside a cover has all its neighbors in the cover.\\
Feedback vertex number \(\mathrm{fvs}\) & \(d\le\mathrm{fvs}+1\) & Outside a feedback vertex set the graph is a forest, which has a vertex of degree at most one.\\
Treedepth \(\mathrm{td}\)\citeFull{NesetrilOdM12} & \(d\le\mathrm{td}-1\) & A deepest vertex of an elimination forest is adjacent only to its ancestors.\\
Treewidth \(\mathrm{tw}\), pathwidth \(\mathrm{pw}\)\citeFull{Bodlaender98} & \(d\le\mathrm{tw}\le\mathrm{pw}\) & In a tree decomposition without redundant bags, a leaf bag has a vertex that is in no other bag, and all its neighbors are in that bag.\\
Bandwidth \(\mathrm{bw}\), cutwidth \(\mathrm{cw}\)\citeFull{Bodlaender98} & \(d\le\min\{\mathrm{bw},\mathrm{cw}\}\) & The last vertex of an optimal linear layout has at most this many neighbors.\\
Arboricity \(\alpha\), pseudoarboricity \(\psi\), maximum density \(\rho\) & \(d\le2\alpha-1\), \(d\le2\psi\), \(d\le2\rho\) & Theorem~\ref{prop:sparsity-relations}.\\
Greatest reduced average density \(\nabla_r\), \(r\ge0\)\citeFull{NesetrilOdM12} & \(d\le2\nabla_0\le2\nabla_r\) & \(\nabla_0=\rho\), so classes of bounded expansion have bounded degeneracy.\\
Thickness \(\theta\)\citeFull{MutzelOS98} & \(d\le6\theta-1\) & A union of \(\theta\) planar graphs on \(j\ge3\) vertices has at most \(\theta(3j-6)\) edges.\\
Book thickness \(\mathrm{bt}\)\citeFull{BernhartKainen79} & \leavevmode\(d\le2\,\mathrm{bt}+1\) & \leavevmode We add to every page all missing edges between consecutive vertices of the spine, which causes no crossings. Then every page is outerplanar and has at most \(2j-3\) edges on \(j\ge2\) vertices, and \(j-1\) of them join consecutive vertices and are the same on all pages. So there are at most \((j-1)+\mathrm{bt}\,(j-2)<(\mathrm{bt}+1)j\) edges.\\
\leavevmode Orientable genus \(g\)\citeFull{MoharThomassen01}, with \(g=0\) for planar graphs & \(d\le5\) if \(g=0\), \(d\le\frac{5+\sqrt{1+48g}}2\) if \(g\ge1\) & Euler's formula gives \(m_H\le3n_H-6+6g\) for \(n_H\ge3\).\\
Hadwiger number \(\eta\), the order of the largest clique minor~\cite{Kostochka84,Thomason84} & \(d=O(\eta\sqrt{\log\eta})\) & Graphs with no \(K_{\eta+1}\) minor have average degree \(O(\eta\sqrt{\log\eta})\).\\
\bottomrule
\end{tabular}
\end{table}

All rows have the same short proof. Each parameter \(\pi\) in the table
satisfies \(\pi(H)\le\pi(G)\) for every subgraph \(H\) of \(G\), so it suffices to
find a vertex of the stated degree in every graph \(H\) with the given value
of the parameter, and the last column says where it is. We add the details
that are not immediate. For the \(h\)-index, which is the largest \(h\) such
that \(h\) vertices have degree at least \(h\), a subgraph either has a vertex
of degree at most \(h\) in \(G\), or it consists of at most \(h\) vertices and
has maximum degree at most \(h-1\). For the vertex cover and feedback vertex
numbers, a subgraph that lies inside the cover or the feedback vertex set
has at most that many vertices. For the genus, a graph with at most two vertices has a vertex of degree at most one, so we may assume that \(n_H\ge3\). Then Euler's formula gives average
degree less than six when \(g=0\). When \(g\ge1\), a subgraph \(H\) of minimum
degree \(\delta\) has \(n_H\ge\delta+1\) and
\(\delta\le2m_H/n_H\le6+12(g-1)/(\delta+1)\), and solving this quadratic
inequality for \(\delta\) gives the bound in the table. The bound in the last row is the
only one in the table that grows faster than linearly in the parameter.

\bfparagraph{Planar graphs.}
The most familiar sparse graphs are the planar graphs, which are the graphs
of genus zero. Every planar graph has degeneracy at most five and arboricity
at most three. Indeed, by Euler's formula a planar graph \(H\) with
\(n_H\ge3\) vertices has at most \(3n_H-6\) edges, so its average degree is
less than six, and it has a vertex of degree at most five. Every subgraph of
a planar graph is planar, so \(d\le5\). Moreover, every subgraph with
\(n_H\ge2\) vertices has \(m_H\le3(n_H-1)\), so \(\alpha\le3\)
by~\eqref{eq:nashwilliams}. The bound on the degeneracy is attained by the
graph of the icosahedron, which is planar and in which every vertex has
degree five. Since a planar graph also has \(m\le3n\), our bound
\(O(n+\alpha^{k-2}m+t)\) is \(O(n+t)\) for planar host graphs, that is,
linear in the sizes of the input and the output.

Two kinds of parameters are missing from the table. Parameters that measure
the structure of dense graphs do not bound the degeneracy: the complete graph
\(K_n\) has degeneracy \(n-1\) but clique-width two and twin-width zero, and
the complete bipartite graph \(K_{n,n}\) has degeneracy \(n\) but chromatic
number and clique number two. The average degree \(2m/n\) does not bound the
degeneracy either. Every graph has \(m/n\le\rho\le d\), and
\(d(d+1)/2\le m\), because a subgraph of minimum degree \(d\) has at least
\(d+1\) vertices. Both bounds are attained up to constant factors, the second
by a clique on \(\lceil\sqrt n\,\rceil\) vertices together with \(n-\lceil\sqrt n\,\rceil\) isolated
vertices, which has fewer than \(n\) edges and degeneracy
\(\lceil\sqrt n\,\rceil-1\). A graph with few edges can thus have polynomially
large degeneracy, but only if it contains an unusually dense subgraph. The
next section shows why such subgraphs are unlikely in a uniform
random graph with \(O(n)\) edges but can arise under power-law weights.

\subsection{Random sparse graphs}\label{sec:sparsity-random}
Throughout this section \(\gamma>0\) is a constant, and an event holds
\emph{with high probability} if it holds with probability at least
\(1-n^{-\gamma}\). We use the following standard tail bound.

\begin{lemma}[Chernoff--Bernstein bound~{\cite[Theorems~2.1 and~2.8]{JansonLR00}}]\label{lem:sparsity-chernoff}
Let \(X\) be a sum of independent indicator random variables with
\(\mathbb E[X]\le\mu\). Then, for every \(t\ge0\) and every \(a>0\),
\[
 \Pr[X\ge\mu+t]\le\exp\!\left(-\frac{t^2}{2(\mu+t/3)}\right)
 \qquad\text{and}\qquad
 \Pr\!\left[X\ge\mu+\sqrt{2a\mu}+\tfrac23a\right]\le e^{-a}.
\]
\end{lemma}
\begin{proof}
At \(\mu=t=0\), we interpret the first right-hand side as \(1\) by continuity. The cited theorems give the first bound with \(\mathbb E[X]\) in place of
\(\mu\). The bound increases with \(\mu\), and \(X\ge\mu+t\) implies
\(X\ge\mathbb E[X]+t\), so it also holds for \(\mu\). For the second bound,
put \(t=\sqrt{2a\mu}+\frac23a\). Then
\(t^2-\frac23at=t\sqrt{2a\mu}\ge2a\mu\), so \(t^2\ge2a(\mu+t/3)\).
\end{proof}

Since \(d\le\Delta\), a first bound on the degeneracy of a random graph follows
from its maximum degree.

\begin{lemma}[Maximum degree]\label{lem:sparsity-maxdeg}
Let \(G\) be a random graph on \(n\ge2\) vertices in which the degree of every
vertex \(v\), possibly after conditioning on a random variable attached to
\(v\), is a sum of independent indicator variables with expectation at most
\(\mu\). Then, with high probability,
\[
 d(G)\le\Delta(G)\le\mu+\sqrt{2(\gamma+1)\mu\ln n}+\tfrac23(\gamma+1)\ln n
 \le2\mu+2(\gamma+1)\ln n .
\]
\end{lemma}
\begin{proof}
Apply Lemma~\ref{lem:sparsity-chernoff} with \(a=(\gamma+1)\ln n\) to each
vertex and take a union bound over the \(n\) vertices. The last inequality
uses \(\sqrt{2a\mu}\le\mu/2+a\).
\end{proof}

Lemma~\ref{lem:sparsity-maxdeg} applies to the random graph \(G(n,p)\) of
Gilbert\citeFull{Gilbert59}, in
which each of the \(\binom n2\) pairs of vertices is an edge independently
with probability \(p\), with \(\mu=(n-1)p\). It also applies to a random
geometric graph\citeFull{Penrose03}, in which \(n\) points are chosen
independently and uniformly in the unit square and two points are adjacent
when their distance is at most \(r\): given the position of a point, the other
points fall within distance \(r\) of it independently with probability at most
\(\pi r^2\), so \(\mu=\pi r^2(n-1)\). In both models the degeneracy is
\(O(\log n)\) with high probability when the expected degrees are
\(O(\log n)\), and polylogarithmic when the expected degrees are.

The maximum degree overestimates the degeneracy, however. When \(p=c/n\) for a fixed \(c>0\), the maximum degree of \(G(n,p)\) grows with \(n\), while the
degeneracy stays bounded. The next theorem bounds the degeneracy directly,
by the average degree up to a constant factor. Its proof is the standard
first-moment argument showing that a sparse random graph has no dense
subgraph, and we discuss the sharper results that are known after the
proof.

\begin{theorem}[Degeneracy of \(G(n,p)\)]\label{thm:sparsity-gnp}
Let \(n\ge2\), let \(0\le p\le1\), and let
\[
 \kappa=\max\{\lceil e^2np\rceil,\ \lceil2\gamma\rceil+2\}.
\]
With probability at least \(1-n^{-\gamma}\), every nonempty subgraph \(H\) of \(G(n,p)\)
has fewer than \(\kappa n_H\) edges. Consequently, with high probability,
\[
 \rho(G(n,p))<\kappa,\qquad d(G(n,p))\le2\kappa-1,\qquad\text{and}\qquad
 \alpha(G(n,p))\le\kappa+1 .
\]
In particular, the degeneracy and the arboricity of \(G(n,p)\) are
\(O(np+1)\) with high probability: they are bounded when \(np\) is bounded, and
polylogarithmic in \(n\) when \(np\) is.
\end{theorem}
\begin{proof}
We may assume that \(p>0\). For \(s\ge1\), let \(Z_s\) be the number of pairs
\((S,F)\) in which \(S\) is a set of \(s\) vertices, \(F\) is a set of
\(\kappa s\) pairs of vertices of \(S\), and every pair in \(F\) is an edge. If a
subgraph \(H\) has at least \(\kappa n_H\) edges, then its vertex set and any
\(\kappa n_H\) of its edges are counted by \(Z_s\) with \(s=n_H\), and
\(s\ge2\kappa+1\) since \(\kappa s\le\binom s2\). It therefore suffices to show that
\(\mathbb E[Z_s]\le n^{-(\gamma+1)}\) for \(2\kappa+1\le s\le n\), by Markov's
inequality and a union bound over at most \(n\) values of \(s\).

Using \(\binom ab\le(ea/b)^b\) and \(\binom s2/(\kappa s)\le s/(2\kappa)\),
\[
 \mathbb E[Z_s]=\binom ns\binom{\binom s2}{\kappa s}p^{\kappa s}
 \le\left(\frac{en}s\right)^{\!s}\left(\frac{esp}{2\kappa}\right)^{\!\kappa s}
 \le\left[e\,(2e)^{-\kappa}\left(\frac sn\right)^{\!\kappa-1}\right]^s ,
\]
where the last step uses \(\kappa\ge e^2np\), so that
\(esp/(2\kappa)\le s/(2en)\). Since \(\kappa\ge2\) and \(\ln(2e)>3/2\), we have
\(1-\kappa\ln(2e)\le-\kappa\), and hence
\[
 \mathbb E[Z_s]\le\exp\!\left(-s\left[\kappa+(\kappa-1)\ln\frac ns\right]\right).
\]
If \(s\le\sqrt n\), then \(\ln(n/s)\ge\frac12\ln n\) and
\(s(\kappa-1)\ge(2\kappa+1)(\kappa-1)\ge2(\gamma+1)\), because
\(\kappa\ge2\gamma+2\). If \(s>\sqrt n\), then
\(s\kappa>\sqrt n\,(2\gamma+2)\ge(\gamma+1)\ln n\), because \(\ln n\le2\sqrt n\). In
both cases the exponent is at most \(-(\gamma+1)\ln n\), which proves the first
claim.

On this event \(\rho<\kappa\). A subgraph of minimum degree at least \(2\kappa\)
would have at least \(\kappa n_H\) edges, so \(d\le2\kappa-1\). Finally, the last
step of the proof of Theorem~\ref{prop:sparsity-relations} uses only that
\(m_H\le\psi n_H\) for every subgraph \(H\), so with \(\kappa\) in place of
\(\psi\) it gives \(\alpha\le\kappa+1\).
\end{proof}

The proof uses only one property of \(G(n,p)\): every fixed set of \(j\) pairs
of vertices consists of edges with probability at most \(p^j\). In the uniform
random graph \(G(n,m)\) with \(n\) vertices and \(m\) edges, which is the model
of Erd\H{o}s and R\'enyi~\cite{ErdosRenyi59}, this probability is
\(\prod_{i<j}(m-i)/(N-i)\le(m/N)^j\) with \(N=\binom n2\). This gives the
following corollary, in which \(np\) becomes the average degree \(2m/n\), up
to the factor \(n/(n-1)\).

\begin{corollary}[Degeneracy of \(G(n,m)\)]\label{cor:sparsity-gnm}
Let \(G\) be chosen uniformly at random among the graphs with \(n\ge2\)
vertices and \(m\) edges, and let
\(\kappa=\max\{\lceil2e^2m/(n-1)\rceil,\ \lceil2\gamma\rceil+2\}\). With high
probability, \(d(G)\le2\kappa-1\) and \(\alpha(G)\le\kappa+1\). Since every graph
has \(d\ge m/n\) and \(\alpha\ge m/(n-1)\), the degeneracy and the arboricity of
a random graph with \(m\ge n\) edges are, with high probability, within a
constant factor of the least values that are possible for its numbers of
vertices and edges.
\end{corollary}

Thus a random graph with \(m=O(n)\) edges has bounded degeneracy with high
probability, and a random graph with \(m=O(n\log^cn)\) edges has degeneracy
\(O(\log^cn)\). For such graphs our bound \(O(n+\alpha^{k-2}m+t)\) is linear in
the sizes of the input and the output, up to a constant or a
polylogarithmic factor.

\bfparagraph{Known sharper results.}
Asymptotically, much more is known than Theorem~\ref{thm:sparsity-gnp}
states. The degeneracy of a graph is the largest \(r\) for which its
\(r\)-core, the largest subgraph of minimum degree at least \(r\), is not
empty. For \(p=c/n\) with \(c\) constant, Pittel, Spencer, and
Wormald~\cite{PittelSW96} determine, for every fixed \(r\ge3\), the threshold
value of \(c\) at which a nonempty \(r\)-core appears in \(G(n,p)\),
following earlier work of \L{}uczak~\cite{Luczak91}, and thereby the typical
value of the degeneracy of \(G(n,c/n)\). Riordan~\cite{Riordan08} gives another
proof by branching processes, which extends to inhomogeneous random graphs.
Gao, P\'erez-Gim\'enez, and Sato~\cite{GaoPS18} show that the arboricity of
\(G(n,p)\) is asymptotic to \(np/2\) whenever \(np\to\infty\). These results
hold with probability tending to one, which is a weaker guarantee than the probability \(1-n^{-\gamma}\) in this section. We state
Theorem~\ref{thm:sparsity-gnp} only because it has an elementary proof, an
explicit polynomially small failure probability, and no assumption on \(p\).
Its constants are far from the true ones, and we did not try to optimize
them.

\bfparagraph{Graphs with given expected degrees.}
Real networks often have degree distributions with heavy tails, which
\(G(n,p)\) does not model. We use a variant of the model of Chung and Lu~\cite{ChungLu02} that has no loops and in which probabilities are capped at one. Here, vertex
\(i\) has a weight \(w_i>0\), and vertices \(i\ne j\) are adjacent independently
with probability
\[
 p_{ij}=\min\{1,\ w_iw_j/W\},\qquad W=\sum_{i=1}^nw_i ,
\]
so that the expected degree of vertex \(i\) is at most \(w_i\). (The original model allows loops, and it restricts the largest weight so that no cap is needed.)
Lemma~\ref{lem:sparsity-maxdeg} gives \(d=O(\max_iw_i+\log n)\), which is useless
when a few weights are large. The next theorem replaces the largest weight
by an upper bound \(D\) on the number of neighbors that a vertex expects among the vertices before it, which are at least as heavy as itself. It is a simple consequence of
Lemma~\ref{lem:sparsity-chernoff}, and its consequences for power-law weights,
in Corollary~\ref{cor:sparsity-powerlaw}, agree with what is known about the
cores and cliques of such graphs, as we explain after the corollary.

\begin{theorem}[Degeneracy with given expected degrees]\label{thm:sparsity-chunglu}
Let \(w_1\ge w_2\ge\cdots\ge w_n>0\), let \(G\) be the random graph with edge
probabilities \(p_{ij}\) as above, and let
\[
 \mu_i=\frac{w_i}W\sum_{j<i}w_j\qquad\text{and}\qquad
 D=\max_{1\le i\le n}\min\{i-1,\ \mu_i\}.
\]
Then \(d(G)\le2D+2(\gamma+1)\ln n\) with high probability.
\end{theorem}
\begin{proof}
Let \(X_i\) be the number of neighbors of vertex \(i\) among the vertices
\(1,\ldots,i-1\). Deleting the vertices in the order \(n,n-1,\ldots,1\) shows
that \(d(G)\le\max_iX_i\). The variable \(X_i\) is a sum of independent
indicators with \(\mathbb E[X_i]=\sum_{j<i}p_{ij}\le\mu_i\), and
\(X_i\le i-1\). If \(i-1\le\mu_i\), then \(X_i\le i-1\le D\). Otherwise
\(\mu_i\le D\), and Lemma~\ref{lem:sparsity-chernoff} with \(\mu=D\) and
\(a=(\gamma+1)\ln n\) gives \(X_i\le D+\sqrt{2aD}+\frac23a\le2D+2a\) except
with probability \(n^{-(\gamma+1)}\). A union bound over the vertices
completes the proof.
\end{proof}

\begin{corollary}[Power-law weights]\label{cor:sparsity-powerlaw}
Let \(c>0\) and \(\beta>2\) be constants, and let \(w_i=c\,(n/i)^{1/(\beta-1)}\)
for \(1\le i\le n\), so that exactly \(\min\{n,\lfloor n(c/x)^{\beta-1}\rfloor\}\) vertices have weight at least \(x\), for every \(x>0\). Put \(A=c\,(\beta-1)/(\beta-2)\).
\begin{enumerate}
\item If \(\beta\ge3\), then \(D\le A\), and \(d(G)\le2A+2(\gamma+1)\ln n=O(\log n)\)
with high probability.
\item If \(2<\beta<3\), then \(D\le A^{(\beta-1)/2}\,n^{(3-\beta)/2}\), so
\(d(G)=O(n^{(3-\beta)/2})\) with high probability. This is tight: with
probability one, the \(\min\{n,\lfloor(c^2/A)^{(\beta-1)/2}\,n^{(3-\beta)/2}\rfloor\}\)
vertices of largest weight form a clique.
\end{enumerate}
\end{corollary}
\begin{proof}
Let \(\tau=1/(\beta-1)\), so that \(0<\tau<1\) and \(A=c/(1-\tau)\). Since
\(w_j\ge c\) for all \(j\), we have \(W\ge cn\). Comparing sums with integrals,
\[
 \sum_{j<i}w_j=cn^\tau\sum_{j<i}j^{-\tau}\le\frac{cn^\tau i^{1-\tau}}{1-\tau}
 \qquad\text{and}\qquad
 W\le cn^\tau\Bigl(1+\int_1^nx^{-\tau}\,dx\Bigr)\le\frac{cn}{1-\tau}=An .
\]
Therefore
\[
 \mu_i\le\frac{c\,(n/i)^\tau}{cn}\cdot\frac{cn^\tau i^{1-\tau}}{1-\tau}
 =A\left(\frac ni\right)^{\!2\tau-1}.
\]
If \(\beta\ge3\), then \(2\tau-1\le0\), so \(\mu_i\le A\) for all \(i\), and
Theorem~\ref{thm:sparsity-chunglu} gives~(1). If \(2<\beta<3\), then
\(0<2\tau-1<1\), and the bound on \(\mu_i\) decreases with \(i\). Let
\(i^*=A^{1/(2\tau)}n^{1-1/(2\tau)}\), which is the solution of
\(i=A(n/i)^{2\tau-1}\). Then \(\min\{i-1,\mu_i\}\le i^*\) for \(i\le i^*\) by the
first term and for \(i>i^*\) by the second, so \(D\le i^*\), and
\(1/(2\tau)=(\beta-1)/2\) and \(1-1/(2\tau)=(3-\beta)/2\). For the clique, if
\(i<j\le N\) then \(w_iw_j\ge w_N^2=c^2(n/N)^{2\tau}\), which is at least
\(An\ge W\), so that \(p_{ij}=1\), as soon as
\(N^{2\tau}\le(c^2/A)\,n^{2\tau-1}\).
\end{proof}

For \(\beta\ge3\), Corollary~\ref{cor:sparsity-powerlaw} bounds the degeneracy
by \(O(\log n)\) with high probability, although the maximum degree is about
\(n^{1/(\beta-1)}\). When \(2<\beta<3\), the vertices of weight about \(\sqrt n\)
or more form a dense subgraph, and the degeneracy is polynomial, although
with the small exponent \((3-\beta)/2<1/2\). For example, it is of order
\(n^{1/4}\) for \(\beta=5/2\). Both regimes are known in the literature on
random graph models of networks. Demaine et al.~\cite{DemaineEtAl19} prove
that the Chung--Lu model and the configuration model, with degree sequences
that satisfy a sparsity condition, produce graphs of bounded expansion with
high probability, which is a stronger property than bounded degeneracy
(Table~\ref{tab:sparsity-parameters}). Riordan~\cite{Riordan08} determines the
thresholds for the \(r\)-cores of a power-law random graph. Dorogovtsev,
Goltsev, and Mendes~\cite{DorogovtsevGM06} show, in the statistical physics
literature, that random networks whose degree distributions have a divergent
second moment contain \(r\)-cores for unboundedly large \(r\). Janson,
\L{}uczak, and Norros~\cite{JansonLN10} show that in a related model the
clique number grows polynomially for weight-tail exponents below two
and is bounded in probability at the critical exponent two.

\bfparagraph{Preferential attachment.}
Heavy-tailed degrees do not by themselves force large degeneracy. In the
preferential attachment model of Barab\'asi and
Albert\citeFull{BarabasiAlbert99}, vertices arrive one at a time, and each new
vertex is joined to \(r\) earlier vertices chosen with probabilities
proportional to their current degrees. Its degree distribution follows a
power law with exponent three~\cite{BollobasRST01}, and its degeneracy is at
most \(r\), for the following simple reason, which uses nothing about how the
neighbors are chosen~\cite{EppsteinLofflerStrash13}.

\begin{theorem}[Graphs grown by attachment]\label{prop:sparsity-attachment}
Let \(G\) be built by adding vertices one at a time, each joined when it is
added to at most \(r\) earlier vertices, by any deterministic or random rule.
Then \(d(G)\le r\) and \(\alpha(G)\le r\).
\end{theorem}
\begin{proof}
In the reverse of the order of insertion, every vertex has at most \(r\)
later neighbors, so \(d(G)\le r\). For the arboricity, number the edges that
each vertex receives when it is added from \(1\) to at most \(r\), and let
\(F_i\) consist of the edges numbered \(i\). Every cycle contains a vertex that
was added after its two neighbors on the cycle, and the two cycle edges at
this vertex have different numbers. So every \(F_i\) is a forest.
\end{proof}

The same argument applies to every growth model in which each new vertex
makes a bounded number of connections. If the process starts from a seed graph \(G_0\) instead of a single vertex, then the same order of deletions, followed by a degeneracy order of \(G_0\), shows that \(d\le\max\{r,d(G_0)\}\). Bounded degeneracy is the right
notion here: Demaine et al.~\cite{DemaineEtAl19} show that the
Barab\'asi--Albert model does not have bounded expansion for the parameters that they consider, although its
degeneracy is bounded. (This can depend on the parameters. For example, if \(r=1\) and the process starts from a tree, then every graph that it produces is a tree, and trees have bounded expansion.) For fixed \(r\), the attachment bound gives
\(m\le rn\) and \(\alpha\le r\), so our listing time for the patterns
covered by Theorem~\ref{thm:six} is \(O(n+t)\).

% graphlets.tex -- input after \appendix in wads_main.tex.
% The catalog numbers below are local to six vertices. The coordinates
% and edge lists are independent drawings of the isomorphism classes.
\clearpage
\section{The 112 six-vertex graphlets}\label{app:graphlets-six}
Figure~\ref{fig:graphlets-six} follows the numbering of the six-vertex catalog of
Cvetkovi{\'c} and Petri{\'c}~\cite[Table~1]{CvetkovicPetric84}
and uses the same colors and symbols as Figure~\ref{fig:graphlets}.

\begingroup
\setlength{\intextsep}{6pt}
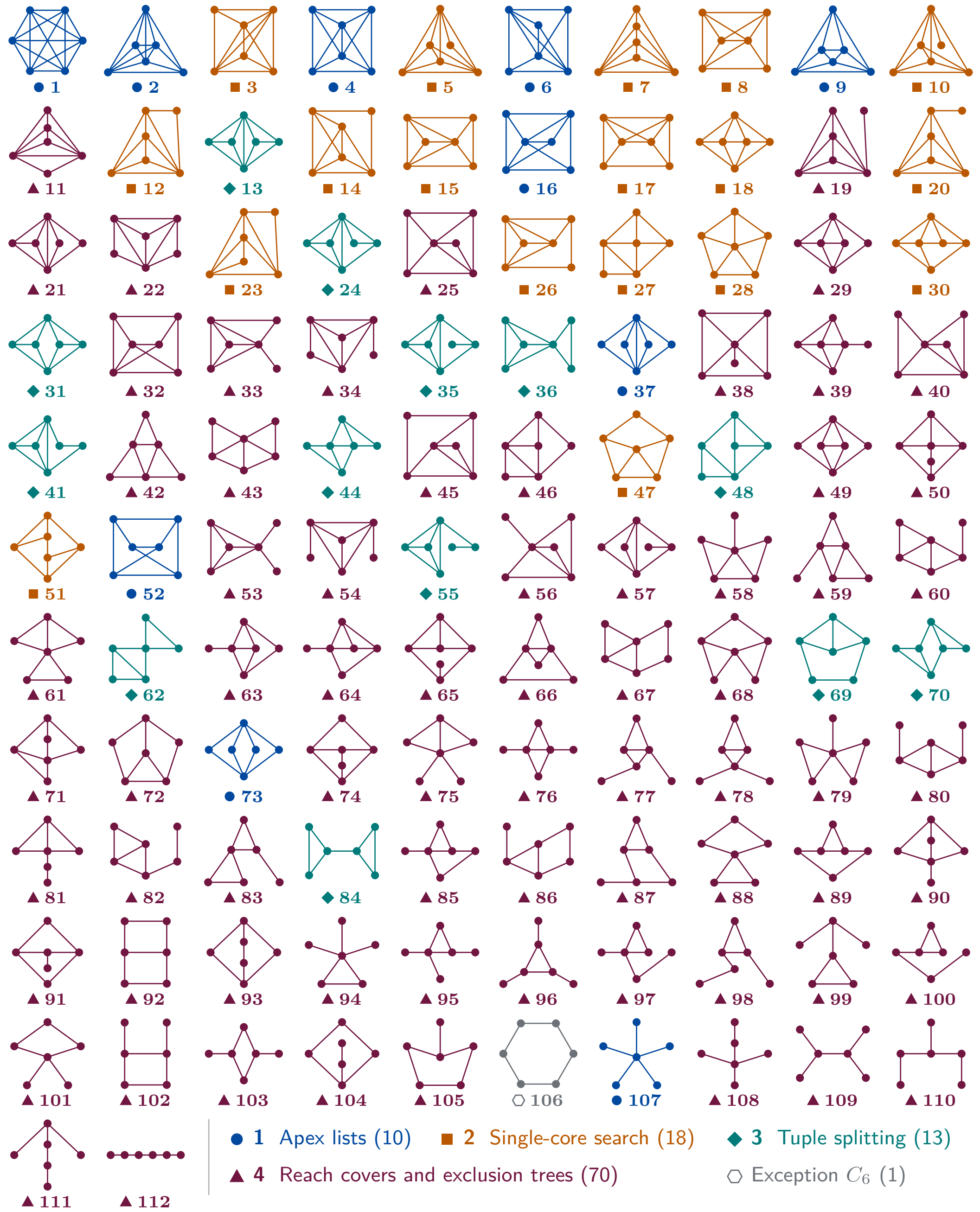
\begin{figure}[!ht]
\centering
% Same four colors and markers as in figs/graphlets-tikz.tex.
\definecolor{sixIdea1}{HTML}{00499F}
\definecolor{sixIdea2}{HTML}{B95800}
\definecolor{sixIdea3}{HTML}{007B7A}
\definecolor{sixIdea4}{HTML}{711541}
\definecolor{sixIdea0}{HTML}{6C7178}
\begin{tikzpicture}[x=1mm,y=1mm,line width=.50pt,line cap=round,line join=round,
  pics/sixkey1/.style={code={\fill (0,0) circle[radius=.70mm];}},
  pics/sixkey2/.style={code={\fill (-.65,-.65) rectangle (.65,.65);}},
  pics/sixkey3/.style={code={\fill (0,.91)--(.91,0)--(0,-.91)--(-.91,0)--cycle;}},
  pics/sixkey4/.style={code={\fill (0,.88)--(.87,-.67)--(-.87,-.67)--cycle;}},
  pics/sixkey0/.style={code={\draw[line width=.53pt] (0:.85)--(60:.85)--(120:.85)
    --(180:.85)--(240:.85)--(300:.85)--cycle;}}]
% Arguments: catalog number, first applicable idea (0 for C6),
% coordinates of a,b,c,d,e,f, and the edge list.
\newcommand{\sixGraph}[4]{%
  \pgfmathsetmacro{\sixX}{14*mod(#1-1,10)}%
  \pgfmathsetmacro{\sixY}{-14.45*floor((#1-1)/10)}%
  \begin{scope}[shift={(\sixX,\sixY)},color=sixIdea#2]
    \path #3;
    \draw #4;
    \foreach \v in {a,b,c,d,e,f}{\fill (\v) circle[radius=.57mm];}
    \node[font=\scriptsize\bfseries,inner sep=0pt] (id) at (1.17,-6.65) {#1};
    \pic at ([xshift=-1.52mm]id.west) {sixkey#2};
  \end{scope}}

% 15 edges
\sixGraph{1}{1}
  {(2.5,4.33) coordinate (a) (5,0) coordinate (b) (2.5,-4.33) coordinate (c) (-2.5,-4.33) coordinate (d) (-5,0) coordinate (e) (-2.5,4.33) coordinate (f)}
  {(a)--(b) (a)--(c) (a)--(d) (a)--(e) (a)--(f) (b)--(c) (b)--(d) (b)--(e) (b)--(f) (c)--(d) (c)--(e) (c)--(f) (d)--(e) (d)--(f) (e)--(f)}

% 14 edges
\sixGraph{2}{1}
  {(-5.38,-4.53) coordinate (a) (0,4.53) coordinate (b) (0,-2.98) coordinate (c) (1.45,-0.67) coordinate (d) (5.38,-4.53) coordinate (e) (-1.45,-0.67) coordinate (f)}
  {(a)--(b) (a)--(c) (a)--(d) (a)--(e) (a)--(f) (b)--(c) (b)--(d) (b)--(e) (b)--(f) (c)--(d) (c)--(e) (c)--(f) (d)--(e) (d)--(f)}

% 13 edges
\sixGraph{3}{2}
  {(-4.2,-4.4) coordinate (a) (4.2,4.4) coordinate (b) (0,2.2) coordinate (c) (4.2,-4.4) coordinate (d) (0,-2.2) coordinate (e) (-4.2,4.4) coordinate (f)}
  {(a)--(b) (a)--(c) (a)--(d) (a)--(e) (a)--(f) (b)--(c) (b)--(d) (b)--(e) (b)--(f) (c)--(d) (c)--(e) (c)--(f) (d)--(e)}
\sixGraph{4}{1}
  {(0,-2.2) coordinate (a) (0,2.2) coordinate (b) (-4.2,-4.4) coordinate (c) (4.2,4.4) coordinate (d) (4.2,-4.4) coordinate (e) (-4.2,4.4) coordinate (f)}
  {(a)--(b) (a)--(c) (a)--(d) (a)--(e) (a)--(f) (b)--(c) (b)--(d) (b)--(e) (b)--(f) (c)--(e) (c)--(f) (d)--(e) (d)--(f)}

% 12 edges
\sixGraph{5}{2}
  {(5.38,-4.53) coordinate (a) (0,4.53) coordinate (b) (-5.38,-4.53) coordinate (c) (0,-2.98) coordinate (d) (-1.45,-0.67) coordinate (e) (1.45,-0.67) coordinate (f)}
  {(a)--(b) (a)--(c) (a)--(d) (a)--(e) (a)--(f) (b)--(c) (b)--(d) (b)--(e) (b)--(f) (c)--(d) (c)--(e) (d)--(e)}
\sixGraph{6}{1}
  {(4.2,-4.4) coordinate (a) (-4.2,4.4) coordinate (b) (0,-2.2) coordinate (c) (-4.2,-4.4) coordinate (d) (4.2,4.4) coordinate (e) (0,2.2) coordinate (f)}
  {(a)--(b) (a)--(c) (a)--(d) (a)--(e) (a)--(f) (b)--(c) (b)--(d) (b)--(e) (b)--(f) (c)--(d) (c)--(e) (c)--(f)}
\sixGraph{7}{2}
  {(-5.45,-4.5) coordinate (a) (5.45,-4.5) coordinate (b) (0,-0.24) coordinate (c) (0,2.03) coordinate (d) (0,4.5) coordinate (e) (0,-2.45) coordinate (f)}
  {(a)--(b) (a)--(c) (a)--(d) (a)--(e) (a)--(f) (b)--(c) (b)--(d) (b)--(e) (b)--(f) (c)--(d) (c)--(f) (d)--(e)}
\sixGraph{8}{2}
  {(1.9,0) coordinate (a) (4.6,4) coordinate (b) (-4.6,-4) coordinate (c) (-4.6,4) coordinate (d) (-1.9,0) coordinate (e) (4.6,-4) coordinate (f)}
  {(a)--(b) (a)--(c) (a)--(d) (a)--(e) (a)--(f) (b)--(d) (b)--(e) (b)--(f) (c)--(d) (c)--(e) (c)--(f) (d)--(e)}
\sixGraph{9}{1}
  {(-5.4,-4.45) coordinate (a) (1.59,-1.35) coordinate (b) (5.4,-4.45) coordinate (c) (-1.59,-1.35) coordinate (d) (0,4.45) coordinate (e) (0,-3.05) coordinate (f)}
  {(a)--(c) (a)--(d) (a)--(e) (a)--(f) (b)--(c) (b)--(d) (b)--(e) (b)--(f) (c)--(e) (c)--(f) (d)--(e) (d)--(f)}

% 11 edges
\sixGraph{10}{2}
  {(0,4.53) coordinate (a) (-5.38,-4.53) coordinate (b) (5.38,-4.53) coordinate (c) (0,-2.98) coordinate (d) (-1.45,-0.67) coordinate (e) (1.45,-0.67) coordinate (f)}
  {(a)--(b) (a)--(c) (a)--(d) (a)--(e) (a)--(f) (b)--(c) (b)--(d) (b)--(e) (c)--(d) (c)--(e) (d)--(e)}
\sixGraph{11}{4}
  {(-4.92,-1.98) coordinate (a) (4.92,-1.98) coordinate (b) (0,1.99) coordinate (c) (0,4.52) coordinate (d) (0,0) coordinate (e) (0,-4.52) coordinate (f)}
  {(a)--(b) (a)--(c) (a)--(d) (a)--(e) (a)--(f) (b)--(c) (b)--(d) (b)--(e) (b)--(f) (c)--(d) (c)--(e)}
\sixGraph{12}{2}
  {(4.88,-4.45) coordinate (a) (0,4.45) coordinate (b) (-4.88,-4.45) coordinate (c) (0,0.81) coordinate (d) (0,-2.62) coordinate (e) (4.43,4.45) coordinate (f)}
  {(a)--(b) (a)--(c) (a)--(d) (a)--(e) (a)--(f) (b)--(c) (b)--(d) (b)--(f) (c)--(d) (c)--(e) (d)--(e)}
\sixGraph{13}{3}
  {(0,3.8) coordinate (a) (0,-3.8) coordinate (b) (-5,0) coordinate (c) (5,0) coordinate (d) (1.7,0) coordinate (e) (-1.7,0) coordinate (f)}
  {(a)--(b) (a)--(c) (a)--(d) (a)--(e) (a)--(f) (b)--(c) (b)--(d) (b)--(e) (b)--(f) (c)--(f) (d)--(e)}
\sixGraph{14}{2}
  {(4.2,-4.4) coordinate (a) (-4.2,4.4) coordinate (b) (-4.2,-4.4) coordinate (c) (0,-2.2) coordinate (d) (0,2.2) coordinate (e) (4.2,4.4) coordinate (f)}
  {(a)--(c) (a)--(d) (a)--(e) (a)--(f) (b)--(c) (b)--(d) (b)--(e) (b)--(f) (c)--(d) (c)--(e) (d)--(e)}
\sixGraph{15}{2}
  {(2.1,0) coordinate (a) (-4.7,3.45) coordinate (b) (-4.7,-3.45) coordinate (c) (4.7,-3.45) coordinate (d) (4.7,3.45) coordinate (e) (-2.1,0) coordinate (f)}
  {(a)--(b) (a)--(c) (a)--(d) (a)--(e) (a)--(f) (b)--(c) (b)--(e) (b)--(f) (c)--(d) (c)--(f) (d)--(e)}
\sixGraph{16}{1}
  {(-1.9,0) coordinate (a) (4.6,4) coordinate (b) (-4.6,-4) coordinate (c) (-4.6,4) coordinate (d) (4.6,-4) coordinate (e) (1.9,0) coordinate (f)}
  {(a)--(b) (a)--(c) (a)--(d) (a)--(e) (a)--(f) (b)--(d) (b)--(e) (b)--(f) (c)--(d) (c)--(e) (c)--(f)}
\sixGraph{17}{2}
  {(-4.7,3.45) coordinate (a) (-2.1,0) coordinate (b) (4.7,-3.45) coordinate (c) (4.7,3.45) coordinate (d) (2.1,0) coordinate (e) (-4.7,-3.45) coordinate (f)}
  {(a)--(b) (a)--(d) (a)--(e) (a)--(f) (b)--(d) (b)--(e) (b)--(f) (c)--(d) (c)--(e) (c)--(f) (d)--(e)}
\sixGraph{18}{2}
  {(0,3.8) coordinate (a) (0,-3.8) coordinate (b) (-1.7,0) coordinate (c) (1.7,0) coordinate (d) (5,0) coordinate (e) (-5,0) coordinate (f)}
  {(a)--(c) (a)--(d) (a)--(e) (a)--(f) (b)--(c) (b)--(d) (b)--(e) (b)--(f) (c)--(d) (c)--(f) (d)--(e)}

% 10 edges
\sixGraph{19}{4}
  {(4.88,-4.45) coordinate (a) (-4.88,-4.45) coordinate (b) (0,0.81) coordinate (c) (0,-2.62) coordinate (d) (0,4.45) coordinate (e) (4.43,4.45) coordinate (f)}
  {(a)--(b) (a)--(c) (a)--(d) (a)--(e) (a)--(f) (b)--(c) (b)--(d) (b)--(e) (c)--(d) (c)--(e)}
\sixGraph{20}{2}
  {(0,4.45) coordinate (a) (-4.88,-4.45) coordinate (b) (4.88,-4.45) coordinate (c) (0,0.81) coordinate (d) (0,-2.62) coordinate (e) (4.43,4.45) coordinate (f)}
  {(a)--(b) (a)--(c) (a)--(d) (a)--(f) (b)--(c) (b)--(d) (b)--(e) (c)--(d) (c)--(e) (d)--(e)}
\sixGraph{21}{4}
  {(0,3.8) coordinate (a) (0,-3.8) coordinate (b) (-5,0) coordinate (c) (-1.7,0) coordinate (d) (5,0) coordinate (e) (1.7,0) coordinate (f)}
  {(a)--(b) (a)--(c) (a)--(d) (a)--(e) (a)--(f) (b)--(c) (b)--(d) (b)--(e) (b)--(f) (c)--(d)}
\sixGraph{22}{4}
  {(0,-3.5) coordinate (a) (-4.5,3.5) coordinate (b) (4.5,3.5) coordinate (c) (0,1) coordinate (d) (4.5,-1.5) coordinate (e) (-4.5,-1.5) coordinate (f)}
  {(a)--(b) (a)--(c) (a)--(d) (a)--(e) (a)--(f) (b)--(c) (b)--(d) (b)--(f) (c)--(d) (c)--(e)}
\sixGraph{23}{2}
  {(-4.88,-4.45) coordinate (a) (0,0.81) coordinate (b) (4.88,-4.45) coordinate (c) (0,4.45) coordinate (d) (4.43,4.45) coordinate (e) (0,-2.62) coordinate (f)}
  {(a)--(b) (a)--(c) (a)--(d) (a)--(f) (b)--(c) (b)--(d) (b)--(f) (c)--(d) (c)--(e) (d)--(e)}
\sixGraph{24}{3}
  {(0,3.8) coordinate (a) (5,0) coordinate (b) (0,-3.8) coordinate (c) (-5,0) coordinate (d) (-1.7,0) coordinate (e) (1.7,0) coordinate (f)}
  {(a)--(b) (a)--(c) (a)--(d) (a)--(e) (a)--(f) (b)--(c) (b)--(f) (c)--(d) (c)--(e) (d)--(e)}
\sixGraph{25}{4}
  {(-0.9,0) coordinate (a) (4.7,-4.3) coordinate (b) (-4.7,4.3) coordinate (c) (-4.7,-4.3) coordinate (d) (4.7,4.3) coordinate (e) (2.25,0) coordinate (f)}
  {(a)--(b) (a)--(c) (a)--(d) (a)--(e) (a)--(f) (b)--(d) (b)--(e) (b)--(f) (c)--(d) (c)--(e)}
\sixGraph{26}{2}
  {(-4.7,-3.45) coordinate (a) (4.7,3.45) coordinate (b) (-4.7,3.45) coordinate (c) (2.1,0) coordinate (d) (-2.1,0) coordinate (e) (4.7,-3.45) coordinate (f)}
  {(a)--(c) (a)--(d) (a)--(e) (a)--(f) (b)--(c) (b)--(d) (b)--(f) (c)--(d) (c)--(e) (d)--(e)}
\sixGraph{27}{2}
  {(-4.7,0) coordinate (a) (0,-4.4) coordinate (b) (0,0) coordinate (c) (4.7,0) coordinate (d) (0,4.4) coordinate (e) (-4.7,-4.4) coordinate (f)}
  {(a)--(b) (a)--(c) (a)--(e) (a)--(f) (b)--(c) (b)--(d) (b)--(f) (c)--(d) (c)--(e) (d)--(e)}
\sixGraph{28}{2}
  {(0,-0.48) coordinate (a) (0,4.5) coordinate (b) (2.93,-4.5) coordinate (c) (-2.93,-4.5) coordinate (d) (-4.74,1.06) coordinate (e) (4.74,1.06) coordinate (f)}
  {(a)--(b) (a)--(c) (a)--(d) (a)--(e) (a)--(f) (b)--(e) (b)--(f) (c)--(d) (c)--(f) (d)--(e)}
\sixGraph{29}{4}
  {(0,3.8) coordinate (a) (0,-3.8) coordinate (b) (-1.7,0) coordinate (c) (-5,0) coordinate (d) (1.7,0) coordinate (e) (5,0) coordinate (f)}
  {(a)--(c) (a)--(d) (a)--(e) (a)--(f) (b)--(c) (b)--(d) (b)--(e) (b)--(f) (c)--(d) (c)--(e)}
\sixGraph{30}{2}
  {(0,3.8) coordinate (a) (-1.7,0) coordinate (b) (0,-3.8) coordinate (c) (5,0) coordinate (d) (1.7,0) coordinate (e) (-5,0) coordinate (f)}
  {(a)--(b) (a)--(d) (a)--(e) (a)--(f) (b)--(c) (b)--(e) (b)--(f) (c)--(d) (c)--(f) (d)--(e)}
\sixGraph{31}{3}
  {(0,3.8) coordinate (a) (0,-3.8) coordinate (b) (-5,0) coordinate (c) (5,0) coordinate (d) (1.7,0) coordinate (e) (-1.7,0) coordinate (f)}
  {(a)--(c) (a)--(d) (a)--(e) (a)--(f) (b)--(c) (b)--(d) (b)--(e) (b)--(f) (c)--(f) (d)--(e)}
\sixGraph{32}{4}
  {(-4.6,-4) coordinate (a) (-1.9,0) coordinate (b) (4.6,4) coordinate (c) (-4.6,4) coordinate (d) (4.6,-4) coordinate (e) (1.9,0) coordinate (f)}
  {(a)--(b) (a)--(d) (a)--(e) (a)--(f) (b)--(d) (b)--(e) (b)--(f) (c)--(d) (c)--(e) (c)--(f)}

% 9 edges
\sixGraph{33}{4}
  {(2.1,0) coordinate (a) (-4.7,3.45) coordinate (b) (-4.7,-3.45) coordinate (c) (-2.1,0) coordinate (d) (4.7,3.45) coordinate (e) (4.7,-3.45) coordinate (f)}
  {(a)--(b) (a)--(c) (a)--(d) (a)--(e) (a)--(f) (b)--(c) (b)--(d) (b)--(e) (c)--(d)}
\sixGraph{34}{4}
  {(4.5,3.5) coordinate (a) (-4.5,3.5) coordinate (b) (0,-3.5) coordinate (c) (0,1) coordinate (d) (-4.5,-1.5) coordinate (e) (4.5,-1.5) coordinate (f)}
  {(a)--(b) (a)--(c) (a)--(d) (a)--(f) (b)--(c) (b)--(d) (b)--(e) (c)--(d) (c)--(e)}
\sixGraph{35}{3}
  {(5,0) coordinate (a) (0,3.8) coordinate (b) (0,-3.8) coordinate (c) (-5,0) coordinate (d) (-1.7,0) coordinate (e) (1.7,0) coordinate (f)}
  {(a)--(b) (a)--(c) (a)--(f) (b)--(c) (b)--(d) (b)--(e) (c)--(d) (c)--(e) (d)--(e)}
\sixGraph{36}{3}
  {(2.1,0) coordinate (a) (4.7,3.45) coordinate (b) (-4.7,3.45) coordinate (c) (-4.7,-3.45) coordinate (d) (-2.1,0) coordinate (e) (4.7,-3.45) coordinate (f)}
  {(a)--(b) (a)--(c) (a)--(d) (a)--(e) (a)--(f) (b)--(f) (c)--(d) (c)--(e) (d)--(e)}
\sixGraph{37}{1}
  {(0,3.8) coordinate (a) (0,-3.8) coordinate (b) (-5,0) coordinate (c) (5,0) coordinate (d) (-1.7,0) coordinate (e) (1.7,0) coordinate (f)}
  {(a)--(b) (a)--(c) (a)--(d) (a)--(e) (a)--(f) (b)--(c) (b)--(d) (b)--(e) (b)--(f)}
\sixGraph{38}{4}
  {(0,0) coordinate (a) (-4.65,-4.46) coordinate (b) (4.65,4.46) coordinate (c) (4.65,-4.46) coordinate (d) (-4.65,4.46) coordinate (e) (0,-2.67) coordinate (f)}
  {(a)--(b) (a)--(c) (a)--(d) (a)--(e) (a)--(f) (b)--(d) (b)--(e) (c)--(d) (c)--(e)}
\sixGraph{39}{4}
  {(1.7,0) coordinate (a) (-1.7,0) coordinate (b) (-5,0) coordinate (c) (0,3.8) coordinate (d) (0,-3.8) coordinate (e) (5,0) coordinate (f)}
  {(a)--(b) (a)--(d) (a)--(e) (a)--(f) (b)--(c) (b)--(d) (b)--(e) (c)--(d) (c)--(e)}
\sixGraph{40}{4}
  {(-0.9,0) coordinate (a) (4.7,-4.3) coordinate (b) (-4.7,-4.3) coordinate (c) (-4.7,4.3) coordinate (d) (4.7,4.3) coordinate (e) (2.25,0) coordinate (f)}
  {(a)--(b) (a)--(c) (a)--(d) (a)--(e) (a)--(f) (b)--(c) (b)--(e) (b)--(f) (c)--(d)}
\sixGraph{41}{3}
  {(0,3.8) coordinate (a) (5,0) coordinate (b) (0,-3.8) coordinate (c) (-5,0) coordinate (d) (-1.7,0) coordinate (e) (1.7,0) coordinate (f)}
  {(a)--(c) (a)--(d) (a)--(e) (a)--(f) (b)--(c) (b)--(f) (c)--(d) (c)--(e) (d)--(e)}
\sixGraph{42}{4}
  {(-1.8,0.18) coordinate (a) (1.8,0.18) coordinate (b) (0,-4.45) coordinate (c) (5.1,-4.45) coordinate (d) (-5.1,-4.45) coordinate (e) (0,4.45) coordinate (f)}
  {(a)--(b) (a)--(c) (a)--(e) (a)--(f) (b)--(c) (b)--(d) (b)--(f) (c)--(d) (c)--(e)}
\sixGraph{43}{4}
  {(0,1) coordinate (a) (-4.5,-1.5) coordinate (b) (4.5,-1.5) coordinate (c) (0,-3.5) coordinate (d) (4.5,3.5) coordinate (e) (-4.5,3.5) coordinate (f)}
  {(a)--(b) (a)--(c) (a)--(d) (a)--(e) (a)--(f) (b)--(d) (b)--(f) (c)--(d) (c)--(e)}
\sixGraph{44}{3}
  {(-1.7,0) coordinate (a) (0,-3.8) coordinate (b) (1.7,0) coordinate (c) (0,3.8) coordinate (d) (5,0) coordinate (e) (-5,0) coordinate (f)}
  {(a)--(b) (a)--(c) (a)--(d) (a)--(f) (b)--(c) (b)--(f) (c)--(d) (c)--(e) (d)--(e)}
\sixGraph{45}{4}
  {(4.7,-4.3) coordinate (a) (-0.9,0) coordinate (b) (-4.7,4.3) coordinate (c) (-4.7,-4.3) coordinate (d) (4.7,4.3) coordinate (e) (2.25,0) coordinate (f)}
  {(a)--(b) (a)--(d) (a)--(e) (a)--(f) (b)--(d) (b)--(e) (b)--(f) (c)--(d) (c)--(e)}
\sixGraph{46}{4}
  {(0,-4.4) coordinate (a) (-4.7,0) coordinate (b) (0,4.4) coordinate (c) (0,0) coordinate (d) (4.7,0) coordinate (e) (-4.7,-4.4) coordinate (f)}
  {(a)--(b) (a)--(d) (a)--(e) (a)--(f) (b)--(c) (b)--(d) (b)--(f) (c)--(d) (c)--(e)}
\sixGraph{47}{2}
  {(4.74,1.06) coordinate (a) (-4.74,1.06) coordinate (b) (0,-0.48) coordinate (c) (-2.93,-4.5) coordinate (d) (2.93,-4.5) coordinate (e) (0,4.5) coordinate (f)}
  {(a)--(c) (a)--(e) (a)--(f) (b)--(c) (b)--(d) (b)--(f) (c)--(d) (c)--(e) (d)--(e)}
\sixGraph{48}{3}
  {(0,-4.4) coordinate (a) (-4.7,0) coordinate (b) (0,4.4) coordinate (c) (4.7,0) coordinate (d) (0,0) coordinate (e) (-4.7,-4.4) coordinate (f)}
  {(a)--(b) (a)--(d) (a)--(e) (a)--(f) (b)--(c) (b)--(f) (c)--(d) (c)--(e) (d)--(e)}
\sixGraph{49}{4}
  {(0,3.8) coordinate (a) (0,-3.8) coordinate (b) (-1.7,0) coordinate (c) (1.7,0) coordinate (d) (-5,0) coordinate (e) (5,0) coordinate (f)}
  {(a)--(c) (a)--(d) (a)--(e) (a)--(f) (b)--(c) (b)--(d) (b)--(e) (b)--(f) (c)--(d)}
\sixGraph{50}{4}
  {(0,0) coordinate (a) (0,-4.5) coordinate (b) (0,4.5) coordinate (c) (-4.5,0) coordinate (d) (4.5,0) coordinate (e) (0,-2.25) coordinate (f)}
  {(a)--(c) (a)--(d) (a)--(e) (a)--(f) (b)--(d) (b)--(e) (b)--(f) (c)--(d) (c)--(e)}
\sixGraph{51}{2}
  {(-4.75,0) coordinate (a) (4.75,0) coordinate (b) (0,-1.5) coordinate (c) (0,1.5) coordinate (d) (0,4.5) coordinate (e) (0,-4.5) coordinate (f)}
  {(a)--(d) (a)--(e) (a)--(f) (b)--(c) (b)--(e) (b)--(f) (c)--(d) (c)--(f) (d)--(e)}
\sixGraph{52}{1}
  {(-4.6,4) coordinate (a) (4.6,-4) coordinate (b) (1.9,0) coordinate (c) (4.6,4) coordinate (d) (-4.6,-4) coordinate (e) (-1.9,0) coordinate (f)}
  {(a)--(d) (a)--(e) (a)--(f) (b)--(d) (b)--(e) (b)--(f) (c)--(d) (c)--(e) (c)--(f)}

% 8 edges
\sixGraph{53}{4}
  {(2.1,0) coordinate (a) (-4.7,3.45) coordinate (b) (-4.7,-3.45) coordinate (c) (-2.1,0) coordinate (d) (4.7,3.45) coordinate (e) (4.7,-3.45) coordinate (f)}
  {(a)--(b) (a)--(c) (a)--(d) (a)--(e) (a)--(f) (b)--(c) (b)--(d) (c)--(d)}
\sixGraph{54}{4}
  {(-4.5,3.5) coordinate (a) (4.5,3.5) coordinate (b) (0,1) coordinate (c) (0,-3.5) coordinate (d) (4.5,-1.5) coordinate (e) (-4.5,-1.5) coordinate (f)}
  {(a)--(b) (a)--(c) (a)--(d) (a)--(f) (b)--(c) (b)--(d) (b)--(e) (c)--(d)}
\sixGraph{55}{3}
  {(5,0) coordinate (a) (0,3.8) coordinate (b) (-5,0) coordinate (c) (0,-3.8) coordinate (d) (-1.7,0) coordinate (e) (1.7,0) coordinate (f)}
  {(a)--(b) (a)--(f) (b)--(c) (b)--(d) (b)--(e) (c)--(d) (c)--(e) (d)--(e)}
\sixGraph{56}{4}
  {(-0.9,0) coordinate (a) (4.7,-4.3) coordinate (b) (-4.7,-4.3) coordinate (c) (4.7,4.3) coordinate (d) (2.25,0) coordinate (e) (-4.7,4.3) coordinate (f)}
  {(a)--(b) (a)--(c) (a)--(d) (a)--(e) (a)--(f) (b)--(c) (b)--(d) (b)--(e)}
\sixGraph{57}{4}
  {(0,3.8) coordinate (a) (0,-3.8) coordinate (b) (5,0) coordinate (c) (1.7,0) coordinate (d) (-5,0) coordinate (e) (-1.7,0) coordinate (f)}
  {(a)--(b) (a)--(c) (a)--(e) (a)--(f) (b)--(c) (b)--(e) (b)--(f) (c)--(d)}
\sixGraph{58}{4}
  {(0,-0.48) coordinate (a) (2.93,-4.5) coordinate (b) (-2.93,-4.5) coordinate (c) (-4.74,1.06) coordinate (d) (4.74,1.06) coordinate (e) (0,4.5) coordinate (f)}
  {(a)--(b) (a)--(c) (a)--(d) (a)--(e) (a)--(f) (b)--(c) (b)--(e) (c)--(d)}
\sixGraph{59}{4}
  {(-1.8,0.18) coordinate (a) (1.8,0.18) coordinate (b) (0,-4.45) coordinate (c) (5.1,-4.45) coordinate (d) (0,4.45) coordinate (e) (-5.1,-4.45) coordinate (f)}
  {(a)--(b) (a)--(c) (a)--(e) (a)--(f) (b)--(c) (b)--(d) (b)--(e) (c)--(d)}
\sixGraph{60}{4}
  {(4.5,-1.5) coordinate (a) (0,1) coordinate (b) (-4.5,-1.5) coordinate (c) (0,-3.5) coordinate (d) (-4.5,3.5) coordinate (e) (4.5,3.5) coordinate (f)}
  {(a)--(b) (a)--(d) (a)--(f) (b)--(c) (b)--(d) (b)--(e) (c)--(d) (c)--(e)}
\sixGraph{61}{4}
  {(0,-0.48) coordinate (a) (0,4.5) coordinate (b) (2.93,-4.5) coordinate (c) (-2.93,-4.5) coordinate (d) (4.74,1.06) coordinate (e) (-4.74,1.06) coordinate (f)}
  {(a)--(b) (a)--(c) (a)--(d) (a)--(e) (a)--(f) (b)--(e) (b)--(f) (c)--(d)}
\sixGraph{62}{3}
  {(0,0) coordinate (a) (4.7,0) coordinate (b) (-4.7,0) coordinate (c) (0,-4.4) coordinate (d) (-4.7,-4.4) coordinate (e) (0,4.4) coordinate (f)}
  {(a)--(b) (a)--(c) (a)--(d) (a)--(f) (b)--(f) (c)--(d) (c)--(e) (d)--(e)}
\sixGraph{63}{4}
  {(-1.7,0) coordinate (a) (0,3.8) coordinate (b) (0,-3.8) coordinate (c) (1.7,0) coordinate (d) (5,0) coordinate (e) (-5,0) coordinate (f)}
  {(a)--(b) (a)--(c) (a)--(d) (a)--(f) (b)--(d) (b)--(e) (c)--(d) (c)--(e)}
\sixGraph{64}{4}
  {(-1.7,0) coordinate (a) (5,0) coordinate (b) (0,3.8) coordinate (c) (1.7,0) coordinate (d) (0,-3.8) coordinate (e) (-5,0) coordinate (f)}
  {(a)--(c) (a)--(d) (a)--(e) (a)--(f) (b)--(c) (b)--(d) (b)--(e) (c)--(d)}
\sixGraph{65}{4}
  {(0,-4.5) coordinate (a) (0,4.5) coordinate (b) (0,0) coordinate (c) (-4.5,0) coordinate (d) (4.5,0) coordinate (e) (0,-2.25) coordinate (f)}
  {(a)--(d) (a)--(e) (a)--(f) (b)--(c) (b)--(d) (b)--(e) (c)--(d) (c)--(e)}
\sixGraph{66}{4}
  {(-1.8,-0.02) coordinate (a) (1.8,-0.02) coordinate (b) (5,-4.47) coordinate (c) (-5,-4.47) coordinate (d) (0,4.47) coordinate (e) (0,-2.38) coordinate (f)}
  {(a)--(b) (a)--(d) (a)--(e) (a)--(f) (b)--(c) (b)--(e) (b)--(f) (c)--(d)}
\sixGraph{67}{4}
  {(0,1) coordinate (a) (-4.5,-1.5) coordinate (b) (4.5,-1.5) coordinate (c) (0,-3.5) coordinate (d) (4.5,3.5) coordinate (e) (-4.5,3.5) coordinate (f)}
  {(a)--(b) (a)--(d) (a)--(e) (a)--(f) (b)--(d) (b)--(f) (c)--(d) (c)--(e)}
\sixGraph{68}{4}
  {(0,-0.48) coordinate (a) (4.74,1.06) coordinate (b) (-4.74,1.06) coordinate (c) (0,4.5) coordinate (d) (-2.93,-4.5) coordinate (e) (2.93,-4.5) coordinate (f)}
  {(a)--(b) (a)--(c) (a)--(e) (a)--(f) (b)--(d) (b)--(f) (c)--(d) (c)--(e)}
\sixGraph{69}{3}
  {(4.74,1.06) coordinate (a) (-2.93,-4.5) coordinate (b) (-4.74,1.06) coordinate (c) (0,4.5) coordinate (d) (0,-0.48) coordinate (e) (2.93,-4.5) coordinate (f)}
  {(a)--(d) (a)--(e) (a)--(f) (b)--(c) (b)--(f) (c)--(d) (c)--(e) (d)--(e)}
\sixGraph{70}{3}
  {(0,3.8) coordinate (a) (1.7,0) coordinate (b) (0,-3.8) coordinate (c) (-1.7,0) coordinate (d) (-5,0) coordinate (e) (5,0) coordinate (f)}
  {(a)--(b) (a)--(d) (a)--(f) (b)--(c) (b)--(f) (c)--(d) (c)--(e) (d)--(e)}
\sixGraph{71}{4}
  {(0,-1.5) coordinate (a) (0,4.5) coordinate (b) (-4.75,0) coordinate (c) (0,-4.5) coordinate (d) (4.75,0) coordinate (e) (0,1.5) coordinate (f)}
  {(a)--(c) (a)--(d) (a)--(e) (a)--(f) (b)--(c) (b)--(e) (b)--(f) (c)--(d)}
\sixGraph{72}{4}
  {(0,4.5) coordinate (a) (2.93,-4.5) coordinate (b) (-2.93,-4.5) coordinate (c) (0,-0.48) coordinate (d) (-4.74,1.06) coordinate (e) (4.74,1.06) coordinate (f)}
  {(a)--(d) (a)--(e) (a)--(f) (b)--(c) (b)--(d) (b)--(f) (c)--(d) (c)--(e)}
\sixGraph{73}{1}
  {(0,3.8) coordinate (a) (0,-3.8) coordinate (b) (-5,0) coordinate (c) (5,0) coordinate (d) (-1.7,0) coordinate (e) (1.7,0) coordinate (f)}
  {(a)--(c) (a)--(d) (a)--(e) (a)--(f) (b)--(c) (b)--(d) (b)--(e) (b)--(f)}
\sixGraph{74}{4}
  {(0,-4.5) coordinate (a) (0,0) coordinate (b) (0,4.5) coordinate (c) (-4.5,0) coordinate (d) (4.5,0) coordinate (e) (0,-2.25) coordinate (f)}
  {(a)--(d) (a)--(e) (a)--(f) (b)--(d) (b)--(e) (b)--(f) (c)--(d) (c)--(e)}

% 7 edges
\sixGraph{75}{4}
  {(0,-0.48) coordinate (a) (0,4.5) coordinate (b) (4.74,1.06) coordinate (c) (-4.74,1.06) coordinate (d) (2.93,-4.5) coordinate (e) (-2.93,-4.5) coordinate (f)}
  {(a)--(b) (a)--(c) (a)--(d) (a)--(e) (a)--(f) (b)--(c) (b)--(d)}
\sixGraph{76}{4}
  {(-1.7,0) coordinate (a) (1.7,0) coordinate (b) (0,3.8) coordinate (c) (0,-3.8) coordinate (d) (5,0) coordinate (e) (-5,0) coordinate (f)}
  {(a)--(b) (a)--(c) (a)--(d) (a)--(f) (b)--(c) (b)--(d) (b)--(e)}
\sixGraph{77}{4}
  {(1.8,-0.02) coordinate (a) (0,-2.38) coordinate (b) (-1.8,-0.02) coordinate (c) (0,4.47) coordinate (d) (-5,-4.47) coordinate (e) (5,-4.47) coordinate (f)}
  {(a)--(b) (a)--(c) (a)--(d) (a)--(f) (b)--(c) (b)--(e) (c)--(d)}
\sixGraph{78}{4}
  {(0,-2.38) coordinate (a) (-1.8,-0.02) coordinate (b) (1.8,-0.02) coordinate (c) (0,4.47) coordinate (d) (-5,-4.47) coordinate (e) (5,-4.47) coordinate (f)}
  {(a)--(b) (a)--(c) (a)--(e) (a)--(f) (b)--(c) (b)--(d) (c)--(d)}
\sixGraph{79}{4}
  {(0,-0.48) coordinate (a) (4.74,1.06) coordinate (b) (-2.93,-4.5) coordinate (c) (-4.74,1.06) coordinate (d) (2.93,-4.5) coordinate (e) (0,4.5) coordinate (f)}
  {(a)--(b) (a)--(c) (a)--(d) (a)--(e) (a)--(f) (b)--(e) (c)--(d)}
\sixGraph{80}{4}
  {(-4.5,-1.5) coordinate (a) (4.5,-1.5) coordinate (b) (0,1) coordinate (c) (0,-3.5) coordinate (d) (4.5,3.5) coordinate (e) (-4.5,3.5) coordinate (f)}
  {(a)--(c) (a)--(d) (a)--(f) (b)--(c) (b)--(d) (b)--(e) (c)--(d)}
\sixGraph{81}{4}
  {(0,0) coordinate (a) (0,4.5) coordinate (b) (0,-2.25) coordinate (c) (0,-4.5) coordinate (d) (-4.5,0) coordinate (e) (4.5,0) coordinate (f)}
  {(a)--(b) (a)--(c) (a)--(e) (a)--(f) (b)--(e) (b)--(f) (c)--(d)}
\sixGraph{82}{4}
  {(4.5,-1.5) coordinate (a) (-4.5,-1.5) coordinate (b) (0,1) coordinate (c) (0,-3.5) coordinate (d) (-4.5,3.5) coordinate (e) (4.5,3.5) coordinate (f)}
  {(a)--(d) (a)--(f) (b)--(c) (b)--(d) (b)--(e) (c)--(d) (c)--(e)}
\sixGraph{83}{4}
  {(1.8,0.18) coordinate (a) (-1.8,0.18) coordinate (b) (-5.1,-4.45) coordinate (c) (0,-4.45) coordinate (d) (0,4.45) coordinate (e) (5.1,-4.45) coordinate (f)}
  {(a)--(b) (a)--(e) (a)--(f) (b)--(c) (b)--(d) (b)--(e) (c)--(d)}
\sixGraph{84}{3}
  {(-2.1,0) coordinate (a) (-4.7,3.45) coordinate (b) (2.1,0) coordinate (c) (4.7,3.45) coordinate (d) (4.7,-3.45) coordinate (e) (-4.7,-3.45) coordinate (f)}
  {(a)--(b) (a)--(c) (a)--(f) (b)--(f) (c)--(d) (c)--(e) (d)--(e)}
\sixGraph{85}{4}
  {(-1.7,0) coordinate (a) (1.7,0) coordinate (b) (5,0) coordinate (c) (0,-3.8) coordinate (d) (0,3.8) coordinate (e) (-5,0) coordinate (f)}
  {(a)--(b) (a)--(d) (a)--(e) (a)--(f) (b)--(c) (b)--(e) (c)--(d)}
\sixGraph{86}{4}
  {(-4.5,-1.5) coordinate (a) (0,1) coordinate (b) (4.5,-1.5) coordinate (c) (0,-3.5) coordinate (d) (4.5,3.5) coordinate (e) (-4.5,3.5) coordinate (f)}
  {(a)--(b) (a)--(d) (a)--(f) (b)--(d) (b)--(e) (c)--(d) (c)--(e)}
\sixGraph{87}{4}
  {(0,-4.45) coordinate (a) (1.8,0.18) coordinate (b) (-1.8,0.18) coordinate (c) (0,4.45) coordinate (d) (5.1,-4.45) coordinate (e) (-5.1,-4.45) coordinate (f)}
  {(a)--(c) (a)--(e) (a)--(f) (b)--(c) (b)--(d) (b)--(e) (c)--(d)}
\sixGraph{88}{4}
  {(0,-0.48) coordinate (a) (0,4.5) coordinate (b) (2.93,-4.5) coordinate (c) (-2.93,-4.5) coordinate (d) (4.74,1.06) coordinate (e) (-4.74,1.06) coordinate (f)}
  {(a)--(c) (a)--(d) (a)--(e) (a)--(f) (b)--(e) (b)--(f) (c)--(d)}
\sixGraph{89}{4}
  {(-1.7,0) coordinate (a) (1.7,0) coordinate (b) (0,-3.8) coordinate (c) (5,0) coordinate (d) (-5,0) coordinate (e) (0,3.8) coordinate (f)}
  {(a)--(b) (a)--(e) (a)--(f) (b)--(d) (b)--(f) (c)--(d) (c)--(e)}
\sixGraph{90}{4}
  {(0,-1.5) coordinate (a) (0,4.5) coordinate (b) (-4.75,0) coordinate (c) (4.75,0) coordinate (d) (0,1.5) coordinate (e) (0,-4.5) coordinate (f)}
  {(a)--(c) (a)--(d) (a)--(e) (a)--(f) (b)--(c) (b)--(d) (b)--(e)}
\sixGraph{91}{4}
  {(-4.5,0) coordinate (a) (4.5,0) coordinate (b) (0,0) coordinate (c) (0,-2.25) coordinate (d) (0,4.5) coordinate (e) (0,-4.5) coordinate (f)}
  {(a)--(c) (a)--(e) (a)--(f) (b)--(c) (b)--(e) (b)--(f) (c)--(d)}
\sixGraph{92}{4}
  {(-3,0) coordinate (a) (3,-4.45) coordinate (b) (3,4.45) coordinate (c) (3,0) coordinate (d) (-3,4.45) coordinate (e) (-3,-4.45) coordinate (f)}
  {(a)--(d) (a)--(e) (a)--(f) (b)--(d) (b)--(f) (c)--(d) (c)--(e)}
\sixGraph{93}{4}
  {(0,-4.5) coordinate (a) (0,4.5) coordinate (b) (0,1.5) coordinate (c) (0,-1.5) coordinate (d) (-4.75,0) coordinate (e) (4.75,0) coordinate (f)}
  {(a)--(d) (a)--(e) (a)--(f) (b)--(c) (b)--(e) (b)--(f) (c)--(d)}

% 6 edges
\sixGraph{94}{4}
  {(0,-0.48) coordinate (a) (2.93,-4.5) coordinate (b) (-2.93,-4.5) coordinate (c) (0,4.5) coordinate (d) (4.74,1.06) coordinate (e) (-4.74,1.06) coordinate (f)}
  {(a)--(b) (a)--(c) (a)--(d) (a)--(e) (a)--(f) (b)--(c)}
\sixGraph{95}{4}
  {(-1.7,0) coordinate (a) (1.7,0) coordinate (b) (0,3.8) coordinate (c) (5,0) coordinate (d) (-5,0) coordinate (e) (0,-3.8) coordinate (f)}
  {(a)--(b) (a)--(c) (a)--(e) (a)--(f) (b)--(c) (b)--(d)}
\sixGraph{96}{4}
  {(0,1.12) coordinate (a) (-2.04,-2.8) coordinate (b) (2.04,-2.8) coordinate (c) (5,-4.5) coordinate (d) (-5,-4.5) coordinate (e) (0,4.5) coordinate (f)}
  {(a)--(b) (a)--(c) (a)--(f) (b)--(c) (b)--(e) (c)--(d)}
\sixGraph{97}{4}
  {(-1.7,0) coordinate (a) (0,-3.8) coordinate (b) (0,3.8) coordinate (c) (1.7,0) coordinate (d) (5,0) coordinate (e) (-5,0) coordinate (f)}
  {(a)--(b) (a)--(c) (a)--(d) (a)--(f) (b)--(e) (c)--(d)}
\sixGraph{98}{4}
  {(1.8,-0.02) coordinate (a) (0,-2.38) coordinate (b) (-1.8,-0.02) coordinate (c) (0,4.47) coordinate (d) (-5,-4.47) coordinate (e) (5,-4.47) coordinate (f)}
  {(a)--(c) (a)--(d) (a)--(f) (b)--(c) (b)--(e) (c)--(d)}
\sixGraph{99}{4}
  {(0,4.5) coordinate (a) (0,-0.48) coordinate (b) (2.93,-4.5) coordinate (c) (-2.93,-4.5) coordinate (d) (4.74,1.06) coordinate (e) (-4.74,1.06) coordinate (f)}
  {(a)--(b) (a)--(e) (a)--(f) (b)--(c) (b)--(d) (c)--(d)}
\sixGraph{100}{4}
  {(0,-3.8) coordinate (a) (-1.7,0) coordinate (b) (0,3.8) coordinate (c) (1.7,0) coordinate (d) (-5,0) coordinate (e) (5,0) coordinate (f)}
  {(a)--(e) (a)--(f) (b)--(c) (b)--(d) (b)--(e) (c)--(d)}
\sixGraph{101}{4}
  {(0,-0.48) coordinate (a) (0,4.5) coordinate (b) (4.74,1.06) coordinate (c) (-4.74,1.06) coordinate (d) (2.93,-4.5) coordinate (e) (-2.93,-4.5) coordinate (f)}
  {(a)--(c) (a)--(d) (a)--(e) (a)--(f) (b)--(c) (b)--(d)}
\sixGraph{102}{4}
  {(-3,0) coordinate (a) (3,0) coordinate (b) (3,-4.45) coordinate (c) (-3,-4.45) coordinate (d) (3,4.45) coordinate (e) (-3,4.45) coordinate (f)}
  {(a)--(b) (a)--(d) (a)--(f) (b)--(c) (b)--(e) (c)--(d)}
\sixGraph{103}{4}
  {(-1.7,0) coordinate (a) (1.7,0) coordinate (b) (0,3.8) coordinate (c) (0,-3.8) coordinate (d) (5,0) coordinate (e) (-5,0) coordinate (f)}
  {(a)--(c) (a)--(d) (a)--(f) (b)--(c) (b)--(d) (b)--(e)}
\sixGraph{104}{4}
  {(0,-4.5) coordinate (a) (0,4.5) coordinate (b) (0,-1.5) coordinate (c) (0,1.5) coordinate (d) (-4.75,0) coordinate (e) (4.75,0) coordinate (f)}
  {(a)--(c) (a)--(e) (a)--(f) (b)--(e) (b)--(f) (c)--(d)}
\sixGraph{105}{4}
  {(0,-0.48) coordinate (a) (2.93,-4.5) coordinate (b) (-2.93,-4.5) coordinate (c) (-4.74,1.06) coordinate (d) (4.74,1.06) coordinate (e) (0,4.5) coordinate (f)}
  {(a)--(d) (a)--(e) (a)--(f) (b)--(c) (b)--(e) (c)--(d)}
\sixGraph{106}{0}
  {(2.5,4.33) coordinate (a) (2.5,-4.33) coordinate (b) (-5,0) coordinate (c) (-2.5,-4.33) coordinate (d) (-2.5,4.33) coordinate (e) (5,0) coordinate (f)}
  {(a)--(e) (a)--(f) (b)--(d) (b)--(f) (c)--(d) (c)--(e)}

% 5 edges
\sixGraph{107}{1}
  {(0,-0.48) coordinate (a) (0,4.5) coordinate (b) (4.74,1.06) coordinate (c) (2.93,-4.5) coordinate (d) (-2.93,-4.5) coordinate (e) (-4.74,1.06) coordinate (f)}
  {(a)--(b) (a)--(c) (a)--(d) (a)--(e) (a)--(f)}
\sixGraph{108}{4}
  {(0,-1.5) coordinate (a) (0,1.5) coordinate (b) (0,4.5) coordinate (c) (-4.75,0) coordinate (d) (4.75,0) coordinate (e) (0,-4.5) coordinate (f)}
  {(a)--(b) (a)--(d) (a)--(e) (a)--(f) (b)--(c)}
\sixGraph{109}{4}
  {(-2.1,0) coordinate (a) (2.1,0) coordinate (b) (4.7,3.45) coordinate (c) (4.7,-3.45) coordinate (d) (-4.7,3.45) coordinate (e) (-4.7,-3.45) coordinate (f)}
  {(a)--(b) (a)--(e) (a)--(f) (b)--(c) (b)--(d)}
\sixGraph{110}{4}
  {(0,0) coordinate (a) (-4.35,0) coordinate (b) (4.35,0) coordinate (c) (4.35,-4.45) coordinate (d) (-4.35,-4.45) coordinate (e) (0,4.45) coordinate (f)}
  {(a)--(b) (a)--(c) (a)--(f) (b)--(e) (c)--(d)}
\sixGraph{111}{4}
  {(0,4.5) coordinate (a) (0,-1.5) coordinate (b) (0,1.5) coordinate (c) (0,-4.5) coordinate (d) (-4.75,0) coordinate (e) (4.75,0) coordinate (f)}
  {(a)--(c) (a)--(e) (a)--(f) (b)--(c) (b)--(d)}
\sixGraph{112}{4}
  {(-3,0) coordinate (a) (3,0) coordinate (b) (1,0) coordinate (c) (-1,0) coordinate (d) (5,0) coordinate (e) (-5,0) coordinate (f)}
  {(a)--(d) (a)--(f) (b)--(c) (b)--(e) (c)--(d)}
% The key occupies the eight unused places in the last row.
\begin{scope}[shift={(23,-157.9)},font=\footnotesize\sffamily]
  \draw[black!30] (0,4)--(0,-6.7);
  \newcommand{\sixKey}[4]{%
    \pic[color=sixIdea#1,scale=1.2] at (#2,#3) {sixkey#1};
    \node[anchor=west,inner sep=0pt,color=sixIdea#1] at (#2+2.25,#3) {#4};}
  \sixKey{1}{4}{1.2}{\textbf{1}~~Apex lists (10)}
  \sixKey{2}{34}{1.2}{\textbf{2}~~Single-core search (18)}
  \sixKey{3}{75}{1.2}{\textbf{3}~~Tuple splitting (13)}
  \sixKey{4}{4}{-4.1}{\textbf{4}~~Reach covers and exclusion trees (70)}
  \sixKey{0}{75}{-4.1}{Exception~\(C_6\) (1)}
\end{scope}
\end{tikzpicture}
\caption{Each graphlet is marked by the first applicable idea. Idea~1 covers
complete multipartite graphs. Idea~2 adds the remaining single-core graphs,
and Idea~3 adds the remaining graphs of independence number two.
Idea~4 applies to all 111 colored graphlets, and the marks show the 70 that
Ideas~1--3 do not cover, each with an independent set of size three.
Theorem~\ref{thm:six} gives \(O(n+\alpha^4m+t)\) listing time for the 111
colored graphlets. The sole exception is \(C_6\) (number~106, gray).}
\label{fig:graphlets-six}
\end{figure}
\endgroup

\end{document}